\documentclass[11pt,a4paper,oneside,openany]{scrbook}

\usepackage{fontspec}
\usepackage[british]{babel}
\usepackage{csquotes}
\usepackage{microtype}
\usepackage{setspace}
\usepackage{geometry}
\usepackage{graphicx}
\usepackage{float}
\usepackage{array}
\usepackage{calc}
\usepackage{longtable}
\usepackage{booktabs}

\usepackage[automark,headsepline=0.3pt]{scrlayer-scrpage}
\usepackage{xurl}
\usepackage[hidelinks,linktoc=all]{hyperref}
\usepackage[authordate,backend=biber]{biblatex-chicago}

\KOMAoptions{parskip=half,headings=normal}
\setkomafont{disposition}{\normalfont\bfseries}
\setkomafont{title}{\normalfont\bfseries}
\setkomafont{author}{\normalfont}
\setkomafont{date}{\normalfont}
\setkomafont{pageheadfoot}{\normalfont\normalcolor}
\setkomafont{pagenumber}{\normalfont\normalcolor}
\setkomafont{chapterentry}{\normalfont\bfseries}
\counterwithout{figure}{chapter}

\AtBeginBibliography{\markboth{References}{References}}

\clearpairofpagestyles
\ohead{\pagemark}
\ihead{\headmark}
\manualmark

\title{Coding Factories: AI-Integrated Development Environments and the
Reorganisation of Programming Labour}
\author{Hongrui ``Kevin'' Jin}
\date{2026}

\begin{document}
\frontmatter
\begin{titlepage}
\thispagestyle{empty}
\centering
\vspace*{0.16\textheight}
{\LARGE\bfseries Coding Factories: AI-Integrated Development
Environments and the Reorganisation of Programming Labour\par}
\vspace{2cm}
{\large Hongrui ``Kevin'' Jin\par}
\vspace{0.25em}
{\normalsize \href{mailto:h.jin@terminallyonline.nl}{h.jin@terminallyonline.nl}\par}
\vspace{0.25em}
{\normalsize University of Amsterdam\par}
\vfill
{\normalsize 2026\par}
\vspace{1em}
{\small Licensed under CC~BY-NC~4.0\\
\url{https://creativecommons.org/licenses/by-nc/4.0/}\par}
\end{titlepage}

\begingroup
\setstretch{1.0}
\tableofcontents
\endgroup
\cleardoublepage

\chapter*{Summary}
\addcontentsline{toc}{chapter}{Summary}
\markboth{Summary}{Summary}
Programming has, for most of its history, been conducted with instruments held in common, freely available, permissively licensed, and locally executed. AI-integrated development environments (AI-IDEs) depart from that condition by packaging the most capable programming instruments as subscription-gated, cloud-dependent, platform-governed services. This thesis asks what that departure means for programming as a labour process and for the reach of platform capitalism into the production of software.

The inquiry proceeds \emph{technographically}, reconstructing how two AI-IDEs, Cursor (developed by Anysphere) and Antigravity (developed by Google) declare themselves to their users, and how those declarations are conditioned by underlying infrastructural and contractual arrangements. The empirical corpus spans marketing and pedagogical materials, contractual and technical documentation, and documented software sessions conducted between December 2025 and May 2026.

My central finding is the \emph{orchestration layer}, the proprietary middleware that sits between the developer's request and the model's inference. The layer works in two directions: it \emph{captures} the developer's situation inward, rendering keystrokes, open files, and codebase indexes into \emph{tokens} a model can read, and \emph{actuates} the model's response outward, turning a parsed instruction into files, commands, or tool usage on the developer's machine. Read through labour-process theory, \emph{capture} absorbs the conceptual dimension of programming labour into provider-owned machinery while \emph{actuation} interposes itself in developers' execution, resulting in a fragmentation of programming labour. Read through platform theory, the capture-actuation conversion extends datafication, commodification, and selection to the upstream site where intention is rendered into code, a site the platform literature had yet to account for. The imaginary that accompanies the arrangement, the developer promoted to orchestrator of autonomous agents, secures consent by presenting enclosure as \emph{empowerment} and consecrating the AI-IDE as the minimum assemblage to be contested.

I argue that AI-IDEs are symptomatic of a tendency toward the real subsumption of programming by platforms. As productive instruments, AI-IDEs are {rented} rather than owned, and the layer the developer rents simultaneously reorganises and fragments the labour of programming from within. The thesis offers three contributions: an empirical reconstruction of the orchestration layer from discursive and software traces; a theoretical identification of upstream platformisation at the point of code production; a methodological intervention comprising a taxonomy of AI-driven coding tools, documented feature-claim explorations, next to \emph{Stepthrough}, an open-source instrument for converting screen recordings into annotatable walkthrough frames.
\cleardoublepage

\mainmatter
\chapter{Introduction}\label{intro__introduction}

\markboth{Introduction}{Introduction}

\section{\texorpdfstring{Now Enter, \emph{Vibe
Coding}}{Now Enter, Vibe Coding}}\label{intro__now-enter-vibe-coding}

In early 2025, a new mode of software development drew widespread
attention across developer communities and industry coverage. The
practice, named `vibe coding' by AI researcher Andrej Karpathy in
February 2025, centres on expressing programming intent in natural
language and delegating its execution to a large language model (LLM),
which allows one to code through iterative conversation instead of
precise programming language syntax. In June 2025, Sarkar and Drosos
(2025) provided the first systematic account of conversational
programming as a distinct interaction paradigm. AI-assisted coding had,
in a short span, become major commercial products; for a growing number
of programmers, AI-integrated development environments (AI-IDEs) have
become the default workspace for writing code. By the end of 2025,
\emph{Cursor}, an AI-IDE developed by Anysphere, was reportedly valued
at over US\$29 billion and adopted by more than half of the Fortune 500
companies (Cursor Team 2025a; 2025b).\footnote{In June 2026, days after
  its record Nasdaq IPO, SpaceX announced an all-stock agreement to
  acquire Anysphere, Cursor's parent, in a deal valuing the company at
  US\$60 billion and expected to close in the third quarter of 2026
  subject to regulatory approval (Capoot 2026; Picchi and Cunningham
  2026). The acquisition would fold Cursor into the same corporate group
  as xAI, the AI lab SpaceX acquired in February 2026, placing the
  editor, the foundation model, and the underlying computing
  infrastructure under a single owner. Announced just after this study's
  fieldwork concluded, it is recorded here as a development rather than
  analysed.} Google released their own AI-IDE \emph{Antigravity} in
November 2025, claiming it to be the same software Google developers use
to build products.

Programming has, for most of its history, been conducted with
instruments held in common: text editors such as \emph{Vim} and
\emph{Emacs}, integrated development environments (IDEs) such as
\emph{Visual Studio Code} (VS Code) through which professional
programmers spend much of their working time have been freely available,
permissively licensed, and locally executed.\footnote{Proprietary and
  paid coding tools such as JetBrains and Xcode have existed alongside
  open-source tools throughout the history of professional programming.
  Prior proprietary products, however, offered incremental and localised
  differences in functionality rather than a structural transformation
  in the organisation of programming labour of the kind AI-driven coding
  products introduce. Permissive licensing here refers to the
  open-source licences (most notably MIT, Apache, GNU, and GPL variants)
  that allow software to be freely used, modified, and redistributed
  with minimal restrictions, or with the requirement that modifications
  be shared under the same terms.} A developer using an AI-IDE
encounters a familiar code editor augmented with a conversational
interface. The developer asks for a function, a bug fix, or a test; the
system responds by generating, modifying, or executing code inside the
workspace. Behind that interaction lies an infrastructure unlike the
locally executed tools that preceded AI-IDEs, one that packages
programming instruments as subscription-gated, cloud-dependent,
platform-governed services. Writing code, long conducted with
instruments that operated on the developer's own machine, is now
mediated by parties at considerable distance from the programmer at the
keyboard.

\section{Programming as Translation
Work}\label{intro__programming-as-translation-work}

Programming translates human intention into machinic effect through
symbolic and material layers, each shaping what is expressible and
inspectable to the developer.

In contemporary digital capitalism, programming occupies a specific
position because software is both its product and one of its conditions
of possibility. Platforms and their components, such as recommendation
algorithms, software development kits (SDKs), and application
programming interfaces (APIs), all depend on prior and ongoing
programming work. The developer's labour therefore has a reproductive
character, in the sense that it produces and maintains the technical
systems through which networked economic and social life proceeds.
Programming is also a cultural practice with its own norms of autonomy,
craft, and ideologies. The instruments through which programming is
conducted therefore matter because they organise a practice that is at
once infrastructural, cultural, and economically productive.

The integrated development environment is one such instrument. An IDE
gathers the activities of programming into a single working surface:
writing code, navigating files, invoking compilers or interpreters,
debugging, testing, managing version control, and running software from
the same environment in which the software is authored.\footnote{The
  Stack Overflow (2024) Developer Survey reports VS Code as the most
  widely adopted IDE, used by over 73 per cent of professional
  developers. This is the demographic that both Cursor and Antigravity
  inherit through their Code-OSS lineage.} The IDE is then a
\emph{production apparatus} through which developer intention enters a
\emph{technicity} that renders it into code execution. Changes to the
IDE alter the conditions under which programming labour is performed,
because the IDE determines which operations are surfaced or concealed,
as well as the conditions under which programming labour can be exerted.

A developer using \emph{Cursor} or \emph{Antigravity} encounters an
ostensibly familiar editor experience augmented by chat, code
generation, and increasingly, tool use across their computer. The
operation behind that augmentation is distributed across an
infrastructure that the developer does not possess or inspect. In
contrast, while earlier programming instruments could be proprietary,
the professional ecology of programming has predominantly been
characterised by tools that were locally executable, inspectable,
modifiable, and available without subscription or remote mediation. VS
Code and its open-source codebase, for example, sustained a practical
relation in which developers could \emph{possess} and govern substantial
parts of their own productive apparatus. AI-IDEs reorganise that
relation by placing productive capacities behind proprietary ecosystems.
The most productive instrument as such is no longer necessarily a
program on the developer's machine such as VS Code, but begins to
resemble a \emph{service} where one temporarily \emph{rents} productive
capacities rather than owning them.

\section{Incentives: An Upstream
Reorganisation}\label{intro__incentives-an-upstream-reorganisation}

When the property relation between developer and instrument is
transformed, a question follows about the labour the instrument is used
to perform. When programming is understood as work, the developer is
subsequently the worker, and IDE the means of production through which
that work is performed. A property relation that was sustained as common
is now sustained as \emph{rented} access, on terms set by IDE operators
and model providers. The labour-process question is what such a
productive transformation does to the work performed in the apparatus,
what becomes out of reach, and which forms of agency remain with the
worker. Platformisation is one contemporary mechanism through which such
reorganisations of the productive apparatus may proceed. Scholarship on
platformisation has traced the entry of platform logics at every point
along the production and distribution circuit of software except the
production apparatus itself. Coding practices and artefacts such as
repositories, APIs, SDKs, and App Stores have all been read as
platform-mediated. Yet each of those entanglements sits
\emph{downstream} of the moment at which the developer's intention is
translated into code, and the IDE has accordingly remained outside the
platform-oriented account of programming.

AI-IDEs reach that site of production in a way that both extends and
reorganises platformisation. Now confronted as a \emph{user} of AI-IDEs
built by platform companies, the developer experiences datafication of
their activity and commodification of productive capacity through
subscription and metering, while selection through orchestration layers
and model routing operates at the moment of coding rather than
\emph{after} the code is committed. The platformisation of programming,
in earlier accounts a downstream phenomenon \footnote{upstream and
  downstream are understood as relational in the ontological movement
  from developer's intent towards machinic effect. In short, the more
  \emph{upstream} a reorganisation of the programming process is, the
  closer it intervenes at the level of programmers as subjects; the more
  \emph{downstream} a reorganisation, the more it concerns code and code
  execution as stable artefacts or commodities. The upstream/downstream
  concept in relation to programming as translation and labour-process
  is treated at length in §1.5. A reorganisation of this kind is
  accompanied by a discourse that frames AI-driven coding products as
  desirable, inevitable, and broadly beneficial. AI-IDE marketing,
  product documentation, and pricing communications articulate visions
  of programming's future organised around productivity,
  democratisation, and competitive necessity. Developers, on this
  account, become dramatically more efficient; programming is opened to
  those without formal training; and the developer who does not adopt
  the tools risks professional obsolescence. Jasanoff and Kim (2009,
  p.~2) describe such visions as \emph{sociotechnical imaginaries} ---
  collectively held, institutionally stabilised projections of desirable
  futures that shape how technologies are designed, adopted, and
  normalised. The AI-IDE imaginary circulates through the same channels
  as other corporate imaginaries (marketing, documentation, tutorials)
  \emph{and} through the software product itself, where defaults,
  interfaces, and underlying mechanisms enact the vision through
  developers' interactions with the IDE. The conditions attached to
  enhanced capability, such as datafication, metering, orchestration
  opacity, and governance through terms the developer did not negotiate,
  come to appear within the imaginary, as the natural conditions of the
  capability rather than as intentional designs that could be arranged
  otherwise.}, undergoes a qualitative expansion when the upstream
production process itself is reorganised under platform-capitalist
arrangements.

I argue that AI-IDEs reorganise programming as a labour process at the
\emph{upstream} site of a production process, through platform
mechanisms shifting toward the site of code authoring, naturalised
through sociotechnical imaginaries that present enclosure as
empowerment. Three analytical dimensions structure my analysis:
\emph{technical locale} (the material configuration of the means of
production), \emph{governance} (the contractual regime under which
access to that configuration is granted), and \emph{imaginary} (the
discursive register through which the arrangement is naturalised).

This thesis identifies tendencies rather than achieved states. The
discursive sources and documented software sessions I assemble do not
stand in for ethnographic participation in developer workplaces, so I
make no claim about what individual programmers subjectively experience
or collectively resist. Developer agency, alternative configurations,
and the fast-moving character of these technologies all complicate any
deterministic reading. The evidence at best \emph{points toward}, rather
than announces, structural change in programming labour under platform
capital.

\section{Research
Questions}\label{intro__research-questions}

Two interrelated questions guide my inquiry:

\textbf{RQ1:} How do AI-integrated development environments reorganise
programming work as a labour process?

\textbf{RQ2:} What does this reorganisation reveal about the mechanisms
through which platform capitalism extends into the production of
software?

The first question is empirical and exploratory: it asks what is
reconfigured when AI-IDEs are adopted, what new dependencies are
introduced, what becomes opaque to the developer, and how the conditions
of access and use are governed. The second question is interpretive. It
asks what the empirical patterns identified under RQ1 reveal about the
extension of platform capitalism into software production at the
upstream end of the production process.

\section{Cases}\label{intro__cases}

Two AI-IDEs structure the empirical inquiry: \emph{Cursor}, developed by
Anysphere, and \emph{Antigravity}, developed by Google. Both are forks
of VS Code and share a common editor source code (\emph{Code-OSS}, an
open source repository primarily maintained by Microsoft). Because the
editor architecture is shared, differences in how each product organises
AI assistance, governs access, and positions itself commercially become
legible as variations in platform configuration rather than differences
in interface design.

\emph{Cursor} and \emph{Antigravity} are selected for their prominence
and comparative leverage. AI-IDEs occupy one of three categories of
AI-driven coding tools that I develop in Chapter 2 as a working
taxonomy. Alongside agentic command-line tools (such as \emph{Claude
Code} and OpenAI \emph{Codex}) and natural-language-to-product tools
(such as \emph{Lovable} and \emph{Bolt}), AI-IDEs are the category in
which professional programmers' existing productive practice enters the
site of intervention. The empirical corpus I engage with consists of
marketing and pedagogical materials (video demos, webpages, in-app
tutorials), contractual documents, pricing information, technical
documentation, as well as software sessions conducted on \emph{Cursor}
and \emph{Antigravity} between December 2025 and May 2026.\footnote{Antigravity
  remained in public preview during fieldwork (December 2025 to May
  2026) and was available only in certain regions. Its configurations
  (such as model access, pricing, and feature availability) may have
  changed since. All observations are dated and archived.}

\section{Chapter
Roadmap}\label{intro__chapter-roadmap}

The thesis proceeds in four chapters and a conclusion.

Chapter 1 assembles the theoretical apparatus. §1.1 treats programming
as translation and as an infrastructural and cultural practice, reading
materialist accounts of code (Kittler, Galloway, Chun) toward the IDE as
the productive instrument of programming work. §1.2 specifies the IDE as
a means of production through Marx's labour-process categories and the
programming-specific scholarship of Kraft, Greenbaum, and Barrett, and
sets formal and real subsumption as the orienting question. §1.3 reads
platformisation (Helmond; Poell, Nieborg, and van Dijck; Srnicek) as the
mechanism through which the reorganisation now proceeds, mapping its
operations of datafication, commodification, and selection onto the
labour process. §1.4 reads the discourse accompanying AI-IDEs as a
sociotechnical imaginary (Jasanoff and Kim) that manufactures consent
(Burawoy). §1.5 orients the aforementioned traditions along a spectrum
from intention/labour-power to code/commodity, and develops the three
analytical dimensions that inform my empirical inquiry.

Chapter 2 develops a \emph{technographic} method: it situates the
approach (§2.1), sets out the taxonomy of AI-driven coding tools and the
selection of Cursor and Antigravity (§2.2), specifies the corpus and
presents the \emph{Stepthrough} instrument tailored to
interface-oriented research (§2.3). I adapt the walkthrough method into
documented feature-claim explorations (§2.4), and develop the analytical
strategy through the \emph{claim}, \emph{conditions}, and \emph{limits}
triad while reflecting on the method's limits (§2.5).

Chapter 3 presents my findings, moving from the conditions of access set
at onboarding (§3.1), through each product's feature configurations
(§3.2), to a reconstruction of the orchestration layer behind both
(§3.3). Chapter 4 reads those findings against Chapter 1: from the
frictionless surface the tools present (§4.1), it traces what
\emph{capture} and \emph{actuation} do to programming as labour (§4.2),
reads the relocation as platformisation reaching the point of production
(§4.3), examines the imaginary that presents enclosure as empowerment
(§4.4), and draws the readings together as a tendency toward the real
subsumption of programming by platform (§4.5).

The Conclusion returns to the questions the inquiry opened, restates the
orchestration-layer finding, and reflects on what a structural account
cannot settle. I invite ethnographic and longitudinal study as
successors to further nuance humanities research regarding the AI
frontier.

\chapter{Chapter 1:
Groundings}\label{ch1__chapter-1-groundings}

\markboth{Chapter 1}{Chapter 1}

\section{1.1 Programming: Infrastructure, Translation,
Practice}\label{ch1__programming-infrastructure-translation-practice}

As mundane as it sounds, software is everywhere, and every piece of it
is a result of continuous production and maintenance by developers. It
is their labour that constitutes a \emph{precondition} of the networked
infrastructure which contemporary economic and social life depends on.
Every platform, app, website, and algorithm exists as the prior and
ongoing programming work of individuals. Programming, understood in this
light, occupies a specific position within the political economy of
digital capitalism as the reproductive practice through which the
technical conditions of that economy are produced and
sustained.\footnote{I use `reproductive' here in the specific sense of
  social reproduction, i.e., the labour that produces and maintains the
  conditions necessary for a system's continued operation. Programming's
  reproductive character is visible in the maintenance burden of
  existing software systems (security patches, dependency updates,
  infrastructure migrations) as much as in the production of new
  software. I disambiguate this usage from the later invocation of
  labour reproduction in the Marxian sense (§1.3).} When scholars of
platformisation trace how platforms permeate into journalism, music, or
social media, the APIs, SDKs, and protocols through which that extension
operates are themselves products of programming labour. Programming is,
at the same time, a cultural practice with its own communities,
identities, and norms, as the ethnographic literature examined later in
this section demonstrates. Taken together, programming is to be
understood as both cultural \emph{and} infrastructural, and its cultural
character is part of what makes transformations to its productive
conditions consequential for the subjects who perform it.\footnote{The
  thesis is primarily concerned with programming as professional and
  semi-professional work conducted within IDE environments. Hobby
  programming, computer science pedagogy, and the hacker communities
  examined by Coleman (2012), for example, are not the thesis's primary
  object, though the cultural norms and identity formations documented
  in those communities inform the historical contextualisation against
  which AI-IDE configurations are read. The scope decision is further
  developed in Chapter 2.}

At the level of developer activities, programming is a process of
\emph{translation} in which human intention is converted into machinic
effect through specific symbolic and material layers. Critical accounts
of this translation have a long history parallel to the development of
computer technologies. Kittler's (1997) materialist analysis of
inscription systems established that code is a form of notation whose
operation depends on the physical properties of the medium that executes
it; programming languages, on his account, are historically specific
inscription systems whose expressive possibilities are shaped by the
machines they address. Galloway (2012), amongst others such as Hoffman
et al.~(2015) and Manovich (2013) approach the translation problem and
its significance through the \emph{interface}, as zones of mediation
that organise the relation between different ontological materials (such
as human intent and computational outputs), governing what passes
between them and on whose terms, which Galloway calls `protocological
regimes' (2012, 101). Chun (2011, 59) treats interfaces as a functional
analogue to ideology, where the interface is understood as a structuring
layer that produces effects by rendering its own operation invisible and
inevitable to the user. Technical accounts of media surveyed above
establish that programming is a layered---and therefore
\emph{mediated}---activity: symbolic interfaces stand between the
developer and the machine, rendering some operations legible,
abstracting others into higher-level representations, and skewing which
actions are possible and not through \emph{affordances}. Between the
developer's input and a machine's execution lies a materially and
politically configured site of mediation that gives shape to the
programming activity and human-computer interaction writ
large.\footnote{Kittler's strong claim that `there is no software'
  (1997) overstates the case for the present purposes: the thesis does
  not require the eliminativist position that software is reducible to
  hardware operations. I draw on the weaker and more productive claim
  that code is a material inscription whose operation is shaped by the
  technical conditions of its execution. Galloway's interface theory and
  Chun's reading of interfaces as functional analogues to ideology
  operate at different levels of the same problematic.}

For programmers writing software that is itself \emph{media}, the
instruments through which they navigate these layers have themselves
evolved as mediating technologies. Early programming was conducted
through relatively direct interaction with hardware: plugboards and
punch cards offered minimal abstraction between the programmer and the
machine's electrical operation. The later development of high-level
programming languages, compilers, and runtime environments introduced
successive layers of abstraction, each increasing the distance between
the developer's symbolic input and the machine's physical execution in
exchange for legibility, ease of use, and interoperability.\footnote{The
  evolution from low-level to high-level programming languages is itself
  a history of changing trade-offs between control and abstraction. A
  developer writing assembly language operates close to the machine's
  instruction set and retains granular control over memory and processor
  operations; a developer writing Python operates at a far higher level
  of abstraction, gaining expressiveness and legibility at the cost of
  direct control over execution. Both can, in principle, produce
  equivalent computational outcomes. The point is not that one is
  superior to the other but that each represents a different
  configuration of the translation apparatus, with different
  distributions of visibility, control, and productive knowledge between
  the developer and the machine. An extensive tracing of the history of
  programming as such is beyond the scope of this thesis; for a
  comprehensive historical review, see Meske et al.~(2025). The authors
  trace programming from mechanical, manual translation through
  structured programming to `the design and mediation of intent'
  (213245), observing that successive advancements in programming have
  oriented programming work toward the design and mediation of
  \emph{intent} rather than the specification of machine operations.
  Their account suggests that programming itself has been becoming
  increasingly `high-level' in the architectural sense, similar to what
  I describe as `upstream' in the translation process between the human
  and machine.} The ever-growing mediation layers and the stratification
of programming into specialisations necessitated an aggregated site
where the developer could manage their projects in one customisable
virtual surface: the integrated development environment (IDE). The IDE
consolidates a code editor, terminal, compiler or interpreter access,
debugging utilities, file management, and version control into a single
site of operation which the user can reorganise based on their task at
hand. Through this consolidation, the IDE itself becomes a translation
instrument that consecrates its own representations of earlier
technicities into concepts such as workspaces, tasks (repeatable
automated actions), refactoring (reorganising or renaming code
segments), and the affordance to `run' (a customisable action that
compiles and executes code) code directly from the workspace where it
was written. The IDE, alongside its affordances, propagated a particular
conceptual and empirical relation between the developer to languages,
compilers, and runtime environments, as it \emph{programmatically}
determines which operations are surfaced (or concealed) to the
developer, and \emph{symbolically} conditions which intention is
translatable into executable code.

AI-integrated IDEs introduce at least two further layers between the
user/developer and the machinic effects one intends to yield: first,
AI-IDEs offer a conversational interface through which the developer
describes an outcome in natural language, and second, an orchestration
infrastructure through which that natural language request is converted
into code. Jin (2025) characterises the resulting configuration as
\emph{interface flattening}, where previously distinct symbolic
registers (graphical interface, command line/TUI, API) appears as
`flattened' into a single conversational surface that mediates the
developer's relation to the machine, while minimising user intervention
at prior symbolic layers by receding them to the background. While the
resulting translation still occurs as the developer's intent rendered
into machinic effect, the developer's access to the intermediate steps,
the layers between intention and execution, is reconfigured through the
conversational natural-language interfaces afforded by LLMs. This
reconfiguration has twofold consequences for how the human developer
perceives and inspects what actions are possible on the production
machine, and subsequently, for the machinic effect produced when code
executes through flattened interfaces.

The techno-materialist accounts of mediation surveyed above, when read
alone, might appear deterministic; empirical and fieldwork-based studies
with developers serve a humanist corrective that programming is not a
technical operation defined by pre-existing configurations; rather, it
is a practice embedded in, and therefore needs to be understood through,
social worlds, community norms, and programming subjects who have
historically enjoyed meaningful agency over their production
instruments. Turkle's (2005) ethnographic work on the `second self'
demonstrates how programmers develop identities and attachments with
computer systems through the act of coding, forming relationships with
languages, tools, and styles of interaction that are bound up with their
sense of who they are as technical practitioners. Kelty (2008, 6--7)
describes free and open source software communities as `recursive
publics', where members use the same technical infrastructure they are
simultaneously building and contesting, such that the practice of
programming and the governance of its conditions are inseparable and
build upon each other. Worth noting is that such \emph{recursivity} is
only structurally possible under the open-source, collectively-owned
status of the infrastructure. Coleman's (2012) field surveys of hacker
and free software communities trace how broader societal values of
openness and autonomy, alongside political ideologies, can be vocalised
and enacted through code and coding practices. Across these accounts,
programming emerges not only as a technicity but also as a
political-cultural \emph{field} with its own ethical-aesthetic
commitments, entangled with societal values and ideologies that find in
code a new medium of articulation and enactment. Coding, in Coleman's
framing, is the \emph{performance} of those commitments: code is often
defended as speech; its authors' ideologies are enacted through
circulation, printed on T-shirts\footnote{The reference is to the DeCSS
  case, in which code circumventing DVD copy protection was printed on
  T-shirts and submitted as evidence in a legal dispute over whether
  software constitutes protected speech; Coleman (2012, Ch. 6) documents
  the episode in detail.}, and submitted as legal evidence, which
escalates the technical practice to a claim on the wider polity. The
political weight of this field rests on software's infrastructural
status as the backbone of digital modernity. When the productive
instruments of programming are reorganised, with previously open and
inspectable tools becoming enclosed, proprietary, and opaque, such a
reorganisation reaches beyond the immediate technical workflow; it
ripples through a territory that had previously been governed by its own
moral economy, as well as the conditions under which that moral economy
can continue to be enacted and reproduced. AI-IDEs depart from the
open-source, collectively-owned status of previous tools, which warrants
an updated account of \emph{what it means to code} and \emph{on what
terms}, both technically and politically.

If the instruments are historical, so is the developer. The constitution
of `the programmer' as a recognisable \emph{profession} was itself a
twentieth-century achievement of managerial efforts to discipline a
workforce that the industry came to depend on but struggled to
control.\footnote{Hicks (2017) and Abbate (2012) extend the analysis to
  the British state and the United States respectively, demonstrating
  that programming's professionalisation proceeded through the active
  expulsion of the women whose labour had constituted the field in the
  first place. Gender is not foregrounded as an analytical axis in the
  present thesis, though the formation of programming as a high-status
  profession was inseparable from a gendered reorganisation of who
  counted as a programmer.} Ensmenger and Aspray (2002, 1--2)
demonstrate that the industry's rhetoric of a `software crisis'
persistent since the 1960s, the proclaimed chronic shortage of qualified
programmers against the rising demands of quality software, was
historically constructed as a crisis of programming \emph{labour}: the
central problem was not technological so much as capital's
unmanageability of the workforce producing the technology. According to
the authors' historical account, many of the `innovations' that came to
define modern software development, including high-level programming
languages, structured programming techniques, and the formalisation of
`software engineering' as a discipline at the 1968 NATO Conference,
reflect institutional (and oftentimes \emph{capitalistic}) efforts to
mitigate challenges in supplying, training, and standardising
programmers (ibid., 15--19). The consecration of programming as work
traced by Ensmenger (2010) further demonstrates how `the computer boys'
became the known face of the programming workforce through professional
societies, university curricula, and certification regimes that
structurally privileged the `young, male, and technologically inclined'
(12). Programming was, in other words, fitted to the institutional
categories of mid-century capitalism through a contested agenda whose
central object was the labour process itself. Once programming is
understood as work through institutionalisation, the practice and the
instruments it involves now invite a political-economy critique of
programming as a labour process with precise subjects, practices, and
instruments (such as the IDE).

\section{1.2 The IDE as Means of
Production}\label{ch1__the-ide-as-means-of-production}

Returning to the three premises I posited in the
Introduction---programming is work, the IDE is the instrument of that
work, and the developer is the worker---this section elaborates them
within the analytical tradition my argument extends: labour-process
theory (LPT). LPT finds its categorical roots in Marx's \emph{Capital},
where the \emph{Arbeitsprozess} (`labour process') is paired with the
\emph{Verwertungsprozess} (`valorisation process') as the two sides of
capitalist production (Marx 1976, 283); as a research agenda, it took
shape in the 1970s around Braverman's \emph{Labor and Monopoly Capital}
(1974), and has since been developed across a sustained corpus on the
organisation of work under capital.\footnote{To name a few in this
  corpus: Friedman (1977) on direct control and responsible autonomy,
  Edwards (1979) on the bureaucratic and technical structures of
  workplace control, Burawoy (1979) on the manufacture of consent within
  the labour process, and Thompson (1993) on the British consolidation
  of the field; the annual International Labour Process Conference
  (founded 1983) and its edited volumes remain the field's institutional
  centre. My following engagement with this tradition is selective; I
  draw on Burawoy as a general LPT contributor on consent, and on Kraft
  (1977), Greenbaum (1979; 1995), and Barrett (2001) as the
  programming-specific labour-process scholarship the present argument
  extends.} As a framework, LPT offers a historically sensitive and
politically coherent reading of the AI-IDE case and has been deployed
across the study of skilled labour under capital.

Marx (1976 {[}1867{]}, 283--292) describes the labour process as
purposeful activity directed toward the production of use-values, in
which the worker acts upon raw material through instruments of labour to
yield a commodity. The instruments and conditions through which that
transformation is accomplished constitute the \emph{means of
production}; together with the labour power of the worker, they compose
the two factors whose combination is the production process. Mapped onto
programming, the developer is the working subject whose labour power,
exercised as programming practices, transforms raw material
(requirements, specifications, existing codebases) into a product
(functioning software, maintenance, documentation). The IDE is a Marxian
means of production, for it is the instrument through which programming
labour can be applied, and the conditions of its ownership and control
bear on who governs the production process and who appropriates the
resulting output.

Identifying the (AI-)IDE as a means of production invites a further
question: under what relation does it stand to capital, when compared to
its predecessors? Marx's distinction between formal and real
subsumption, developed in `Results of the Immediate Process of
Production' (Marx 1976 {[}1867{]}, 1019--1025), foregrounds two possible
modalities of controlling and intensifying capitalist production.
\emph{Formal subsumption} refers to the integration of an existing
labour process into capitalist social relations, such as extending
working duration or intensities, without yet transforming its technical
organisation. However, formal subsumption, as a schema of extracting
surplus value, is \emph{limited} in the sense that it is susceptible to
endangering the worker's participation and labour reproduction (such as
recreation and rest). \emph{Real subsumption} is described as the
advancement from its \emph{formal} mode, in which capital transforms the
labour process by configuring its instruments, reproductive conditions,
and/or the (property) relation between worker and apparatus. This
distinction disambiguates two questions that otherwise collapse into one
another. First, under what social, contractual, and property relations
does the developer access the IDE as a means of production? Second, does
the IDE mediate existing programming practices, or does it begin to
reorganise the socio-technical activity of programming from within?
Together, these questions organise the empirical chapters, which read
the materials for \emph{tendencies} in access, ownership, visibility,
technical mediation, and control---signs that the means of programming
production are being reorganised, and under what relation. The remainder
of this section traces how the LPT tradition has built on the Marxian
vocabulary, attending to the programming-specific scholarship on which
this project expands.

Braverman (1974) furnishes the Marxian LPT framework through an
extensive study of 20th-century industrial production. His central
argument is that the development of capitalist machinery and managerial
technique tends to~\emph{deskill}~labour as capital progressively
subsumes the production process. Capital~\emph{absorbs}~the conceptual,
knowledge dimension of work into the production machinery and the
organisational structure of the workplace, dissolving what Braverman
calls the unity of conception and execution (1974, 51) and reducing the
worker to the executor of tasks whose intellectual content has been
captured in advance (113--26). His paradigm case, treated at length in
the book's chapter on machinery, is the numerically controlled machine,
which Braverman, citing industry assessment of his day, describes as
`probably the most significant new development in manufacturing
technology since Henry Ford introduced the concept of the moving
assembly line' (1974, 197). The machinist's tacit knowledge of feeds,
speeds, and tolerances is encoded into the tape, and later the computer
programme, that drives the tool, leaving the operator to load material
and monitor output (ibid., 197--205).\footnote{I adopt
  Braverman's~\emph{structural}~argument, that machinery can absorb the
  conceptual dimension of labour, without following his historical
  narrative about the degradation of specific trades.} For Braverman,
deskilling caused by machinery capable of absorbing workers' knowledge
translates to the diminishing bargaining power of workers, and by
extension the degradation in industrial working conditions. Scholars
since Braverman have contested the industrial-determinist character of
his account by foregrounding workers' responsible autonomy (Friedman
1977), the production of consent on the shop floor (Burawoy 1979, 82),
and the unevenness of managerial strategies in practice and outcome
(Wood 1986; Thompson 1993). Braverman nonetheless identifies a specific
point of interest that mobilises formal/real subsumption under capital
as he documents the transformative potential of \emph{machinery} within
the labour process by absorbing the worker's intellectual content into
the productive apparatus, which is paired with the managerial techniques
that absorption makes possible. The AI-IDE case therefore requires
examining whether the tool operates in this Bravermanian manner, and
what structures of managerial mediation it affords within professional
programming.

Sociologist Philip Kraft (1977), writing three years after Braverman's
deskilling provocation, argues in \emph{Programmers and Managers} that
the historical fragmentation of programming into hierarchical
specialisations should be understood as a \emph{managerial} deskilling
strategy that renders programming similar to the Taylorist paradigm of
factory labour, rather than a necessary response to the growing
complexity of computer systems (and problems). Through his fieldwork at
IBM and other early-adopting institutions of computer technology, Kraft
observed that conception was being progressively separated from
execution within programming itself; the translation process from human
intent to machinic effect was decomposed into professional \emph{roles}:
the analyst designs an architecture, the programmer specifies a
\emph{program}, the coder transcribes the program into machine
instructions (ibid., 13--18). Programming work thus becomes legible to
capital through a decomposition that subsequently allows it to be
controlled. Kraft's further contribution is to identify programming as
both an agent and an object of routinisation, afforded by the same
technology, or as he puts it, `{[}t{]}he deskiller deskilled' (1977,
52). Programmers helped automate the work of others by consolidating
recurring processes through computer instructions, but their own labour
process was also being dissected through the same managerial logic and
software.

Political economist and activist Joan M. Greenbaum nuances the
reorganisation claim from Kraft by shifting attention from the division
of programming roles to the emergent \emph{information systems} through
which the labour process is configured. In \emph{In the Name of
Efficiency}, Greenbaum (1979) posits `efficiency' as a managerial
rationality that makes the redesign of data-processing work appear as a
technical necessity. Her contribution is to show how technical systems
and organisational arrangements are designed together and function in
synergy: computerisation changes what workers do and makes it possible
for tasks to be decomposed, standardised, and justified through a
rhetoric of efficiency. In \emph{Windows on the Workplace}, Greenbaum
(1995) revisits the deskilling thesis across the longer history of
office computerisation, treating deskilling as \emph{uneven} rather than
uniform. While information systems can degrade work, intensify control,
and redistribute autonomy, their outcomes differ across industries,
workplaces, and the specific content of work. Returning to LPT more
broadly, Greenbaum bridges a step between Kraft and the AI-IDE case,
where control over the labour process is exercised not only through
occupational hierarchy but through the design of the instruments and
systems by which work and management are performed.

Later software-labour literature complicates the early Bravermanian
diagnosis by foregrounding programmer agency. Barrett (2001) surveys the
Australian information industry and shows that control over software
development work can operate \emph{hybridly} through product cycles,
deadlines, project organisation, and workers' own investment in the
work, which has resulted in fewer signs of worker struggle and
resistance when compared to other industries that leveraged direct
control or responsible autonomy (2001, 30; see also Friedman 1977). The
difference, she explains, is in part due to the technical complexity of
programming work that resists legibility to controlling forces (i.e.,
managers less literate with code), but is increasingly mitigated through
techno-managerial solutions such as high-level programming languages and
the delegation of management to skilled employees, which finds a
historical precedent in Greenbaum's fieldwork on how information systems
are deployed for efficiency. The programming labour-process critique
therefore turns to the enactment of uneven control through technical and
managerial techniques, rather than hastening toward determinist claims
of degraded skill and knowledge. While programming resists routinisation
and supervision because code production has been abstract, diverse, and
professionally defended, shifts in its productive instrument (the
AI-IDE) invite an updated intervention on how programmers' autonomy and
capitalist control materially manifest through those emergent
technologies.

Across this programming-specific corpus, the labour-process critique
converges on a shared diagnostic on the concrete ways capital seeks
control of programming. Like other forms of skilled labour, capitalist
control of programming work has rarely depended on direct supervision,
because its technical complexity resists managerial legibility. Capital
operates instead through the design of programming's productive
instruments and organisational forms, which Kraft traces in role
fragmentation, Greenbaum in information systems, and Barrett from hybrid
arrangements that fold workers' own investment into the control
structure. Returning to the constructive recursivity Kelty (2008)
observed in programming communities, the same recursivity now
\emph{captures} programmer agency rather than affording it when the
productive instruments are designed by capital rather than by the
community that uses them. Programmers' automating labour therefore
produces the managerial logic and software such as AI-IDEs by which
their own labour can be dissected. The next section specifies the
mechanism through which this mediated control proceeds at present:
\emph{platformisation}.

\section{1.3 Platformisation as
Mechanism}\label{ch1__platformisation-as-mechanism}

AI-IDEs are not standalone instruments. Their functionality is assembled
from infrastructures the IDE developer does not own, including LLMs,
orchestration layers, and adjacent systems of authentication and
subscription that mediate developer activity through proprietary
configurations. Platformisation enters the labour-process analysis of
AI-IDEs by \emph{construction}, for each of these dependencies is
entangled with platforms. The labour-process apparatus §1.2 developed
therefore meets, at the AI-IDE site, a structure of capitalist
dependencies and actors. This section traces the \emph{incentives} and
\emph{mechanisms} that platform actors exert through the means of
production on the programming labour process.

The structural entanglement of technological artefacts with
socio-economic actors has been long documented in platformisation
studies. Helmond (2015, 8) defines platformisation as the extension of
platform infrastructures into the web, rendering third-party content and
data `platform-ready' through APIs, embedded scripts, alongside
rhetorics of platform-afforded features that allow platforms to capture
and centralise activity occurring beyond their own boundaries. Her
analysis of Facebook demonstrates a dual movement of both \emph{outward}
extension, in which platform components are embedded in external sites,
and \emph{inward} datafication, in which the activity those components
capture is drawn back into the platform's proprietary infrastructure.
Poell, Nieborg, and van Dijck (2019, 5) subsequently broadened
platformisation to describe the penetration of corporate-owned
infrastructures, governance frameworks, and economic processes into
different economic sectors and spheres of life. They identify that
platformisation operates through the reorganisation of markets,
governance regimes, and everyday practices by tracing its effects in
journalism, game development, music, and other domains of cultural
production. Van Dijck, Poell, and de Waal (2018, 32) further coin three
platform \emph{mechanisms} through which the reorganisation proceeds:
\emph{datafication}, the conversion of activities into quantified,
storable, processable data; \emph{commodification}, the rendering of
activities or outputs as exchangeable economic units; and
\emph{selection}, the algorithmic or curatorial processes that determine
what is visible, available, or prioritised within a platform
arrangement.\footnote{I treat datafication, commodification, and
  selection as \emph{mechanisms} through which platformisation operates,
  following van Dijck, Poell, and de Waal (2018), rather than as
  defining properties of platforms as such. The same mechanisms can
  operate with different intensities and configurations across cases;
  Chapter 3 examines how each is instantiated in Cursor and Antigravity
  specifically.}

As a cultural and politically situated practice, programming itself is
also susceptible to platform configurations, which can be recognised as
a paradigm which I call the \emph{platformisation of
programming}.\footnote{The closest precedent for the term is Bounegru's
  (2024) \emph{platformisation of software development}, which analyses
  GitHub as the site at which software production has come to be
  organised around platform logics. Bounegru's analytical object is the
  social and infrastructural milieu surrounding code production,
  specifically GitHub repositories, rather than the act of writing code,
  which in her account remains outside the platform's explicit control.
  \emph{Platformisation of programming}, to my knowledge, is not yet an
  established term in the literature; I use it to designate the further
  argument by which platform mechanisms move \emph{upstream} to the
  coding interface.} Such platformisation has been documented in
programming at several points along its production and distribution
circuit. GitHub (acquired by Microsoft) organises version control and
code distribution as platform infrastructure, subjecting repository
hosting, issue tracking, and collaborative workflows to platform
governance and datafication (Burkhardt 2020; Bounegru 2024; Birkinbine
2020). App Stores govern the circulation and monetisation of finished
software through review policies, revenue-sharing arrangements, and
algorithmic ranking (Dieter et al.~2019). API and SDK govern what
third-party developers can build on platform infrastructures and under
what terms. van der Vlist et al.~(2022, 5) demonstrate how Facebook's
API evolved as a governance instrument that progressively constrained
developer and researcher access, while Pybus and Coté (2024, 3) trace
how mobile SDKs position developers within proprietary data
architectures. Cloud compute providers (Amazon Web Services, Google
Cloud, Microsoft Azure) supply the hardware and orchestration
infrastructure on which software deployment increasingly depends, a
dependency van der Vlist, Helmond, and Ferrari (2024, 1) document as
constitutive of contemporary AI systems under the rubric of `Big AI'.

Srnicek (2016, 43) provides a political-economic account of platforms as
`digital infrastructures that enable two or more groups to interact',
characterising them as businesses oriented toward the extraction and
monetisation of data as their primary asset. Platform capitalism, on
Srnicek's account, is a mode of \emph{accumulation} in which value is
generated through the ownership and control of the infrastructure on
which interaction depends, and through ongoing platform development
sustained by data (importantly, as raw material) generated through such
interactions. His concept links the technical mechanisms of platforms
described by Helmond (2015) to the property relations analysed by Marx;
platforms accumulate value because they \emph{own} the means through
which interaction (and, I argue, production) is conducted, and because
they capture the data that interaction generates as a proprietary
resource.

Mackenzie's (2019, 1) account of the shift `from API to AI' documents a
more recent technical character of platformisation. Where APIs exposed
relatively discrete and inspectable operations, machine learning
introduces what Mackenzie calls a `constitutive opacity': the reasons
one output is produced rather than another become architecturally
inaccessible because the model's behaviour is an emergent property of
training data and learned parameters rather than a set of explicitly
coded rules.\footnote{The shift may be further illustrated by analogy:
  if platforms are understood as network-makers, the API era of platform
  programmability is analogous to building railway infrastructure ---
  the connections are explicit, inspectable, and reusable, and any party
  with the right credentials can route traffic across them. The
  prediction era Mackenzie describes is analogous to the dispatching and
  allocation that runs on top of the rails, dictating which trains go
  where, on what timetable, and for which passengers, with the routing
  itself allocated through learned patterns comparable to platform
  algorithms.} This opacity obscures both the data flowing into platform
mechanisms and how publics can, in turn, account for the effects
performed by those mechanisms. When datafication, commodification, and
selection are increasingly performed by algorithmic systems, the
operations become harder to audit, contest, or govern (Pasquale 2015, 3;
Campolo and Crawford 2020, 3). AI-IDEs introduce this opacity into the
means of production by using LLMs for their core functionality, at the
site where the developer works. The developer's activities are mediated
through technical systems whose outputs cannot be referred back to an
inspectable procedure, where assistance arrives as the consequence of
training data, parameter settings, and stochastic inference, the
interaction of which is recoverable, if at all, only at the level of
outputs. The technical translation as the developer's productive
practice (intention rendered into machinic effect through symbolic
layers) now passes through a layer whose operation is partly unknowable.

Across the documented cases, the \emph{platformisation of programming}
has been operating at points \emph{downstream} of code production and
its instruments: GitHub governs code after it has been written; App
Stores govern software after it has been built; API and SDK governance
shapes what can be built on a platform, but the act of building occurs
within the developer's own environment in most scenarios, on an IDE. The
\emph{locale} where developer intention encounters translating layers
and the labour process begins has therefore remained outside
platform-oriented critique. AI-IDEs extend platformisation to that site,
bringing datafication, commodification, and governance to the point
where code is written rather than to the points where it is stored,
circulated, or deployed. This thesis therefore accounts for the latest
and most upstream expansion in the platformisation of programming as an
ongoing process.

\section{1.4 Sociotechnical Imaginaries and the Production of
Consent}\label{ch1__sociotechnical-imaginaries-and-the-production-of-consent}

The preceding sections have established two scopes of different
granularities through which AI-IDEs can be analysed. A third scope
concerns the body of \emph{discourse} accompanying the reorganisation of
programming's productive instruments, propagated by IDE operators and
model providers, that frames the reorganisation as desirable,
inevitable, and beneficial. While such discourse can appear external to
the product, it is a facilitating condition of AI-IDEs' adoption.
Developers choose to use AI-IDEs, and the terms under which they do so
are shaped by the visions of programming's future that the tools'
producers articulate and embed in their products. Accounting for this
discursive dimension requires a concept that can hold together the
\emph{communicative} and the \emph{interactive} materials, without
collapsing one into the other.

Jasanoff and Kim (2009, 120) introduced the concept of
\emph{sociotechnical imaginaries} (SI) to name `collectively imagined
forms of social life and social order reflected in the design and
fulfilment of nation-specific scientific and/or technological projects'.
Their original formulation, developed through a comparative study of
nuclear power programmes in the United States and South Korea,
emphasised that imaginaries are co-constitutive: they shape how
technologies are designed, funded, regulated, and adopted, and they are
shaped in turn by the material constraints of the technologies they
accompany. Jasanoff (2015, 4) subsequently revised the definition to
describe imaginaries as `collectively held, institutionally stabilized,
and publicly performed visions of desirable futures, animated by shared
understandings of forms of social life and social order attainable
through, and supportive of, advances in science and technology'. The
revised definition distinguishes the concept from adjacent terms such as
\emph{frames} or \emph{narratives}. Imaginaries carry specifically a
\emph{temporal} dimension by projecting futures and prescribing courses
of action oriented toward those futures, which allows imaginaries to
\emph{mobilise} discourse with the allocation of resources and the
adoption of practices, a capacity that frame/discourse analysis,
oriented primarily toward communicative content, does not share (Mager
and Katzenbach 2021, 4).

SI as a concept was originally tied to nation-state actors, but
subsequent work has extended it to corporate actors, civil society
organisations, and research communities (Jasanoff 2015, 4; Mager and
Katzenbach 2021, 4). Mager and Katzenbach argue that digital technology
imaginaries are characteristically \emph{multiple}, \emph{contested},
and \emph{commodified}: they circulate as market resources, deployed by
corporate actors to position products, recruit users, and foreclose
alternative configurations. They observe that technology companies have
increasingly taken over the imaginative power of shaping future society,
partly absorbing public institutions' ability to govern those futures
through rhetoric, proprietary technologies, and market dominance.
Sadowski and Bendor (2019, 1) demonstrate the future-shaping power of
companies in the case of urban planning. Their close reading of primary
source material produced by IBM and Cisco traces the `smart city' as a
corporate sociotechnical imaginary, identifying three functions the
imaginary serves: it organises diverse corporate ideas and initiatives
into a coherent vision, sells and disseminates that vision, and crowds
out alternative arrangements of smart urbanism. Van Es and Poell (2020,
3) narrow the concept further to platforms, defining \emph{platform
imaginaries} as 'the ways in which social actors understand and organise
their activities in relation to platform algorithms, interfaces, data
infrastructures, and business models that, in AI-IDEs, take the form of
LLMs, conversational surfaces, orchestration layers, and governing
regimes. Taken together, the extension to corporate actors and the
narrowing to platforms establish that imaginaries operate beyond the
state's projection of national futures, as instruments of market
positioning and institutional sense-making. Imaginaries operate at the
level of broad corporate visions of technological futures, and at the
more proximate level of the platform-specific imaginaries through which
users come to encounter the platform's productive arrangements.

The emerging literature on AI imaginaries constitutes an adjacent field
which requires disambiguation from imaginaries specific to AI
\emph{applications}. Richter, Katzenbach, and Schäfer (2023, 217) survey
how the concept of sociotechnical imaginaries has been applied to
artificial intelligence, noting that existing work has focused on a
limited set of national contexts, societal fields, and stakeholder
types, primarily examining how `AI' as a broad sociotechnical category
is discursively constructed by states, publics, media, and industry.
Bareis and Katzenbach (2021, 2) analyse national AI strategies across
North America, Asia and Europe, arguing that these documents function as
hybrids of policy and discourse, simultaneously describing attainable
futures and prescribing the actions deemed necessary to reach them.
Bareis and Katzenbach further distinguish between AI \emph{narratives},
which are similar across national contexts (inevitability, disruption,
international competition, economic opportunity), and AI
\emph{imaginaries}, which differ substantially between countries,
reflecting distinct political cultures and institutional arrangements.
Adjacent work by Campolo and Crawford (2020, 3) identifies a discursive
pattern from AI companies they call `enchanted determinism', as the
condition in which AI systems are simultaneously presented as
deterministic (`natural' advancement of technologies) and enchanted
(mysterious and beyond human comprehension). Enchantment, they argue,
shields the creators of AI systems from accountability, while
deterministic power intensifies processes of classification and
control.\footnote{The distinction between imaginaries and
  \emph{ideology} warrants brief clarification. Ideology, in the broadly
  Althusserian sense, implies a distorting representation that conceals
  real relations. The imaginary concept operates differently, for it
  treats the vision as generative rather than concealing. The
  productivity discourse around AI-IDEs is not false; developers using
  these tools do produce code faster under many conditions. The
  democratisation claim is likewise not entirely fictitious; people
  without formal programming training can, under some conditions,
  produce increasingly functional software. My analytical task is to
  trace how a genuine experience of enhanced capability is bound to
  specific conditions of enclosure, and how the imaginary
  \emph{naturalises} those conditions as inseparable from the capability
  itself. Chun's (2011, 59) own formulation is compatible with this
  reading. She argues that interfaces are `functional \emph{analogs}' to
  ideology (emphasis added), not that they \emph{are} ideology, and that
  their analytical interest lies in their capacity to structure practice
  and subjectivity rather than in an arbitrary logic of persuasion or
  deception.}

While AI-IDEs inherit elements of the broader AI discourse, they
constitute a different analytical category as \emph{applications} when
compared to the discussions of AI as \emph{infrastructure} (van der
Vlist et al.~2024, 13). The imaginary that AI-IDEs propagate is a vision
of what programming practice \emph{should} become, and how AI
technologies may be applied to realise that vision. AI-IDEs thus carry
an imaginary that is both downstream of broader AI-associated discourses
\emph{and} a concrete expression of AI technologies that recursively
informs how the public perceives and envisions AI in the future. The
difference between \emph{infrastructural} and \emph{applicational}
imaginaries is also visible through their stakeholders, subjects, and
the scope of anticipated futures: for AI-IDEs and AI-driven coding
products, their immediate stakeholders are software operators and model
providers (such as Anysphere and Google) rather than nation-states.
Their addressees are professional developers and engineering teams, and
their concerns are less directly addressed to publics or policymakers.
Likewise, their projected future concerns the organisation of a specific
labour process over broader societal transformation. AI-IDE marketing
participates in the enchanted determinism that Campolo and Crawford
describe (presenting the tools as reliably productive, or
\emph{determining}, which justifies the continuous payment model as
necessary; and as too transformative to resist, or \emph{enchanting},
which repels the question of alternative configurations), deploying the
same narratives that circulate in national AI strategies. But the
\emph{imaginary} is not reducible to those shared narratives: it is
specific to the programming practice and its workplace in at least three
ways. The productivity imaginary positions AI-IDEs as an accelerating
force in programming work, where developers become dramatically more
efficient, which to capital translates to more code under the same wage
and work time. The democratisation imaginary claims that programming is
now accessible to anyone who can describe an outcome in natural
language, a vision traceable through decades of Silicon Valley rhetoric
in which technological tools are figured as instruments of universal
empowerment (Turner 2006, 262). The inevitability imaginary frames
AI-integrated development as the direction of history, a future arriving
regardless of individual preferences, in which developers who do not
adopt the tools risk professional obsolescence.\footnote{The AI-IDE
  democratisation vision intersects with the enchanted determinism
  pattern Campolo and Crawford (2020, 3) identify: `anyone can code'
  implies that the tools' capabilities are so powerful as to obviate the
  need for specialist knowledge, a claim that simultaneously markets the
  product and mystifies the conditions of its operation.}

Applied AI imaginaries (in our case, AI-IDEs) further differ from
infrastructural imaginaries in their medium of circulation beyond
communicative materials. National AI strategies circulate through policy
documents, and smart city imaginaries circulate through corporate
reports and municipal partnerships; in comparison, AI-IDE imaginaries
circulate through comparable channels (marketing blogs, product
announcements, enterprise pitch decks), but they also circulate through
a channel that is interactive and materially concrete: the software
product itself. A further mechanism of enacting imaginaries is then at
work through the interface, allowing us to ground discursive imaginaries
in the practices of everyday use. Chun (2011, 66--67) identifies this
mechanism in her analysis of graphical user interfaces (GUIs). GUIs, she
argues, offer users an imaginary relationship to their hardware, produce
`users' as subjects through interface conventions and defaults, and
structure the visible and the invisible in ways that make contingent
technical arrangements appear as natural conditions of use. Software,
under this understanding, \emph{configures} its user through interfaces
(Chun 2011; Grint and Woolgar 1997, 65-74). It names users, offers them
a pre-configured space of agency, and constrains the imaginable through
what it renders accessible and hides from view. The AI-IDE imaginary
therefore requires a methodology that can account for both its discourse
and its concrete functioning, since imaginaries are not only articulated
in Anysphere's blog posts or Google's product documentation, but also
materialised in the interfaces that programmers use for work.

A useful concept bridging the notion of imaginary with labour-process
theory is \emph{consent}. Marx's account of the wage relation frames the
worker entering production as a `free' subject who willingly alienates
their labour-power (Marx 1976 {[}1867{]}, 270--280); the capital--labour
relation, unlike feudalism or slavery, cannot proceed by direct
coercion. The question for capital becomes how to produce and secure
workers' consent at scale. Burawoy (1979, 79--94) demonstrates through
shop-floor work that consent is actively \emph{manufactured} through the
organisation of the labour process itself, which offers workers a
structured experience of individual agency within constrained conditions
and portrays capitalist incentives as social recognition and individual
motives. The AI-IDE imaginary performs an analogous function at the
level of market adoption rather than shop-floor organisation, by
\emph{combining} the productive instrument \emph{with} the discourse
that surrounds it. The instrument produces real capability while the
discourse frames the conditions attached to that capability as its
natural preconditions rather than as profit-driven arrangements. The
imaginary converts enclosure into empowerment by bundling the former as
the condition of the latter, creating an assemblage harder to contest on
two related grounds. The operators of AI-IDEs converge with (or depend
on) platform companies whose imaginative reach already extends across
socio-economic spheres; the AI-IDE imaginary therefore inherits the
rhetorical weight of the broader technological visions these companies
propagate in adjacent spheres, and contributes to a wider imaginative
force that no single product could sustain on its own. AI-IDEs thus
contribute to an imaginary both \emph{functional} (the instrument's
capability) and \emph{ideological} (the discourse around it) which
resists critique derived from either side alone. In a market where these
companies are dominant, the bundled imaginary reaches the developer not
as contested discourse but as embedded in software they are already
using. It then becomes the developer's working condition before any
alternative becomes thinkable; displacing such an imaginary would
require displacing not only a narrative but the concrete instrument
enacting it.

On this reading, \emph{imaginary} is the operative mechanism through
which the technical and governing conditions of AI-IDE use come to be
lived as the natural conditions of enhanced productivity, producing
workers' consent to arrangements that might otherwise be contested. With
the imaginary now in place, I have assembled three analytical dimensions
to account for the reorganisation of programming labour in relation to
AI-IDEs: technical locale, governing conditions, and imaginary.

\clearpage
\begin{figure}[p]
\centering
\vspace*{\fill}
\includegraphics[width=\textwidth,height=0.78\textheight,keepaspectratio]{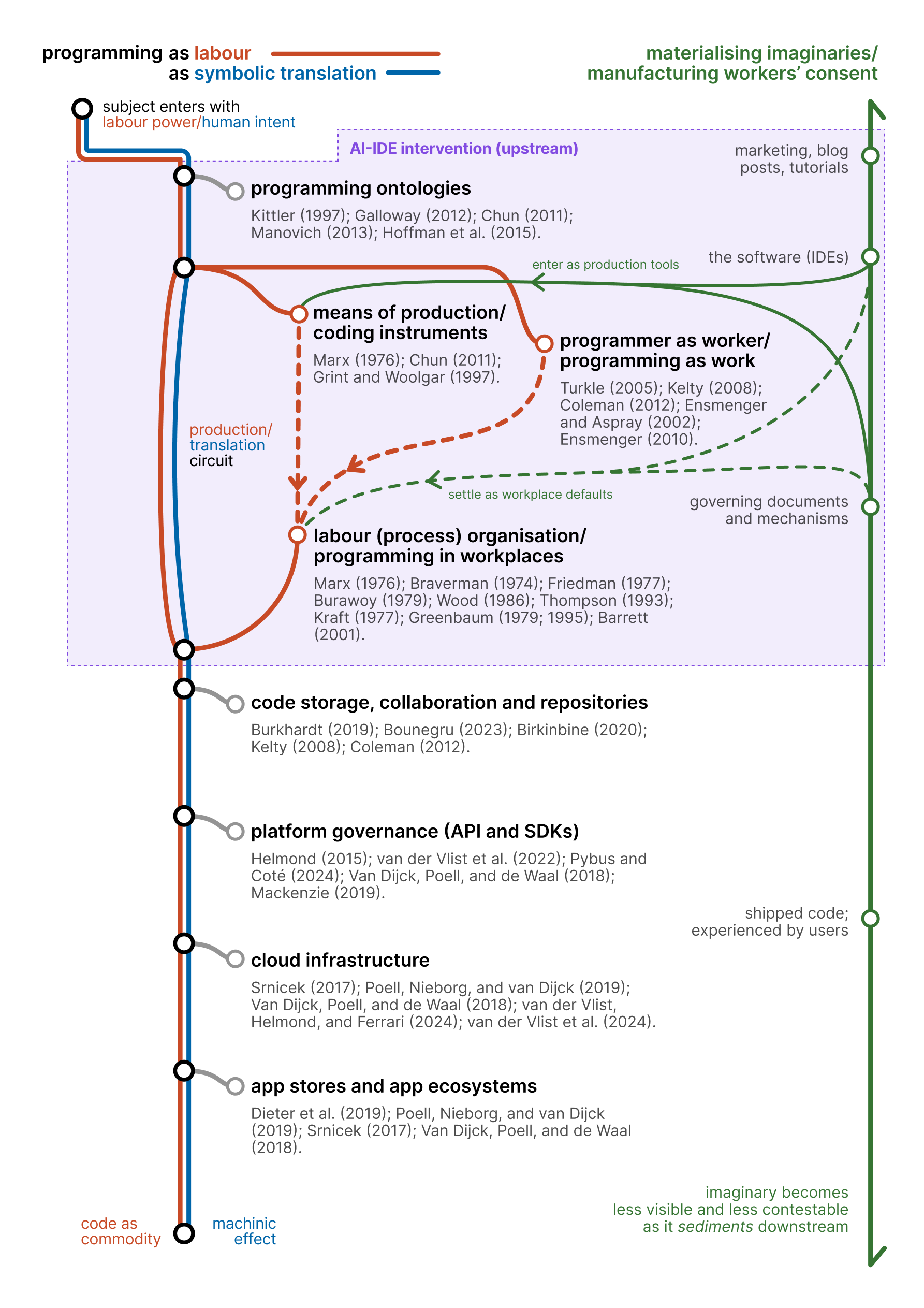}
\caption[Mapping the intention-to-commodity spectrum]{\textbf{Mapping the Intention-to-Commodity Spectrum.} Existing scholarship and this thesis's intervention along the shared labour-process and translation circuit.}
\label{fig:ch1-intention-to-commodity}
\vspace*{\fill}
\end{figure}
\clearpage

\section{1.5 From Intention to
Commodity}\label{ch1__from-intention-to-commodity}

The labour process, as described earlier, has a \emph{directional}
structure, where labour power (the developer's capacity to produce
software) is applied to raw material (requirements, specifications,
existing codebases) through instruments (such as the IDE) to yield a
product (functioning software that enters circulation as application,
service, or infrastructure). Programming understood as translation has a
similar directionality: at one end stands the developer's intention, the
purpose or specification before it has been issued to any machine; at
the other stands machinic effect, the output of executable code. Between
the two lies the mediating apparatus through which intention becomes
effect. The two structures describe the same production process, one
through political economy, and the other in the language of
human-computer interaction. Aligning them produces a single analytical
spectrum running from \emph{intention} (where labour power is first
applied and the translation process begins) to \emph{commodity} (where
the product enters circulation and the translation process terminates in
machinic effect) that allows one to situate existing literature and
identify areas for intervention.\footnote{The spectrum is an analytical
  device. In practice, the poles are not discrete stages through which a
  programmer moves in linear order; developers move back and forth
  between intention, implementation, testing, and revision; the
  distinction between upstream and downstream should be noted as a
  matter of analytical emphasis rather than strict chronology. The
  spectrum's contribution lies in making visible \emph{where along the
  production circuit} different forms of platform intervention and
  scholarly attention have been concentrated, and where they have
  \emph{not}.} \textbf{Figure 1} maps the convergence developed across
this chapter. The red line represents programming as a labour process;
the blue line represents programming as symbolic translation. The black
nodes mark analytical checkpoints along that shared circuit; the grey
branches link each body of literature to the checkpoint at which it has
concentrated.

Plotted against this circuit, existing scholarship surveyed in this
chapter distributes unevenly across its checkpoints. I situate critical
software studies and media-theoretical accounts of code at programming
ontologies; ethnographic and historical studies of programming at the
programmer as subject and programming as practice; labour-process theory
and software-labour studies at workplace organisation and managerial
control. Further downstream, platform studies has analysed repositories,
API and SDK governance, cloud infrastructure, and app stores as sites
where software is stored, governed, circulated, and monetised.
Platformisation has thus most extensively analysed \emph{after} code
stabilises as object or commodity. The green line marks the movement of
sociotechnical imaginaries and the manufacture of consent as a separate
category of analysis originating from actors \emph{external} to
programmers \footnote{I use `external' here to mark the position of
  platform actors and AI-IDE producers relative to the developers whose
  labour these tools configure. Such actors are themselves dependent on
  programming labour to build and maintain their platforms; the
  distinction is one of incentive and institutional position, rather
  than any ontological independence from programming.}. They materialise
across the circuit in different \emph{modalities}: first as discourse
(e.g., marketing, blog posts, tutorials, and product visions); then as
software (interfaces), and as governing documents and
mechanisms.\footnote{The distinction between \emph{software interfaces}
  and \emph{governing documents and mechanisms} is methodological.
  Interfaces are made legible through walkthrough; governing documents
  through close reading and mapping. In practice, the developer
  encounters the two as a totality.} The modalities target different
sites of programming. Marketing discourse has the potential to reach the
developer-as-subject \emph{before} they empirically encounter the tool,
while the interface and governing documents surface only \emph{within}
the production process, which subsequently settle as workplace defaults
and organisational norms that the IDE operator does not directly
influence, but follows as the worker and capital adapt to the
encountered material. As these arrangements move downstream, their
contestable, discursive character becomes less visible because they
sediment into material and institutional defaults.

The purple region marks the upstream zone in which my project
intervenes. The region is not a \emph{gap} of research, since
programming ontologies, programmer subjectivity, labour-process theory,
and interface studies have all attended to parts of it; rather, the
region denotes an emergent site of intervention as AI-driven coding
tools (such as AI-IDEs) gain popularity. AI-IDEs bring platform
mechanisms, AI infrastructure, contractual governance, and
sociotechnical imaginaries into the production apparatus itself, at the
upstream point where developer intention is first translated into code
and the conditions of the labour process are materially configured. The
politics introduced here therefore differ from downstream platform
governance, since they act \emph{before} code becomes legible as
repository, application, or commodity.

This chapter develops three analytical dimensions to examine the
upstream site of AI-IDE mediated programming. \emph{Technical locale}
traces the material configuration of the means of production/translation
layers, such as dependence on remote model inference, orchestration
layers that process developer inputs, persistent connectivity
requirements, and data capture systems that condition AI assistance.
\emph{Governance} traces the contractual and policy conditions under
which access to the means of production is granted, including
subscription tiers, usage metering, identity requirements,
data-processing policies, and adjacent terms imposed by IDE operators
and model providers. \emph{Imaginary} traces the discursive and
operative mechanism through which the arrangement is naturalised. The
three dimensions are analytically distinguishable but, at the production
interface, encountered together. The AI-IDE, scoped as \emph{software}
\emph{and} \emph{discourse} can therefore be read across the three
dimensions and contributes to a convergence that is specific to the
upstream site's politics. Together, they pave the way to an examination
of what happens when the means of programming production are reorganised
under platform-capitalist arrangements.

\chapter{Chapter 2:
Methodology}\label{ch2__chapter-2-methodology}

\markboth{Chapter 2}{Chapter 2}

\section{2.1 Technography as
Methodology}\label{ch2__technography-as-methodology}

AI-integrated development environments are emergent, rapidly evolving
objects whose operating mechanisms are partially opaque by design. As
such, established methodologies in platform studies, software studies,
or science and technology studies offer useful starting points but
require re-orientation. The approach developed in this chapter is
\emph{technographic}: I follow van der Vlist, Helmond, and Ferrari's
(2024, 4) formulation of technography as `a descriptive and interpretive
approach' that `critically analyses the structural and operational
aspects of technical systems', conducted by `directly reading various
publicly available documents generated by and related to technical
systems' such as technical documentation, marketing discourse, and blog
posts, while `maintaining a critical stance toward promotional language
or industry jargon found in these materials' (ibid.). Technography in
this formulation draws on a wider genealogy in critical platform and
algorithm studies (Bucher 2016; Mackenzie 2019; van der Vlist et
al.~2022) and stands within a recent methodological turn that approaches
AI as a platform infrastructure to be studied through institutional and
material traces rather than as a technical novelty to be assessed
against speculative futures (van der Vlist, Helmond, Luitse, et
al.~2024). Such an approach produces, for the present thesis, a situated
reconstruction of how AI-IDEs declare themselves to their users, how
those declarations are conditioned by underlying infrastructural and
contractual arrangements, and where the gap between declaration and
operation opens onto the questions of labour-process and platformisation
developed in Chapter 1.\footnote{Technography has circulated in science
  and technology studies and media studies in related senses; I follow
  the consolidated formulation in van der Vlist, Helmond, and Ferrari
  (2024), which orients the approach toward AI infrastructure
  specifically. Unlike ethnography, the approach does not rest on
  participant observation of developers at work; §2.5 develops the
  resulting limit on what the thesis can claim.}

The technographic orientation is suited to AI-IDEs because the object
carries opacity in two flavours. The first is intentional and
architectural: the orchestration layer that translates a developer's
natural-language request into executable code is \emph{proprietary} and
only partially disclosed by the operators, which invites explorative
mapping. The second is inherent and algorithmic: AI-IDEs depend on large
language models whose internal operation is not legible at any layer of
the system, since the relevant mechanism (the model's learned latent
representation) resists explicit observation, which invites locating
where such opacity concretely intervenes in programming through AI-IDEs.
Neither flavour is new to digital platforms more broadly. Proprietary
architectures and machine-learning systems are familiar features of
social media platforms, search engines, and app stores, and critical
platform and algorithm studies have developed a sustained methodological
vocabulary for working with both.

Bucher (2016, 2--3) argues that algorithmic systems as `black boxes'
must be known through their effects, interfaces, and surrounding texts
as opposed to pondering transparent access to their operations. As §1.3
established, Mackenzie (2019, 1) names this condition \emph{constitutive
opacity} and traces its emergence as platforms shift from API-mediated
programmability toward prediction. AI-IDEs inherit such constitutive
opacity within their software configuration. Rieder and Hofmann (2020,
9) translate the algorithmic diagnosis into a method, proposing
\emph{observability} as a corrective to the transparency-driven strategy
of `opening the black box' that opacity frustrates. An
observability-driven approach starts with a pragmatic stance that takes
surface materials (interfaces, developer documentation, publicly
available data) seriously as \emph{messages} (ibid., 9, 14--16),
generating knowledge \emph{in situ} because algorithmic systems are
spatially and functionally distributed and resist being taken as
`single, clear-cut, and stable entities' (ibid., 9). Van der Vlist,
Helmond, and Ferrari (2024, 1) demonstrate the productivity of this
stance for contemporary AI infrastructures, reading the documentation,
technical specifications, and product offerings of cloud-AI providers to
reconstruct what they call the `industrialisation of artificial
intelligence' and its threefold architecture `stack' (models,
infrastructure, application) without requiring access to proprietary
internals (ibid., 13).

At the production interface, the proprietary orchestration and the
probabilistic model operate together, and the methodology suited to such
an object treats this doubled opacity as a condition to describe rather
than an obstacle to circumvent.

Where Mackenzie's `constitutive opacity' points at the architectural
condition of contemporary AI systems, Dourish and Button (1998, 14)
supply a vocabulary for what is at stake at the level of \emph{use}
through the pairing of \emph{abstraction} and \emph{accountability} in
information systems. Computational abstractions, on their account,
present clean interfaces that selectively hide their underlying
mechanisms, functioning as `black boxes'. The methodological question
for an interactive system is what it makes \emph{accountable} to the
user and what it conceals. Writing of much simpler systems, Dourish and
Button proposed that systems could be designed so their abstractions
remained \emph{accountably} opaque, with their own operation reflexively
available to inspection (1998, 17). AI-IDEs intensify their diagnostic
but perhaps complicate how such systems \emph{can} be accounted for: the
latent representations through which LLMs produce code are not
inspectable even in principle, so the abstraction is, in Dourish and
Button's sense, \emph{unaccountable} by construction.\footnote{Dourish
  and Button's proposal was situated within the broader
  ethnomethodological commitment to studying members' situated
  production of accountable action. My appropriation is selective and
  does not import that wider methodological stance, which would sit
  uneasily alongside the political-economic frame developed in Chapter
  1.} The walkthrough component of this study (detailed in §2.4) is
structured to address that unaccountability, asking what each IDE makes
accountable to the developer, where the abstraction fails, and what
agency the developer has to make sense of a partly unaccountable system.

A technographic approach, broadly, works with what is available:
provider documentation, interface surfaces that render its conditions
actionable, and the software-in-use sessions I conduct and document. I
treat these materials as empirical entry points into AI-IDEs as
expressions of an underlying sociotechnical arrangement, and the
tensions between them (what is promised against what is enacted, what is
visible against what is screened) as analytically productive. My study
is therefore interpretive \emph{and} critical. It reconstructs how
AI-IDEs reorganise programming as a labour process by redistributing
control over productive tasks and knowledge, and reads that
reorganisation through the labour-process and platformisation
vocabularies developed in Chapter 1.

\section{2.2 Three Categories, Two
Cases}\label{ch2__three-categories-two-cases}

Before selecting cases, the broader landscape of AI-driven coding tools
requires mapping. While products under this emergent category are
diverse and rapidly evolving, this section contributes a working
taxonomy of three categories distinguished by the relationship each
establishes between the tool, the developer, and the existing productive
environment (\textbf{Figure 2}).

\begin{figure}[H]
\centering
\includegraphics[width=0.78\textwidth,keepaspectratio]{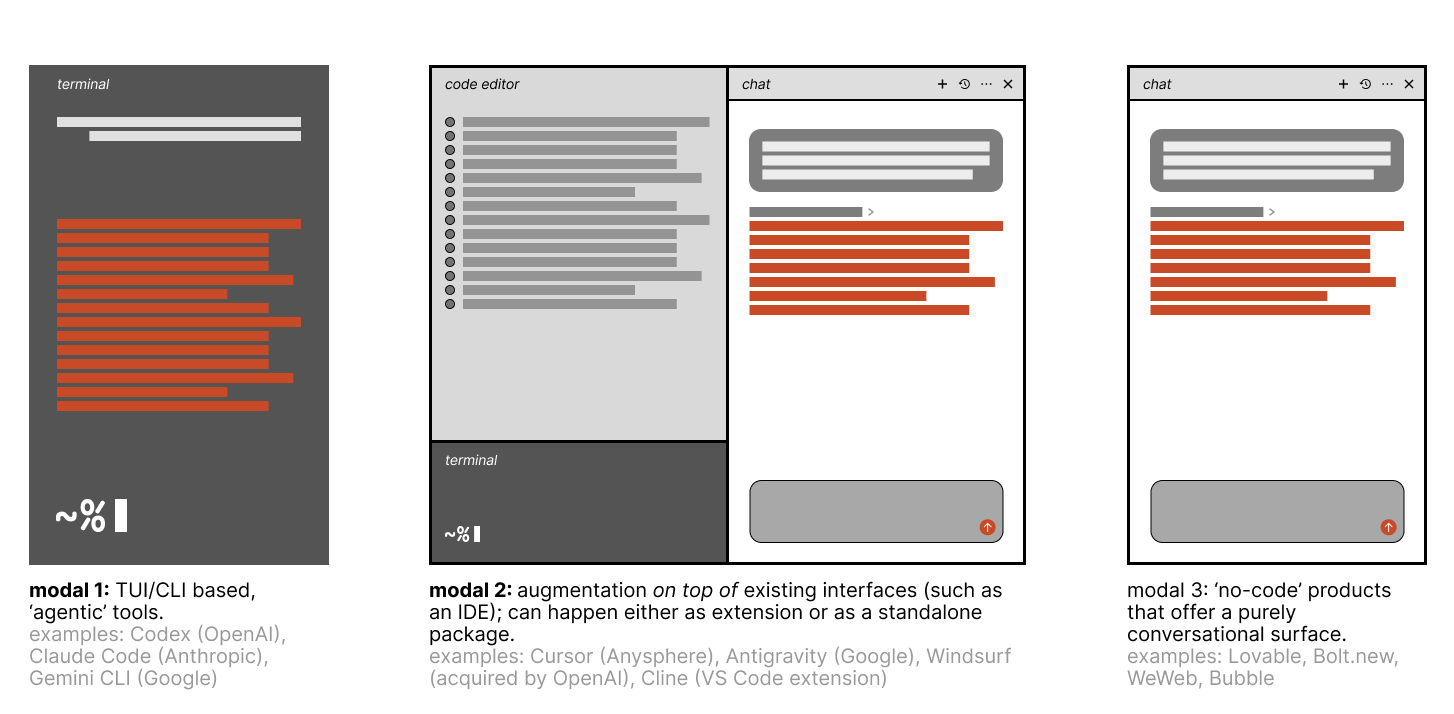}
\caption[Three categories of AI-driven coding tools]{\textbf{Three Categories of AI-Driven Coding Tools.} A working taxonomy of the three tool categories.}
\label{fig:ch2-three-categories}
\end{figure}

The first category comprises \emph{agentic command-line tools}. This
category concerns terminal-based packages such as OpenAI's Codex and
Anthropic's Claude Code that operate outside existing IDEs and conduct
multi-step coding tasks through the command line. Interacting with such
tools typically involves traditional commands as well as natural
language requests in a command-line environment, which presuppose a
developer comfortable with terminal interfaces and willing to delegate
execution to an agent without the visual scaffolding of an editor
environment.\footnote{The thesis focuses on standalone AI-IDEs (Cursor
  and Antigravity) over AI coding extensions because the standalone form
  represents a more complete platform configuration, where the provider
  controls the entire editor distribution, and not only the AI layer
  within someone else's environment.}

The second category, which this thesis investigates, comprises
\emph{AI-integrated development environments} that augment a familiar
code editor with conversational AI capabilities such as chat-based
assistance, code generation, and, increasingly, tool use. This category,
at the time of writing, takes two forms: \emph{Standalone AI-IDEs} such
as \emph{Cursor} and \emph{Antigravity} are full editor distributions
forked from Code-OSS, offered as self-contained applications that bundle
their own AI infrastructure alongside the inherited editor
functionalities. \emph{AI coding extensions} such as \emph{GitHub
Copilot}, \emph{Codeium}, and \emph{Cline} operate within existing VS
Code or Code-OSS distributions. These extensions circulate through
extension marketplaces and deliver comparable AI capabilities such as
chat, code completion, and agent-assisted editing without requiring the
developer to install a new editor. Both forms maintain clear continuity
with the previously existing instruments described in Chapter 1,
inheriting the interface conventions, workspace metaphors, and extension
ecosystems of traditional IDEs while adding AI capabilities.

The third category features \emph{natural-language-to-product tools}.
Products such as \emph{Lovable} and \emph{Bolt} collapse the entire
development workflow into a conversational interface, allowing users
without programming training to describe an application in natural
language and receive a deployed product. These tools are oriented toward
a different population with a different relationship to code, where the
user need not read, understand, or maintain the generated output, and
the interface does not prioritise the code editor as the primary domain
of user interaction.

The three categories are not exhaustive, and hybrid forms continue to
emerge. AI-IDEs make the reorganisation of programming labour observable
because the developer's existing productive practice becomes the site of
intervention. Agentic command-line tools and natural-language-to-product
tools bypass the IDE and the professional demographic it organises;
analysing those categories would require a different framework, oriented
toward a broader genealogy of programming. Professional programmers who
spend their working hours in VS Code or similar editors are the
addressees of both standalone AI-IDEs and AI coding extensions, and that
continuity gives the study a legible, comparable environment built on
tools developers already use.

Two specific products structure my empirical inquiry: \emph{Cursor},
developed by Anysphere, and \emph{Antigravity}, developed by Google. The
selection is warranted by their prominence, shared technical lineage,
and the analytical purchase that comparability provides. Both products
are widely adopted. Cursor reports adoption by more than half of the
Fortune 500 companies (Cursor Team 2025a; 2025b), and Google states that
Antigravity is the same tool Google's developers use internally to build
their products. Both IDEs are Code-OSS forks (which is the same source
that VS Code builds on), and the shared editor interface produces a
broadly comparable user experience.\footnote{Code-OSS is the
  MIT-licensed open-source project from which Microsoft builds Visual
  Studio Code. Microsoft's distributed product includes proprietary
  components (telemetry, marketplace access, branding) not present in
  Code-OSS. Both Cursor and Antigravity fork Code-OSS and substitute
  their own AI infrastructure, identity systems, and governance
  arrangements while inheriting the editor architecture. The analytical
  significance of the shared lineage for the enclosure argument, namely
  that collectively maintained productive instruments are being
  reorganised as proprietary services, is developed in Chapter 1 (§1.1,
  §1.2).} With their substrate held relatively constant, differences in
how each product organises AI assistance, governs access, captures data,
and commercially positions itself become analytically productive as
variations in platform configuration. Given that VS Code is used by over
73 per cent of professional developers (Stack Overflow 2024), and that
this demographic will increasingly encounter AI-IDEs (evidenced by VS
Code's own bundling of GitHub Copilot in 2024), Cursor and Antigravity
stand as critical empirical sites capable of yielding findings with
direct implications for the broader reorganisation of programming
labour.

The two products diverge productively in their operation model by
involving different platform actors. While Anysphere recently began
developing proprietary models, Cursor predominantly operates as a
brokerage platform, mediating developer access to models supplied by
Anthropic, Google, OpenAI, and other providers through its own
orchestration layer. Google occupies a different position. Antigravity
is a vertically integrated arrangement within Google's broader
infrastructure stack, consolidating the IDE, identity system, browser
tooling, subscription tier, and inference infrastructure under a single
corporate operator that also develops the models (the Gemini family) on
which the IDE depends. The two configurations therefore reveal shared
tendencies (datafication of developer activity, subscription-based
metering, cloud dependency) while demonstrating that the platformisation
of programming can proceed through distinct market positions.

Chapter 1 defines the three analytical dimensions through which the
empirical chapters proceed; this section specifies how each dimension
can be operationalised with the technographic method. \emph{Technical
locale} is read through technical-operational documentation and through
documented software sessions, where the configuration of remote
endpoints, orchestration layers, connectivity requirements, and
data-capture systems is declared in the materials and observable in use.
\emph{Governance} is interpreted through governance and contractual
texts and through the interface surfaces that translate those texts into
actionable conditions during onboarding and use. \emph{Imaginary} is
legible through marketing and pedagogical materials, product
communications, and interface defaults, where the projected futures of
programming are articulated and embedded in the structure of use. The
three readings converge on the same arrangement from different empirical
entry points: the imaginary becomes legible through discourse and
operative at the interface; the technical locale is the material
infrastructure that sustains that operation; governance is the
contractual regime conditioning access to both former dimensions.

\section{2.3 Corpus, Documentation, and
Instrument}\label{ch2__corpus-documentation-and-instrument}

The empirical corpus is organised in three groupings, each necessary for
a different reason: documentary materials capture provider claims and
formal conditions; software-in-use materials capture how those claims
are enacted or frustrated in practice; historical traces capture how the
object changes over time.

Documentary materials include three kinds of texts. Promotional and
pedagogical materials, including marketing pages, launch announcements,
tutorials, demos, and technical blog posts, show how providers frame
their products, what capabilities they foreground, and what forms of use
they cultivate. Governance and contractual materials, including terms of
service, privacy policies, security pages, usage policies, quota
descriptions, pricing tables, compliance documentation, and subprocessor
disclosures, define the formal conditions under which assistance is
offered, metered, restricted, or refused. Technical-operational
materials, including product documentation, model documentation where
relevant, release notes, changelogs, public architectural descriptions,
engineering blog posts, and open-source repositories, show how
capabilities are publicly specified, what dependencies are acknowledged,
and what vocabulary providers use to describe their own systems.

Software-in-use materials are generated through the research process
itself. Each documented session produces a screen recording of the full
interaction, screenshots of analytically significant interface states,
contemporaneous fieldnotes, copied prompts and outputs where
appropriate, and structured metadata recording the date, IDE version,
selected model, subscription tier, account state, relevant settings,
permissions granted or refused, project context, and connectivity
conditions.\footnote{Data collection proceeds from publicly available
  materials and from my own use of Cursor and Antigravity under ordinary
  user agreements. When a feature depends on a specific provider, plan,
  or policy, the relevant model-side documentation and governance
  materials are collected alongside the IDE-side materials. Webpages
  describing features, security claims, pricing, quotas, or governance
  conditions are archived at the time of collection so that the corpus
  preserves the state of the object the analysis refers to. Software
  sessions are conducted on my own machine (macOS, Apple Silicon) with
  notes on device, operating system, and account status recorded as part
  of the session. For detailed documentation on the walkthrough setup,
  see also: Appendix B.} The metadata matters because many of the
relations the thesis examines surface only under specific conditions,
and the documented session must record the conditions under which a
behaviour was observed. Browser extensions, terminal access, indexing
status, and other integrations are noted when active, because each
materially alters what the IDE can do.

Historical traces form the third grouping: archived versions of
webpages, earlier pricing pages, older changelogs, preserved onboarding
flows, and temporally dated documentation snapshots. AI-IDEs change
without stable public version histories, so archived snapshots preserve
earlier states of the object and let the analysis distinguish current
arrangements from recent revisions.

Alongside the taxonomy developed in §2.2, this chapter offers a second
methodological intervention. I present \textbf{Stepthrough}, an
open-source, local-first research tool developed for converting
continuous screen recordings into the discrete, annotatable frame sets
that systematic walkthrough analysis requires.\footnote{Stepthrough is
  available at https://github.com/j-nivekk/Stepthrough. The backend uses
  FastAPI and PySceneDetect for automated frame extraction; the frontend
  provides a React-based review interface. An optional hybrid detection
  engine combining OCR (PaddleOCR) and structural similarity comparison
  is available for cases where content-level changes matter more than
  visual scene transitions. The tool's design reflects the specific
  needs of this research: preserving chronological order while allowing
  selective curation, attaching analytical notes to individual frames,
  and exporting structured manifests that can be integrated into the
  coding workflow described in §2.5.} \emph{Stepthrough} automatically
extracts chronological walkthrough screenshots through scene detection,
using tunable parameters to identify moments where the interface state
changes. The extracted candidate frames are presented on a review board
where the researcher can accept, reject, rename, and annotate each
screenshot, preserving the original chronological order while curating
the set down to the frames that warrant analytical attention. Accepted
frames are exported as individual images alongside CSV and JSON
manifests that record annotations and timestamps.

Screen recordings are a superior capture medium to live screenshots for
the kind of software inquiry this thesis conducts. Many interface
elements in AI-IDEs are ephemeral. For example, a permission dialog
flashes briefly before the agent proceeds; a quota warning appears for a
few seconds at the margin of the screen; a streaming code-generation
output overwrites itself as the model revises its response. Manual
screenshots are unlikely to capture these states reliably, because the
researcher must recognise the moment's analytical significance and
execute the capture before that state disappears. Screen recordings
eliminate that timing problem by preserving everything, including
transient states whose significance becomes apparent only in retrospect.
Recordings also avoid the physical awkwardness of screenshotting during
active software use, since on touch-screen devices or in scenarios
requiring multiple simultaneous inputs, reaching for a capture shortcut
interrupts the interaction the researcher is trying to document.
Stepthrough preserves researcher control over what is kept and how each
frame is annotated, and all processing occurs locally on the
researcher's machine, which is important when recordings contain code,
account details, or other information that should not leave the local
environment. Released under the \emph{MIT} licence, Stepthrough is
available as a reusable instrument for researchers conducting
walkthrough or technographic analysis of software environments.

\section{2.4 From Walkthrough to Feature-Claim
Exploration}\label{ch2__from-walkthrough-to-feature-claim-exploration}

The software-inquiry component of the study draws on the walkthrough
method developed by Light, Burgess, and Duguay (2018), which treats
software-in-use as culturally and commercially structured. It attends to
onboarding flows, defaults, permissions, interface cues, and expected
user activity. Those commitments remain central to the present study.
AI-IDEs guide action through tutorials, interface labels, settings, and
plan nudges, embedding governance and commercial relations in the
interaction environment. My adaptation of the walkthrough method
concerns the \emph{unit} of analysis.

In its standard form, the walkthrough method assumes a shared trajectory
of use (registration, onboarding, ordinary use, and exit) that
presupposes broadly convergent patterns of user activity. AI-IDEs do not
meet that condition given the inherent diversity of programming.
Programming practice varies across languages, repositories, task types,
levels of expertise, and organisational settings; the diversity of
programming activities, as Chapter 1 (§1.1) establishes, resists
reduction to a singular trajectory of `everyday use'. A method built
around ordinary use would either over-generalise from one programming
tradition or expand into an unmanageable inventory of workflows. I
therefore retain the walkthrough's attention to \emph{onboarding} as a
distinct and shared phase while replacing the everyday-use component
with \emph{documented feature-claim explorations}. I explore bounded
scenarios that begin from a provider-described capability and ask how
the capability is enacted in practice, what must hold for the enactment
to proceed, and where the capability becomes qualified or unavailable.

Onboarding is retained because it is the one stage all users encounter.
Account creation, authentication, permissions, privacy prompts,
telemetry settings, subscription plan offers, and default configurations
become visible during onboarding with a clarity that everyday use tends
to obscure. Because onboarding is both formally structured and shared
among users, the stage provides a strong basis for cross-case comparison
and connects to the project's broader political-economic concern by
foregrounding interactions \emph{explicitly} preconfigured by AI-IDE
companies.

Beyond the onboarding walkthrough, each documented exploration is
constructed as a \emph{bounded scenario} designed to exercise a selected
claim on the author's own machine. Claims are selected from the
documentary corpus according to two criteria: the claim must be explicit
in how the product is presented, and the claim must be testable on a
personal-account configuration without dependence on organisational or
enterprise tiers. Three recurring exploration domains structure the
inquiry across both cases: codebase understanding, chat and agent
assistance, and model-quota-governance surfaces. The domains correspond
to AI-assisted activities both products foreground and that an
individual researcher can engage. Each domain surfaces several relations
the thesis examines: indexing and context construction, instruction and
delegation, model visibility and routing, and metering and plan
differentiation.\footnote{The three exploration domains are not a
  feature inventory; the study does not catalogue every capability of
  either product. Each domain admits a reading on all three analytical
  dimensions: technical locale (where is the operation performed and
  what does it depend on?), governance (what conditions must hold for
  the operation to proceed?), and imaginary (how is the capability
  framed, and what does that framing screen from view?). Onboarding,
  treated as the retained walkthrough phase, sits alongside these
  domains as a fourth site of empirical inquiry, but its shared and
  formally structured character distinguishes it from the claim-led
  explorations.}

Each exploration is bounded and claim-led. For codebase understanding,
the scenario involves working with a defined local project and asking
the IDE to summarise the repository, locate relevant files, or explain
how a component works. For chat and agent assistance, the scenario sets
a specific task, such as explaining a code segment, proposing a
modification, or executing a bounded debugging or refactoring request.
For model and quota surfaces, the scenario documents what models are
visible under particular plan conditions, how usage information is
displayed, and how privacy or security claims are translated into
interface choices. The scenarios do not stand in for all programming
practice; their purpose is to expose the concrete conditions under which
a provider's claim becomes actionable and the points at which the
support relations underlying that claim become visible.

The method also includes deliberate variation of conditions wherever the
products allow: changing the selected model, moving between free and
paid plans, granting or denying permissions, enabling or disabling
indexing, invoking or withholding browser or terminal integrations, and,
where feasible, interrupting connectivity. AI assistance depends on
layered conditions that are hidden when a feature is demonstrated under
ideal circumstances. A model selector may display options unavailable
under the current plan; an agent may request permissions whose
implications are not explained; a feature may behave differently when
the selected model changes. Varying the conditions makes those
dependencies visible.

\section{2.5 Interpretation and Its
Limits}\label{ch2__interpretation-and-its-limits}

Each documented exploration and documentary source is read through a
common analytical vocabulary: \emph{claim}, \emph{conditions}, and
\emph{limits}. \emph{Claim} refers to the capability or framing
articulated by the provider or implied by the interface, such as a
feature page promising that an agent `can edit files across the
codebase', an onboarding flow presenting a model selector, or a pricing
table advertising `unlimited' usage. \emph{Conditions} refers to the
technical, infrastructural, and contractual requirements that must hold
for the claim to be enacted: the permissions that must be granted, the
subscription tier that must be active, the model that must be selected,
the connectivity that must be maintained. \emph{Limits} refers to the
points at which the claim becomes qualified, gated, opaque, or
unavailable, such as a quota meter surfacing mid-session, a requested
action being refused, or an output diverging from what the documentation
promised. Limits of the last kind, where the system's output departs
from what its interface and documentation lead the user to expect,
constitute accountability failures in Dourish and Button's sense (1998,
14): the abstraction has broken down, and the system provides no
resources for the user to make sense of why. The triad supplies a common
unit of analysis across heterogeneous materials. A pricing page can be
read for its claims, a screen recording for the conditions under which a
claim was enacted, a terms-of-service document for the limits formally
attached to a capability. The vocabulary functions as an orienting set
of questions applied across the corpus; materials are engaged in
whatever order the analysis demands, and the three terms do not
prescribe a sequence.\footnote{The claim--conditions--limits triad is an
  analytical vocabulary developed for this study. Its closest
  methodological relatives are the walkthrough method's attention to
  `expected use' (Light, Burgess, and Duguay 2018, 1), which examines
  how software guides and constrains activity, and Sadowski and Bendor's
  (2019, 1) close reading of corporate primary source material to
  reconstruct sociotechnical imaginaries. The triad adapts both for an
  object whose operation depends on layered technical and contractual
  conditions that are often invisible under ideal demonstration
  circumstances.}

Coded findings are organised under the three analytical dimensions
(technical locale, governance, imaginary) and compared across cases. The
comparison asks how a similar promise is assembled through different
configurations. A model selector, for instance, can signal choice in
both Cursor and Antigravity while resting on different relations of
supply and control; a quota surface can appear as a neutral usage
indicator while expressing different business models and platform
positions.

The findings are interpreted through two linked critical frames
developed in Chapter 1. Labour-process theory asks how AI-IDEs
redistribute productive knowledge and effective autonomy within
programming work, drawing on Marx's distinction between formal and real
subsumption to identify tendencies in the reorganisation of the labour
process without committing to either as an achieved state. A platform
studies perspective asks how coding assistance is reorganised as a
platform-mediated service, reading datafication, commodification, and
selection as mechanisms operating at the production interface where
developers encounter AI assistance. The two frames allow the same
empirical material to be read on two registers simultaneously: as a
reorganisation of the conditions under which programming labour is
performed, and as a manifestation of the platform mechanisms through
which productive instruments are enclosed.

The method has limits that define the scope of what the thesis can
claim. The study relies on publicly available materials and on my own
empirical encounters with Cursor and Antigravity through a
personal-account configuration on a single machine. Features accessible
only through organisational accounts, team-collaboration tiers, or
enterprise contracts fall outside the empirical record. The study does
not include participant interviews, workplace ethnography, or direct
observation of programming teams. The claims the thesis makes therefore
concern the \emph{configurations} the tools present to an individual
developer, namely, the arrangements of infrastructure, governance, and
discourse through which programming assistance is offered. I cannot
account for the ways programmers may resist, circumvent, or organise
against the controlling regimes these products impose, nor can I attest
for what developers subjectively experience, collectively negotiate, or
politically contest in response; those questions, while important,
require methods my present study does not employ.\footnote{An
  ethnographic study of developer teams adopting AI-IDEs would
  complement the present work by examining how the configurations
  documented here are experienced, negotiated, and resisted in workplace
  settings. The question of developer agency in the face of platform
  enclosure is significant and largely unanswered; the present study
  contributes a structural account of what is being encountered, which a
  future ethnographic inquiry could take as its point of departure.}

The object at study is unstable. AI models, pricing structures, feature
sets, and governance texts develop rapidly, and the empirical findings
represent the software as encountered at the moment of fieldwork. All
documented sessions and collected materials are dated accordingly, and
the analysis treats product changes encountered during fieldwork as part
of the empirical record. The findings may thus admittedly not translate
to future product configurations, for features analysed under one
pricing scheme may be reorganised later; a model available during
fieldwork may be deprecated; a contractual text, likewise, may be
revised. The theoretical framework, however, is designed to outlast any
particular product configuration. The three-dimension analysis and the
labour-process and platformisation interpretation is most productive at
describing structural \emph{tendencies}: the mechanisms through which
platform logics enter the means of production. Individual features
\emph{will} change; the question of who controls the conditions of
programming labour, and through what sociotechnical arrangements that
control is exercised and naturalised might endure longer. The documented
sessions produced through my own use of Cursor and Antigravity capture
AI-IDEs as they are encountered by a situated user at a governed point
of access. This positionality defines the level at which the object
becomes available for my analysis. The empirical chapters that follow
take up the framework developed here and apply it to Cursor and
Antigravity in turn, reading each product's onboarding, feature
surfaces, and governance arrangements through the
claim--conditions--limits vocabulary.

\chapter{Chapter 3:
Findings}\label{ch3__chapter-3-findings}

\markboth{Chapter 3}{Chapter 3}

Cursor and Antigravity open onto nearly identical workspaces. Both fork
Code-OSS and present the file tree, tabs, terminal, and chat panel a VS
Code user already knows, with suggestions arriving inline as text is
typed. The resemblance, however, \emph{ends} at the surface. This
chapter reports the configurations beneath it: which parties participate
in each feature, where productive operations run, and under what
conditions each product permits them. I begin with \emph{onboarding},
the one stage every user passes through and at which each product states
its terms most explicitly (§3.1); five feature readings follow, ordered
from the least to the most delegated form of assistance, each starting
from a surface event the developer can confirm and working outward to
the configuration that produced it (§3.2). Section 3.3 converges these
findings to reconstruct the \emph{orchestration layer}, the proprietary
middleware that affords AI-IDE functionality and stands as the chapter's
central finding.

\section{3.1 Onboarding: The Conditions of
Access}\label{ch3__onboarding-the-conditions-of-access}

Neither product opens a project until the developer has answered a
sequence of questions and reaches an \emph{agreement} with the product
providers. Cursor's sequence is organised around an account and a plan;
Antigravity's around an identity and a set of permissions. The choices
recorded at this stage condition every feature-set and their
availability documented in §3.2.

\begin{figure}[H]
\centering
\includegraphics[width=0.78\textwidth,keepaspectratio]{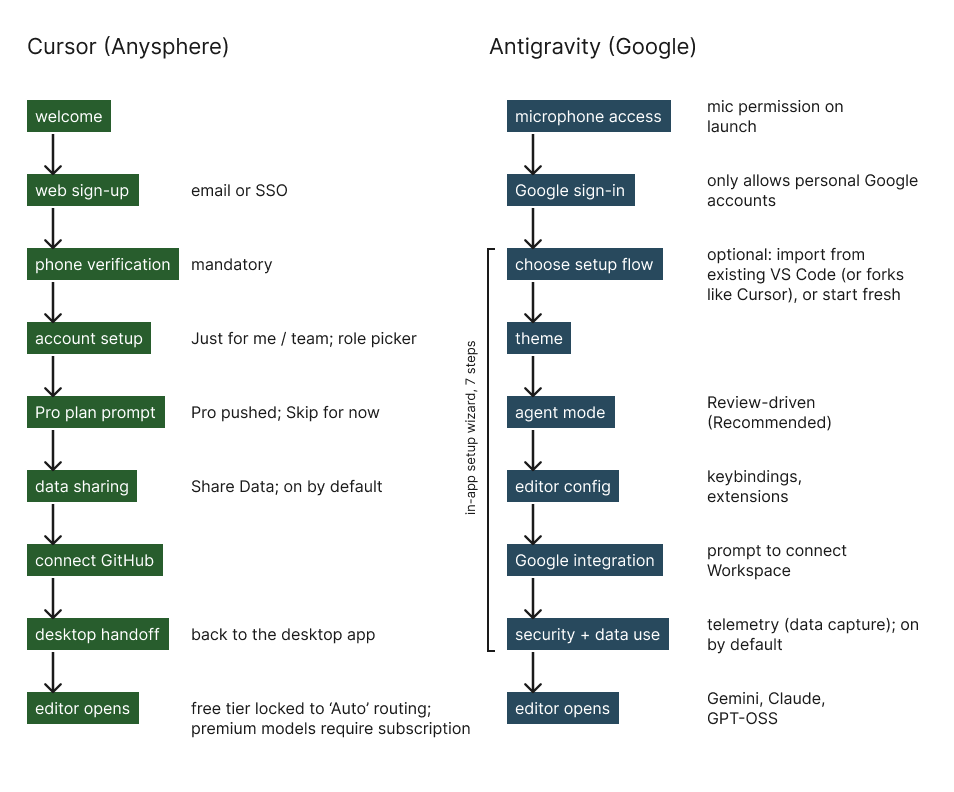}
\caption[Onboarding]{\textbf{Onboarding in Cursor and Antigravity.} Side-by-side comparison of the two onboarding flows and the conditions of access they establish.}
\label{fig:ch3-onboarding}
\end{figure}

In the documented onboarding session, Cursor's desktop application
redirected me to a web sign-up flow before the editor became usable. The
flow required account creation with email or single sign-on, then
mandatory phone-number verification, before presenting a plan prompt
`Start your Pro plan to continue' with the no-cost path available
through a smaller `Skip for now' link placed beneath the subscribe
button. A Data Sharing screen followed, whose single toggle, `Share
Data', arrived pre-enabled and captioned `Let Cursor learn from how you
code, chat, and work to make AI better for all users.' After a
GitHub-connection prompt and a hand-off back to the desktop application,
the editor opened on the free tier with Composer 2.5 Fast as the preset
model and a tooltip on the model menu reading `Premium models are only
available on paid plans'.\footnote{Documented Cursor onboarding session,
  steps 1--16; interface text quoted from the captures. See Appendix B.}

Cursor offers four individual tiers in its paid plans. \emph{Hobby} is
free, with limited completions and limited agent use; \emph{Pro}
(\$20/month), \emph{Pro Plus} (\$60/month), and \emph{Ultra}
(\$200/month) each pair a monthly Cursor-offered Auto and Composer usage
quota with an included API allowance that scales with price (\$20, \$70,
and \$400 respectively), whereas the model chosen in later use
determines how quickly the allowance is consumed.\footnote{Cursor 2026,
  pricing and docs/models-and-pricing.} Above the individual tiers sit
Teams (\$40 per user per month) and a custom-priced Enterprise plan,
which add role-based access control, single sign-on provisioning, and
audit logging; conducted on personal accounts, my present study does not
exercise these organisational tiers. Cursor advertises `unlimited Tab
completions' on the paid tiers. Developers on paid plans may also bring
their own API keys for OpenAI, Anthropic, or other models, which I
further discuss their routing conditions in §3.2.2.

Cursor's Data Sharing options present a three-mode privacy architecture
documented on the security page. \emph{Share Data}, turned on by
default, permits Cursor to retain code data and may permit upstream
model providers to retain it; \emph{Privacy Mode} blocks provider-side
retention through contractual zero-data-retention terms (agreements
under which a model provider may process but not store submitted data),
though Cursor still stores code on its AWS infrastructure for features
such as the \emph{Background Agent}; \emph{Privacy Mode} (Legacy) routes
requests through a third backend replica on which Cursor retains nothing
and disables the \emph{Background Agent}.\footnote{Cursor 2026,
  security. The page carries a `Last updated April 24, 2026' marker.}
Cursor documentation describes an \texttt{x-ghost-mode} header that
routes each request to the replica matching the user's mode, so the
setting chosen at onboarding determines which backend every subsequent
request travels through.

Two further defaults are explicit on the security page though absent
from the onboarding screens. Cursor disables Workspace Trust (a VS Code
mechanism that restricts code execution in folders the user has not
marked as trusted) and disables extension signature verification,
departing in both cases from the upstream defaults; the documentation
explains the Workspace Trust choice as avoiding `confusion with Privacy
Mode'.\footnote{Cursor 2026, security; also the source of the
  per-keystroke quotation.} The same page is explicit about request
volume: `We send AI requests on every keystroke so that Cursor Tab can
make suggestions for you, and we may also send AI requests in the
background for building up context or looking for bugs to show you.'
While the onboarding flow does not surface Cursor's per-keystroke data
processing at its interface, the user's consent to it is nevertheless
bundled through account creation; its disclosure is only documented on
Cursor's security and privacy pages.

Antigravity's onboarding asked for identity before anything else. In the
documented session, the application requested macOS microphone access on
first launch (voice prompting is built in), then routed sign-in through
the browser to a Google account; Antigravity accepts only personal
accounts, in approved geographies, and the FAQ notes explicitly that
third-party software access through an Antigravity login violates the
Terms of Service.\footnote{Antigravity 2026, docs/faq; the FAQ anchors
  `personal Google accounts' and the third-party-access prohibition.}
The setup flow that followed offered theme and editor configuration, a
Google-integration workflow selection, and a screen titled `How do you
want to use the Antigravity IDE Agent?' presenting four options:
\emph{Strict Mode}, Review-driven development, Agent-driven development,
and Custom configuration. Review-driven development arrived pre-selected
and marked `Recommended', glossed on screen as `The agent will
frequently ask for review.' A closing `Security Notice \& Data Use'
screen warned that `AI coding agents are known to have certain security
limitations', naming `data exfiltration and possible code execution'
among the risks, and presented an unticked consent checkbox for allowing
Google `to collect and use my Interactions data'.\footnote{Documented
  Antigravity onboarding session, steps 1--14; interface text quoted
  from the captures. See Appendix B.} The editor then opened with a
model menu listing Gemini 3.5 Flash variants, Gemini 3.1 Pro, Claude
Sonnet 4.6, Claude Opus 4.6, and GPT-OSS 120B.

Once the developer is signed in, Google governs access through its
platform-level `Google AI' subscription rather than a product-specific
plan. Antigravity is usable without payment under a quota described as
`Meaningful quota, refreshed weekly'; subscribers to Google AI Pro
(\$20/month) and Google AI Ultra (\$100 or \$200/month) draw on larger
pools refreshed every five hours, and Workspace AI Ultra for Business
serves enterprise customers.\footnote{Antigravity 2026, docs/plans.}
Different from Cursor, Antigravity manages usage quota as a single pool
spanning all models. The plans page advertises Tab completions and
inline commands as `Unlimited' on every plan, including the free tier,
and lists `Bring-your-own-key or bring-your-own-endpoint' as
unavailable, which leaves upgrading as the only route to more quota.
Google Chrome, finally, is a functional requirement for the
browser-based agent capabilities documented in §3.2.3.\footnote{Google
  Antigravity getting-started codelab (see Appendix A); Chrome and
  extension requirements are further detailed in the source register.}

Antigravity's data control appears less extensive than Cursor. `Enable
Telemetry', turned on by default for individual users and configurable
under Settings - Account, governs Google's collection of `Interactions'
(prompts, model responses, user feedback, and associated metadata) for
use in evaluating and improving Google's research, products, and
machine-learning technologies, where Google employees and contractors
are able to review those collected data.\footnote{Antigravity 2026,
  docs/settings; the Interactions category and its data-collection scope
  are detailed in the source register (see Appendix A).} Enterprise
accounts on Workspace AI Ultra are exempt under their separate contract;
for individual accounts, toggling telemetry off removes only Google's
training use of the data, without instituting anything like Cursor's
zero-retention option. \emph{Strict Mode}, the protective surface
Antigravity does provide, governs agent models' agentic actions rather
than data usage.\footnote{Antigravity 2026, docs/strict-mode; originally
  documented under the Secure Mode label, the page is now exposed as
  Strict Mode.}

By the time either editor opens, the two flows have handed the developer
the same category of tool under different conditions of access: Cursor a
tiered subscription, a data-sharing decision, and an unnamed set of
upstream providers; Antigravity a Google identity, an autonomy posture,
and a subscription bundled into Google's wider AI estate. Across both
products, capability does not vary across paid tiers. Every paid plan
affords all five feature categories examined in §3.2, where tier differs
with a higher usage limit rather than a wider set of operations. Cursor
gates one further axis through subscription, namely model access (Cursor
withholds premium models below the paid boundary), while Antigravity
separates its plans solely via quota.

\section{3.2 Feature
Configurations}\label{ch3__feature-configurations}

Five feature categories recur across both products, and I read them in
order of the agent's expanding reach over a range of programming tasks.
\emph{Tab} registers the developer's typing into pre-emptive completion;
\emph{chat} dispatches most other AI actions; \emph{tool use} enacts
those actions on the developer's machine; \emph{multi-agent and remote
execution} carries them beyond the active session; \emph{feedback-driven
iteration} returns the developer's corrections into ongoing work.
Side-by-side configuration figures accompany the \emph{Tab} and
\emph{chat} readings; the more delegated capacities reappear as the §3.3
schema's on-demand extensions.

Large language models are functional only through \emph{context}: they
can act only on what reaches its input, so each of the five features
below begins by rendering some portion of the developer's working
context, such as keystrokes, open files, the indexed
codebase,\footnote{\emph{Codebase indexing} takes a repository too large
  to fit in a model's context window and turns it into a searchable
  representation of itself: the files are split into chunks, each
  converted to an embedding (a numerical vector that sits near
  semantically similar code), and stored so that the chunks most
  relevant to a request can be retrieved and supplied to the model. The
  index is a catalogue of the codebase rather than the code itself, and
  it is what lets a feature reason over a repository larger than any
  single prompt could hold. The Cursor and Antigravity implementations
  are described in §3.3.} or the conversation so far, into a form
legible to the models. The keystroke streams, indexes, summaries, and
memory items I document captures the rendering \emph{at work}, which is
further discussed in §3.3 as one key mechanisms of the orchestration
layer.

\subsection{3.2.1 Autocomplete and
Tab}\label{ch3__autocomplete-and-tab}

The first surface event emerges as follows: as users type in both
softwares' editor and pause, a grey completion appears inline, which can
be accepted with the Tab key or dismissed as users continue editing.
Cursor names the feature \emph{Cursor Tab;} Antigravity names it Tab and
\emph{Supercomplete} and presents it as one face of a `Tab, Command,
Agent' editor feature-set.\footnote{Antigravity 2026,
  product/antigravity-ide.}

\begin{figure}[H]
\centering
\includegraphics[width=\textwidth,keepaspectratio]{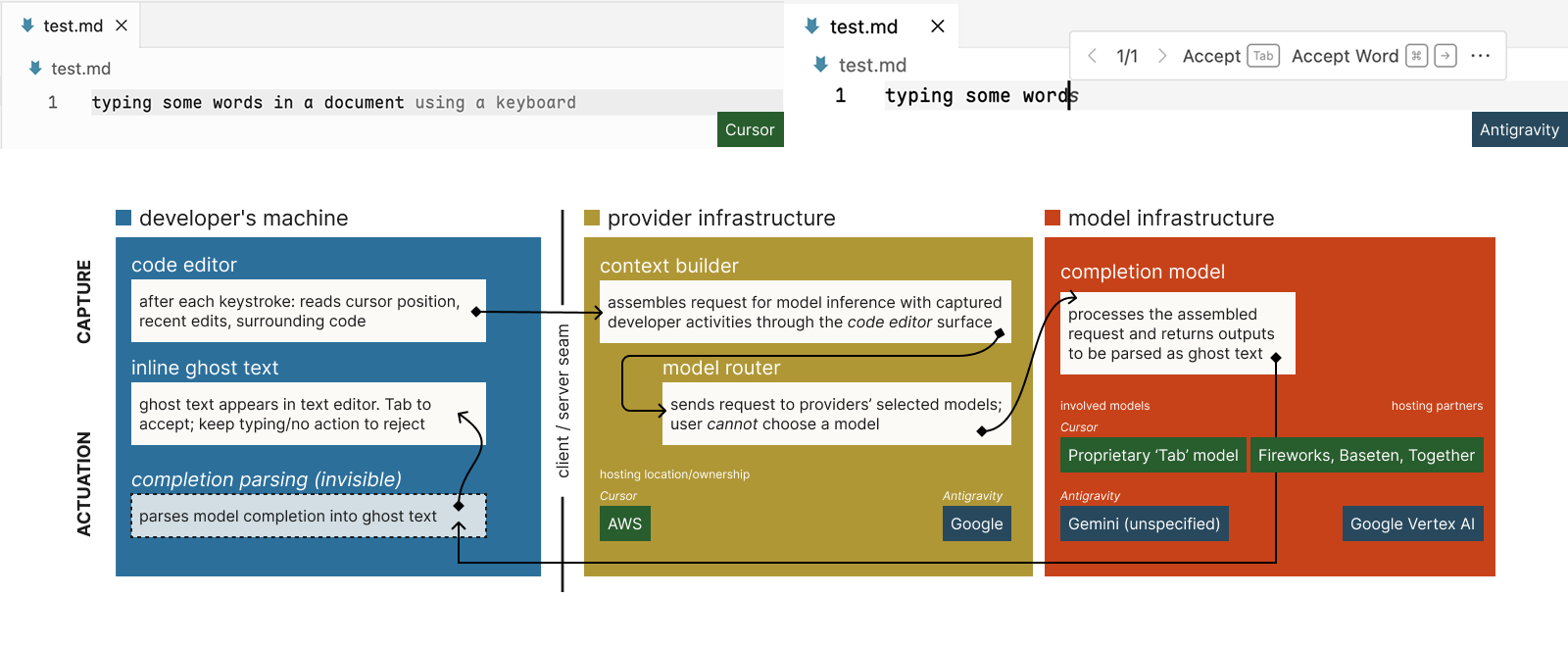}
\caption[Autocomplete and Tab]{\textbf{Autocomplete and Tab in Cursor and Antigravity.} Side-by-side comparison of the autocomplete surface and its underlying request path in the two products.}
\label{fig:ch3-autocomplete}
\end{figure}

Both products produce these completions \emph{remotely}, off the
developer's machine. For Cursor, the per-keystroke processing quoted in
§3.1 describes the Tab traffic, where each request travels to a
dedicated Tab endpoint (\texttt{api3.cursor.sh}) over HTTP/2 (a protocol
suited to low-latency streaming), and Cursor's backend assembles the
prompt from the cursor position, recent edits, and surrounding code on
its AWS infrastructure before dispatching it to a completion
model.\footnote{Cursor 2026, security; endpoint specifics are aggregated
  in the source register (see Appendix A).} The completion model is
proprietary to Cursor and draws on the Auto and Composer quota without
using the API allowance.\footnote{Cursor 2026, docs/models-and-pricing,
  which documents the two-pool metering and lists Composer 2.5 as a
  Cursor model.} Antigravity routes Tab through Google's infrastructure
to Gemini-family models served from Vertex AI, Google Cloud's hosted
model service.\footnote{Antigravity 2026, docs/models; model routing is
  detailed in the source register (see Appendix A).} In neither product
does the developer select the completion model, and in neither is a
local fallback present; in the documented sessions, Tab completions
stopped arriving when I interrupted connectivity.

While both products deliver highly similar autocomplete features, their
usage metering is governed differently. Cursor controls Tab availability
at the boundary of payment, with limited completions on Hobby and
`unlimited Tab completions' on paid tiers; Antigravity advertises
`Unlimited Tab completions' for every plan including its free tier,
where quota is exclusively measured against agent work discussed
below.\footnote{Cursor 2026, pricing; Antigravity 2026, docs/plans,
  which carries the `Unlimited Tab completions' anchor.} The framing
each provider attaches to the feature looks past completion altogether:
Cursor's Tab page markets `Next-action prediction' under the heading
`Beyond autocomplete', and Antigravity's IDE page bundles `tab
autocompletion' alongside `natural language code commands' in its Editor
feature stack.\footnote{Cursor 2026, tab; Antigravity 2026,
  product/antigravity-ide.}

\subsection{3.2.2 Chat}\label{ch3__chat}

\emph{Chat} is the surface from which most of either product's AI
repertoire is dispatched. A typed prompt enters a panel next to the code
editor; a reply streams back as prose, code, or a proposed edit. Both
panels accept attached context (file references through @-mentions,
image uploads, codebase references) and slash commands such as `plan'
and `goal'---the latter provider-authored prompt configurations,
packaged and made reusable.\footnote{Cursor 2026, product; Antigravity
  2026, docs/agent-modes.} Both providers attach a vocabulary of
delegation to the surface. Cursor's product page offers `Turn ideas into
code' and `Delegate implementation', while Antigravity's launch blog
announces an `agent-first future' in which agents `autonomously plan and
execute'.\footnote{Cursor 2026, product; Antigravity 2026,
  blog/introducing-google-antigravity.}

\begin{figure}[H]
\centering
\includegraphics[width=\textwidth,keepaspectratio]{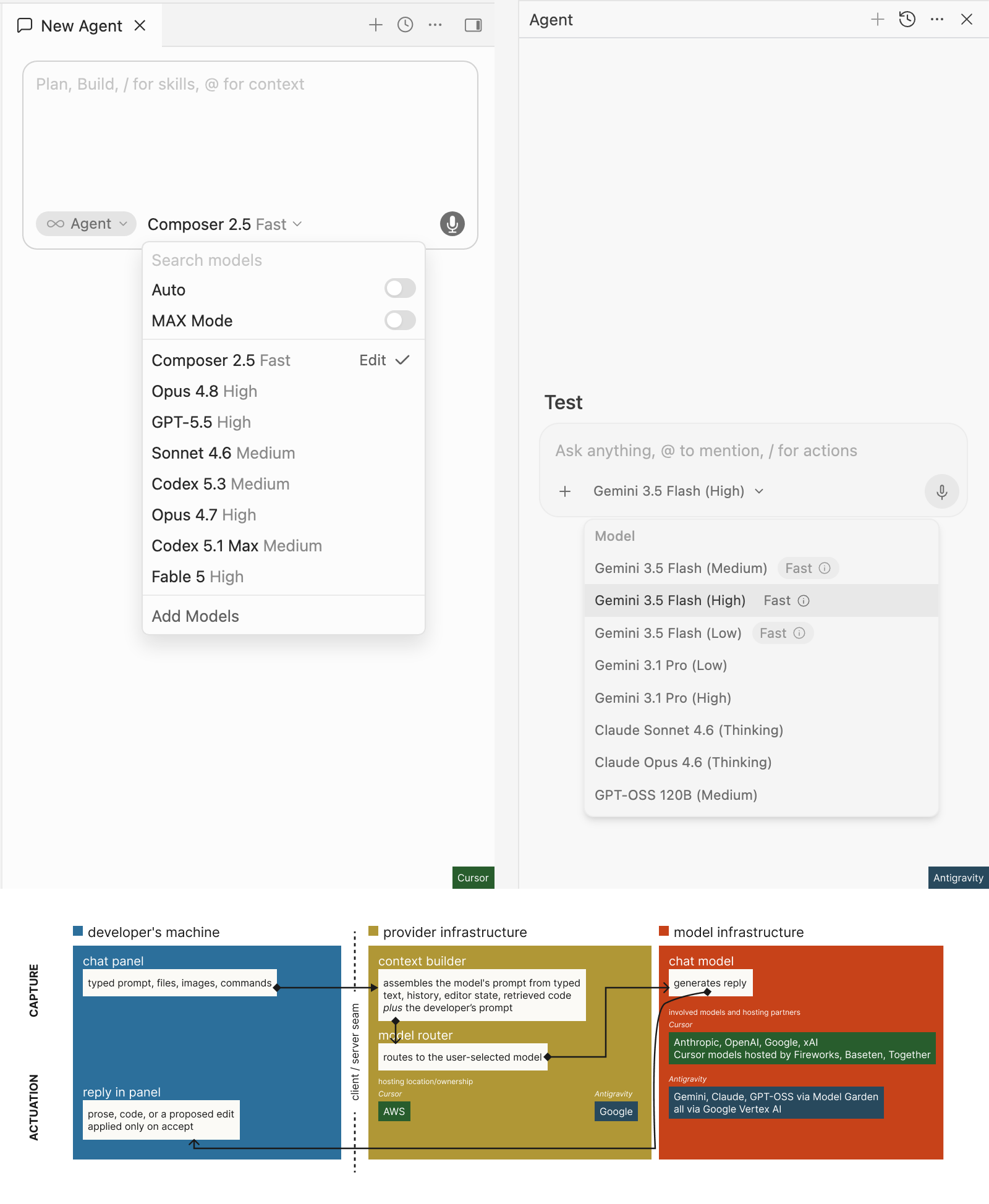}
\caption[Chat]{\textbf{Chat in Cursor and Antigravity.} Side-by-side comparison of the chat panel and its model-routing path.}
\label{fig:ch3-chat}
\end{figure}

Importantly, the prompt a model receives does not equate the prompt a
developer typed. In both products, the typed text is \emph{one
component} of a prompt assembled on the provider's servers, from
conversation history, editor state, and retrieved code, before any model
sees it. The developer writes the request; the work of assembling
everything around it (which files are included, which earlier turns,
which retrieved passages) falls to the product rather than the
developer, who meets the result of that assembly only as the reply that
returns. Cursor's documentation states the condition without
qualification: `Even if you use your API key, your requests will still
go through our backend! That's where we do our final prompt
building.'\footnote{Cursor 2026, docs/models-and-pricing and security;
  the `final prompt building' formulation appears on both.}
Bring-your-own-key, under Cursor's configuration, only re-locates the
inference but not the prompt construction. Antigravity is less
transparent on its prompt assembly, yet its lack of API-key based
configuration suggests that prompt management is contained within
Google's infrastructure.

The two products diverge most sharply in \emph{where} the assembled
prompt can be sent for inference. Cursor's model selector spans
suppliers: the backend may dispatch to Anthropic and OpenAI directly, to
Gemini through Google Vertex AI, to Grok through xAI, and to Cursor's
own Composer models hosted by the inference providers Fireworks,
Baseten, and Together.\footnote{Cursor 2026, docs/models-and-pricing and
  trust.cursor.com/subprocessors. As of 26 May 2026 the model menu
  includes Claude 4.6/4.7, Composer 2.5, Gemini 3.1 Pro, Gemini 3.5
  Flash, GPT-5.3 Codex, GPT-5.5, and Grok 4.3.} An \emph{Auto} setting
delegates model selection to Cursor's routing logic, which is in the
interface explained as delivering `balanced quality and
speed'.\footnote{Auto-mode switching is detailed in the source register
  (see Appendix A).} Antigravity's selector lists Gemini 3.5 Flash,
Gemini 3.1 Pro high/low, Gemini 3 Flash, Claude Sonnet 4.6, Claude Opus
4.6, and GPT-OSS-120b, each served through Vertex AI, with the
non-Google models supplied via Vertex Model Garden, the catalogue
through which Google's cloud hosts third-party models, rather than
through any contract between the developer and the models'
producers.\footnote{Antigravity 2026, docs/models; the model list is
  confirmed in the source register (see Appendix A).}

The conditions of use follow the metering structures established at
onboarding. In Cursor, plan tier gates which models the selector shows,
and Cursor measures usage in dollar-denominated credits whose
consumption rate depends on the model chosen.\footnote{Plan-gated model
  visibility was observed in the documented Cursor onboarding session
  (capture 16; see Appendix B); credits and ZDR terms per Cursor 2026,
  docs/models-and-pricing and security.} In Antigravity, chat draws on
the unified quota, and offers no per-model meter and no API-key-based
evasion.

\subsection{3.2.3 Tool
Use}\label{ch3__tool-use}

With \emph{tool use}, the agent ostensibly \emph{works} by producing
output that reaches beyond text. The work shows at the interface when
the model runs a command in the terminal panel, changes a file,
navigates the browser, or reaches the Internet for information. The
mechanics are shared across the two products: the language model embeds
\emph{tool calls} in its response, and the local client parses those
calls and executes them against local or remote tools.\footnote{The
  tool-call execution path is detailed in the source register (see
  Appendix A).} The reasoning model that issues the calls is the one
selected in chat, so tool use introduces no routing of its own; the
\emph{decision} to invoke a tool is made remotely by the model, while
its \emph{execution} is observed locally at the interface. The two
products govern execution through different instruments. Cursor claims
sandboxed terminal execution by default and otherwise proceeds with the
editor-level trust configurations documented in §3.1, where Workspace
Trust is by default disabled.\footnote{Cursor 2026, security, for the
  sandbox claim and the Workspace Trust default.} Antigravity proposes
various policies during onboarding, which consequently define the
boundary of tool use by models. Its \emph{Terminal Execution Policy} has
three modes: \emph{Off}, in which the agent always asks before
executing; \emph{Auto}, in which the agent decides when to ask;
\emph{Turbo}, in which it proceeds without asking. The user can combine
each mode with allow/deny lists, and Antigravity's documentation
describes the three as `Review-driven development', `Agent-assisted
development', and `Agent-driven development'.\footnote{Google
  Antigravity getting-started codelab (see Appendix A); the Terminal
  Execution Policy and presets are detailed in the source register.}
\emph{Strict Mode} tightens the regime further under the banner of
`enhanced security controls': it forces terminal execution, browser
JavaScript, and artefact review into a `Request Review' posture,
restricts the agent's file access through `Workspace Isolation' that
respects files to be ignored by version control, and filters the agent's
browsing through URL allow/denylists.\footnote{Antigravity 2026,
  docs/strict-mode, the source of the quoted anchors.} These execution
policies serve as a distinct instrument from the data-handling settings
observed in Onboarding, and the two products invert each other across
the pair. Cursor exposes explicit privacy modes but governs execution
coarsely, through a sandbox default and disabled Workspace Trust;
Antigravity governs execution with granularity, through the
Off/Auto/Turbo policy and Strict Mode, yet offers only a single
telemetry toggle over what data it collects.

Agentic browser capacities, while present in both applications, differ
in their dependency. Cursor documents a browser tool among its agent
tools, bound to testing and interactive web work.\footnote{Cursor 2026,
  docs/agent/tools/browser.} Within the Cursor IDE, no other
dependencies need to be installed for the browser feature to work.
Antigravity offers the \emph{Browser Subagent}, but the developer must
install Google Chrome, next to a dedicated Antigravity extension to
enable the agent for DOM capture (the page's underlying element
structure), take screenshots, click, type, scroll, and read console
logs, powered by a dedicated background model, Gemini 2.5 Pro UI
Checkpoint that manages on-web navigation.\footnote{Browser Subagent
  requirements and capabilities, and the UI Checkpoint background model,
  are detailed in the source register (see Appendix A).} The textual
register providers attach to this category is the most action-oriented
in the corpus: Cursor's cloud page describes agents that `control their
own computers' and `test and demo features'; Antigravity's launch blog
describes an agent that `writes code' and `actuates the browser' to test
what it wrote.\footnote{Cursor 2026, cloud; Antigravity 2026,
  blog/introducing-google-antigravity.}

\subsection{3.2.4 Multi-Agent and Remote
Execution}\label{ch3__multi-agent-and-remote-execution}

The fourth category detaches agent work from the developer's active
on-machine activities, and here the two configurations diverge furthest.
The surface event is the same in both: work arrives that the developer
did not watch being done, in the form of a branch with new commits, a
pull request, or a set of artefacts awaiting review. Through \emph{Cloud
Agents}, Cursor relocates programming work off the developer's machine.
\emph{Cloud Agents} execute on remote virtual machines that Cursor
operates; a developer can trigger one from the Cursor IDE, a browser, or
from a GitHub issue or pull request, then the agent returns editing
history, logs, and screenshots for the developer's review.\footnote{Cursor
  2026, cloud and docs/cloud-agent.} \emph{Bugbot}, a separate review
service, operates on pull requests through the GitHub integration. The
May 2026 changelog extends the same direction with \emph{Automations}
managed from the \emph{Agents Window}, configurable across multiple
repositories or with no repository at all.\footnote{Cursor 2026,
  changelog; the relevant entries are dated 20 May 2026.} Within a
single session, Cursor also allows for task distribution across parallel
subagents, which the product page advertises as `Subagents run in
parallel' across `Multiple models', so codebase tasks can proceed over
multiple LLM sessions.\footnote{Cursor 2026, product, the source of the
  subagent anchors.} The metering regime follows the work regardless of
its location: \emph{Cloud Agent} inference currently draws on the plan's
API quota, and the documentation states that VM compute will be priced
separately in the future.\footnote{Detailed in the source register (see
  Appendix A).}

While also offering parallel agent management, Antigravity retains its
execution solely on the developer's machine. The \emph{Agent Manager}, a
split-pane surface the product pages call a `central command center' for
`multiple autonomous agents', launches and monitors parallel agents
across projects.\footnote{Antigravity 2026, product/antigravity-2. An
  earlier formulation, `you have been elevated to a manager of agents',
  was not found on the live pages in the 26 May 2026 recheck and is
  treated as previously observed historical material.} \emph{Worktree
Mode} isolates each agent's edits in a separate working copy of the
repository, so simultaneous agents do not collide in one working
surface. A set of pre-configured slash-commands allows the model to
execute tasks later, on recurrence, or iterate following a
user-specified `goal'.\footnote{Antigravity 2026, docs/agent-modes;
  further detail in the source register (see Appendix A).} Nothing in
Google's documentation suggests relocation of this work to
Google-operated machines, making agent management a local configuration
rather than provider-side execution. The two products thereby give
\emph{remote} two different referents: in Cursor, remote means another
machine, operated by the IDE provider; in Antigravity, remote means
outside the developer's current attention, but still on hardware the
developer controls.

Inference for this category primarily draws on the same models as chat:
Cursor's parallel subagents may run on different user-selected models,
and Antigravity routes summarisation and checkpointing to Gemini 2.5
Flash, a background model the user cannot reconfigure.\footnote{Antigravity
  2026, docs/models, which states that Antigravity uses additional
  non-customisable models elsewhere in the stack; background-model
  allocations are detailed in the source register (see Appendix A).}
Quota for parallel work behaves accordingly: Antigravity's plans page
states that `Limits are correlated with the amount of work/computation
done by the agent', so a parallel or scheduled run consumes quota in
proportion to the computation it performs rather than the number of
prompts that initiated it.\footnote{Antigravity 2026, docs/plans.}

\subsection{3.2.5 Feedback-Driven
Iteration}\label{ch3__feedback-driven-iteration}

The fifth category runs in the opposite direction to the previous four,
from the developer back into the agent's work. After output arrives,
both products provide the developer with channels for correcting it:
follow-up prompts and plan revisions in chat, comments attached to
model-generated artefacts, pointing at an element on a rendered page,
and, in Antigravity's case, voice-transcribed prompts.\footnote{Cursor
  2026, product, for visual edits and plan revision; Antigravity 2026,
  product/antigravity-ide, for artefact comments and voice
  transcription.} A correction, once submitted through any of these
channels, travels differently in the two products. In Cursor, feedback
enters the ongoing conversation and is folded into the next assembled
prompt; checkpoints, automatic snapshots taken at each agent action,
provide rollback when correction comes too late; and for \emph{Cloud
Agents} the documentation offers the developer remote desktop control of
the agent's machine as a validation surface.\footnote{Cursor 2026,
  docs/cloud-agent; checkpoints per product.} Session memory is bounded
by the conversation. Cursor keeps long sessions within model limits by
summarising and condensing them on its servers during prompt building;
the documentation records no persistence across conversations, and what
Cursor retains at all depends on the privacy mode chosen at
onboarding.\footnote{Summarisation and condensation are detailed in the
  source register (see Appendix A).}

Antigravity gives feedback a persistence layer. \emph{Knowledge Items},
a `persistent memory system' that `automatically captures and organizes'
information from interactions, store summaries and artefacts across
conversations; the agent consults the summaries when it judges one
relevant to the task at hand and `studies' the associated
artefacts.\footnote{Antigravity 2026, docs/knowledge.} \emph{Knowledge
Items} accumulate against the user's Google account, so each
conversation contributes to an index later conversations can draw on;
the telemetry toggle documented in §3.1 governs what Google collects for
research use, not this persistence.\footnote{Knowledge Items persistence
  and account linkage are detailed in the source register (see Appendix
  A).}

Both providers frame the channel as steering. Cursor's cloud-agent
documentation promises `merge-ready PRs' and `artifacts to demo';
Antigravity's IDE page presents `User Feedback' as the means to `guide
the Agent'.\footnote{Cursor 2026, docs/cloud-agent; Antigravity 2026,
  product/antigravity-ide.} The capture of feedback is observable in
both products, since each correction is a deliberate act the developer
performs; the correction's downstream life is not. Whether a correction
informs future model behaviour, how a \emph{Knowledge Item} is selected
for retrieval, and what role feedback plays in Cursor's session
summaries are not visible from the client.

\section{3.3 Toward the Orchestration
Layer}\label{ch3__toward-the-orchestration-layer}

Each reading in §3.2 has attributed a tangible feature-set to their
involved parties and mechanisms across an assemblage of machinery that
this section seeks to reconstruct. Between the surface the developer
touches and the model that performs inference sits a layer of
proprietary configurations that assembles user inputs into structured
requests, routes it to a model, parses the response into something the
editor can render or execute, and meters the transaction against the
user's subscription. I call this assemblage the \emph{orchestration
layer} (OL), taking up the working name Chapter 2 gave to whatever
translates between the developer's request and the model's inference.
The orchestration layer is where Cursor and Antigravity each concentrate
the productive configuration that is theirs rather than the inherited
editor's or the model providers'.

A (large) language model does only one thing: it receives a sequence of
tokens and returns a sequence of tokens. Nothing in that exchange,
\emph{by itself}, touches a file, opens a terminal, or moves through a
web page.\footnote{Multimodal models accept images and other media as
  input, and both products use this capacity (image uploads in chat,
  screenshots in browser work). The asymmetry described here concerns
  output: the models deployed in an IDE are expected to return text or
  structured text (code, tool calls, plans), so their effects on the
  developer's environment are necessarily mediated by machinery that
  executes what they emit.} The concrete `work' a developer watches an
AI-IDE \emph{do} is a mediated enactment of what the model emitted, not
an inherent capacity of the model itself. The orchestration layer works
between two positions, on one side the developer's situation and the
model on the other, through two \emph{modes of conversion}. The
developer's situation must first be made legible to the model as input;
this movement inward, \emph{toward the model}, I call \emph{capture},
and it renders the keystrokes, working files, repositories, and the
conversation so far into tokens a model can read. The model's tokens
must then be turned back into \emph{effects} in the developer's
environment; this movement outward, \emph{back toward the user's
machine}, I call \emph{actuation}, and it converts a parsed tool call
into a written file or an executed command. A model can, in the strict
sense, generate code; the writing only becomes \emph{assistance} and
acquires force in the work of programming, once it has been
\emph{captured} inward to the model and \emph{actuated} back out to the
machine through the orchestration layer.

Neither conversion is new in the broader trajectory of programming as
human-computer interaction. Chapter 1 traced programming as a work of
translation conducted through symbolic layers, each standing between the
developer's intention and the machine's execution and each governing
what passes and on whose terms; capture and actuation are the two
directions of that mediation, carried now by an AI-IDE rather than by a
compiler or a command line. Novel to the orchestration layer is its
composition rather than its function. The compiler ran on the
developer's machine and its operation was, in principle, open to
inspection, whereas the orchestration layer runs its decisive operations
on provider infrastructures, and the developer sees the request leave
and the result arrive without accessing the conversion in between. The
mediating layer of programming has been thus relocated and subsequently
closed to inspection.

Two logical criteria demarcate the OL's boundaries. The orchestration
layer is \emph{not} the editor surface (the chat panel, terminal, and
diff view inherited from Code-OSS, which predate the AI integration and
remain when the developer works offline). \emph{Nor} is it the model, a
discrete inference service the OL calls and which actuates nothing on
its own. A component that disappears when the AI features are stripped
out belongs to the orchestration layer; one that performs inference is a
model; whatever the model returns its tokens to is the layer again.

The layer runs in two places at once, on the developer's machine and on
the provider's servers. Part of it is bundled in the installed
application and runs on the developer's hardware, where it begins the
capture from open files and recent edits, parses the model's tool calls,
and renders the streamed reply. The rest runs on the provider's
infrastructure, Cursor's on Amazon Web Services and Antigravity's on
Google Cloud, where the capture is completed by retrieval from the
indexed codebase, the model is selected and the request routed, and the
plan is metered. Cursor's documented endpoints mark the division
concretely: \texttt{api2.cursor.sh} carries general requests, the Tab
traffic goes to \texttt{api3.cursor.sh} and \texttt{api4.cursor.sh}, and
\texttt{repo42.cursor.sh} handles the indexing and prompt assembly that
proceed on the server even when the developer uses their own API
key.\footnote{Cursor 2026, docs/models-and-pricing, for the BYOK routing
  quotation; the endpoint inventory is detailed in the source register
  (see Appendix A).} The seam between the local and server-side parts is
where the developer's view of their own request ends. Two kinds of
opacity were already in play---the model's reasoning is not legible at
any layer, and the layer's own design is undisclosed, both named in
Chapter 2---and the relocation adds a third, the plain matter of where
the work happens.

Capture and actuation organise the layer's machinery. Capture is the
work of the components that build and retrieve the developer's context;
actuation, of those that parse the model's response, render it, execute
the calls it contains, and provide somewhere beyond the active session
for work to run. A router and a meter serve both sides and belong to
neither. The router chooses where each request goes and dresses it with
system instructions and tool definitions; the meter checks the plan and
counts what the request consumes. The schema below sorts these into
three tiers: the components active whenever a feature calls a model form
the always-present spine (L1); the three capacities that engage only on
demand, for codebase retrieval, action execution, and work beyond the
session, are its extensions (L2); and a third tier (L3), neither
machinery nor inference, holds the contractual terms and marketing
framings that attach to particular components, from plan-tier gating at
the meter to the autonomy presets at the execution gate. The meter is
the one part indifferent to the rest, counting inference and compute
rather than the kind of work performed, so one account can govern every
capability without a separate gauge for each.

\clearpage
\begin{figure}[p]
\centering
\vspace*{\fill}
\includegraphics[width=\textwidth,height=0.78\textheight,keepaspectratio]{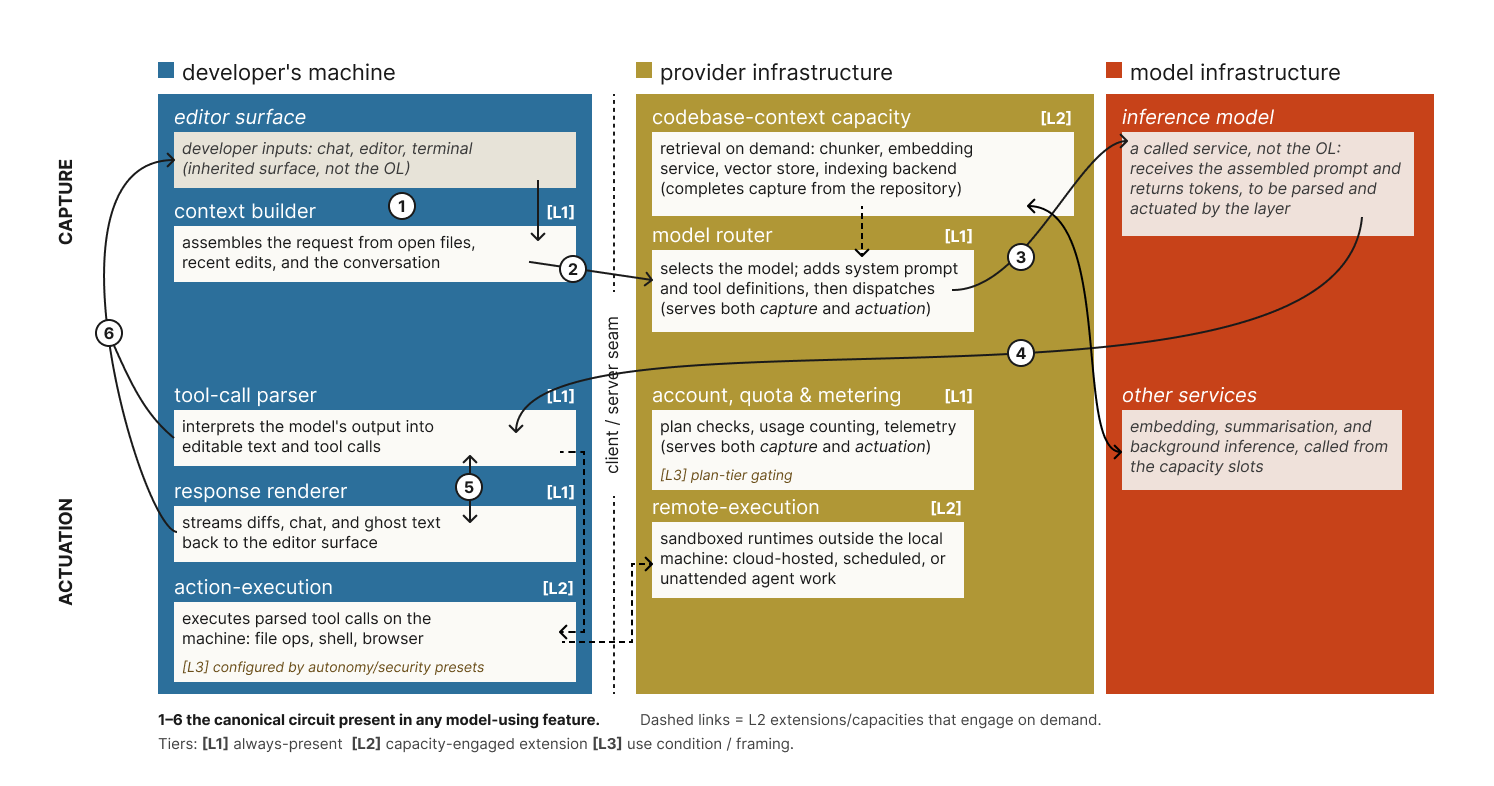}
\caption[Orchestration layer schema]{\textbf{The Orchestration Layer Schema.} Three-column, three-layer schema reconstructing the orchestration layer's bipartite distribution across the developer's machine and the provider's infrastructure.}
\label{fig:ch3-ol-schema}
\vspace*{\fill}
\end{figure}
\clearpage

Populated for both products, the same anatomy yields two structurally
different pictures. Cursor fills it as a \emph{brokerage}. Its server
side runs on AWS, with secondary infrastructure on Google Cloud,
Microsoft Azure, and Cloudflare; its router dispatches to Anthropic,
OpenAI, Google's Vertex AI, and xAI, and to Fireworks, Baseten, and
Together for its own models; its codebase-context capacity reaches
OpenAI for embeddings (numerical representations of code, compared by
similarity) and Turbopuffer, a third-party vector database, for their
storage;\footnote{Turbopuffer's Cursor customer page (see Appendix A);
  the indexing pipeline and Turbopuffer arrangement are detailed in the
  source register. The engineering account acknowledges that `reversal
  is theoretically possible in specific attack scenarios' for the
  client-side path-obfuscation scheme.} web search routes to Exa and
identity management to WorkOS. Each is a separately contracted firm, and
Cursor publishes the roster on a public trust portal.\footnote{Cursor
  2026, trust.cursor.com/subprocessors; the quoted disclosure statement
  appears at Cursor 2026, security. The portal also names AWS,
  Cloudflare, Google Cloud, Microsoft Azure, Databricks, and Vercel; the
  parties named in the body are those analytically relevant to the OL's
  capacities.} Antigravity fills the same anatomy as a \emph{vertical
integration}. Identity runs through the Google account, inference
through Vertex AI, browser use through Chrome and a proprietary
extension, the background work through Gemini variants the developer
cannot reconfigure, and the server side through Google Cloud, the whole
stack operated by one company under a single agreement, with no
published subprocessor collaboration and no key that routes a request
out of it.\footnote{Antigravity operates under Google's general Terms of
  Service (Antigravity 2026, terms) and Privacy Policy, listed in
  Appendix A.}

\begin{figure}[H]
\centering
\includegraphics[width=\textwidth,keepaspectratio]{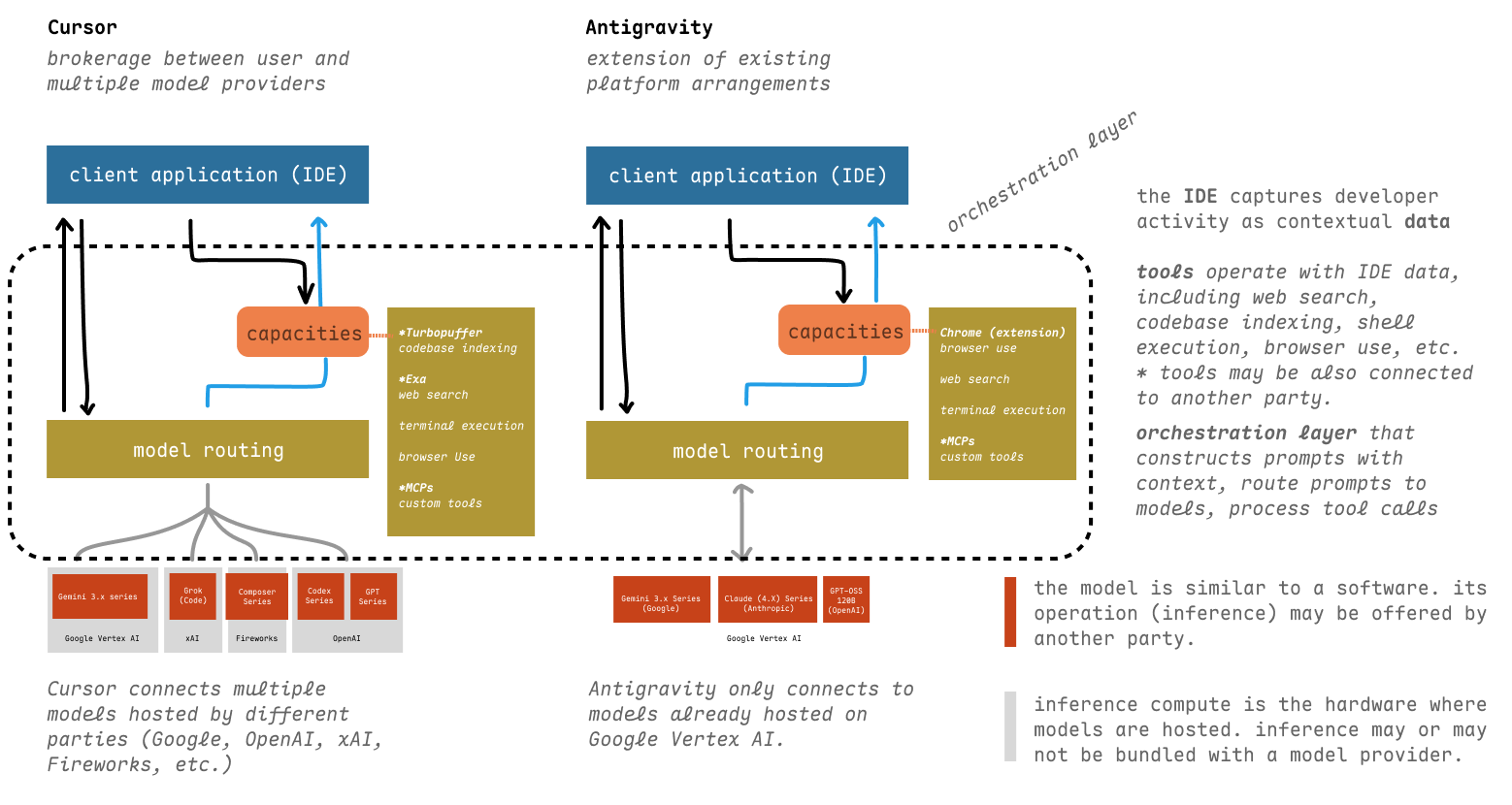}
\caption[Configuration portraits]{\textbf{Configuration Portraits of Cursor and Antigravity.} Paired configuration portraits summarising each product's orchestration-layer arrangement.}
\label{fig:ch3-config-portraits}
\end{figure}

The diverging constitution of orchestration layers between two companies
foregrounds the different political-economy positions occupied by
Anysphere and Google. Cursor and Antigravity present similar surfaces
and similar capabilities; what differs is the arrangement through which
one orchestration layer is realised, a disclosed and heterogeneous
supply chain brokered by Anysphere set against a consolidated stack
operated by Google. Chapter 2 took that contrast as its reason for
pairing the products, and the readings have now substantiated it as a
finding about how the orchestration of programming assistance is
organised. Chapter 4 takes up what the arrangement does to programming
as labour. It reads capture and actuation, and the two forms the
orchestration layer takes, through the dimensions developed in Chapter
1.

\chapter{Chapter 4:
Discussion}\label{ch4__chapter-4-discussion}

\markboth{Chapter 4}{Chapter 4}

\section{4.1 The Frictionless
Surface}\label{ch4__the-frictionless-surface}

When I first opened Cursor, and later Antigravity, the immediate
experience was one of sudden acceleration: the capacity to summon code
at will, refactor functions, and orchestrate tests all without leaving
the editor. The interface felt empowering and almost entirely
\emph{frictionless}; I was tempted to announce that the cognitive load
of programming had simply been reduced by a more capable machine. My
entire project, thus far, has attempted to calibrate this impression
with some critical sensibility: the smoothness is not so much a costless
subtraction of the labour of assembling context and executing code
\emph{but} its relocation, out of the editor on my machine and into a
proprietary configuration I could neither own nor see into.

That configuration is the orchestration layer, reconstructed in the
previous chapter as the middleware that \emph{captures} the developer's
situation inward and \emph{actuates} the model's response outward. This
chapter turns from what the layer \emph{is} to what it \emph{does},
asking how it reorganises programming as a labour process, and what its
arrival at the point where code is authored reveals about the reach of
platform capital into the production of software.

The discussion proceeds in four movements. I begin with what
\emph{capture} and \emph{actuation} do to the labour of programming,
tracing how its productive capacities shift from the developer to the
platform (§4.2), then read that relocation as \emph{upstream}
platformisation reaching the point where code is written, rather than
the downstream sites earlier scholarship has addressed (§4.3). The
futures the providers project follow, as the register in which the
relocation is made to \emph{feel natural} (§4.4), before a closing
synthesis draws the labour-process and platform readings together
(§4.5). The three dimensions set out in Chapter 1---technical locale,
governance, and imaginary---run through all four as lenses rather than
separate compartments, encountered at the production interface all at
once.

\section{4.2 Capture, Actuation, and Programming as
Labour}\label{ch4__capture-actuation-and-programming-as-labour}

\emph{Capture} of AI-IDEs' orchestration layer relocates the conceptual
work of programming, moving the productive knowledge that traditionally
afforded programmers their responsible autonomy into the proprietary
apparatus. A developer working in an un-augmented editor decides which
files bear on the problem at hand, which segments of a large codebase
are relevant to their work, which earlier commitments still hold, and
how much of all of it to keep in view. The assembly of that working
context is itself a programming act, and arguably a skilled one. Through
\emph{capturing}, the orchestration layer shifts this assembly onto the
provider's infrastructure. This relocation exposes the developer's
cognitive process to external monitoring and subsumes it under the
software providers' opaque logic. The developer writes the request, and
the orchestration layer determines which files are included, what
earlier context to preserve, and which retrieved passages are placed
before the model, returning the result of that assembly as the reply the
developer then edits (Chapter 3, §3.2.2). The codebase ceases to be
something the developer holds in their organic memory; instead,
externalising this knowledge creates a dependency on an indexing backend
that the provider governs (§3.2). Braverman (1974, 51) described the
characteristic motion of capitalist machinery as the absorption of the
conceptual dimension of work into the apparatus, dissolving the unity of
conception and execution that skilled labour had held together. When
conception and execution are fragmented, skilled intellectual labour
becomes legible, predictable, and thus controllable by capital, severely
reducing the worker's bargaining power; Chapter 1 made the question
whether AI-IDEs operate in this Bravermanian manner the test for the
case (§1.2). \emph{Capture} confirms that they do so at the production
interface. The first pass of conception, regarding what a problem
consists of and what context it requires, is now authored by the layer,
and the developer meets it as a draft to edit rather than
compose.\footnote{The claim concerns the configuration the tools
  present, not a measured loss of competence among developers. Whether
  first-pass authorship, once relocated, atrophies as a competence is a
  question about practice over time that the present method, confined to
  the configurations themselves, cannot settle; it is among the
  questions a longitudinal or ethnographic study could take up (§2.5).}

\emph{Actuation} now channels the developer's agency of execution
through technical mediation between the LLM and the user's machine. A
model's tool call becomes a written file or an executed command
\emph{only} when the local client parses and runs it, where the
orchestration layer governs that passage through an approval policy.
While this policy is customisable and the developer ultimately
authorises the action, this form of control remains superficial. The
developer acts as a veto-wielding gatekeeper, while the actual
decision-making process is obscured by designed opaqueness, such as
hidden chain-of-thought, automated routing, and the inherent probabilism
of LLM inference. The decision to act is the model's, taken on the
provider's infrastructure, whereas the act is performed locally. Between
the two stands an ostensibly frictionless yet \emph{gating} interface
the provider designed, that is, the conversational channel that
collapses the previously distinct interfaces such as the editor,
terminal, and remote APIs so that the chat window and natural language
become the dominant \emph{protocol} governing what passes from intention
to effect for AI-assistance (Galloway 2012, 101), where actuation
mechanisms reach out to distinct interfaces on the developer's (and
models') behalf. While the two products set the boundary of actuation
with different strictness, and Cursor extends it off the machine to
provider-hosted virtual machines, the difference matters less than the
shared \emph{relocation} both perform (§3.2.3, §3.2.4). If
\emph{capture} is where the orchestration layer absorbs the conception
aspect of programming-as-work, \emph{actuation} is where it interposes
itself in the execution of programming. The developer still authorises
each act, but authority over execution now passes through machinery the
developer neither owns nor inspects, which is the more literal sense by
which the orchestration layer reorganises the labour process from
\emph{within}, and not merely reconfiguring their terms of access.
Concrete execution of programming work, mediated through the
orchestration layer and LLM inference, is no longer solely the
developer's sovereign act but begins to manifest as algorithmic
proposals awaiting human validation.

\emph{Capture} and \emph{actuation} describe what the orchestration
layer does with the work; the provider also governs whether the
developer may use it at all. AI-assistance is metered through
subscription tiers and quotas, so the augmented instrument that now
performs the work is \emph{rented} rather than owned, priced per seat
and per request and withdrawn when payment stops (§3.1, §3.2.4). The
same terms bound the capture-actuation conversions before one encounters
AI-IDE features, where privacy and telemetry defaults determine what
capture may retain and where actuation might reach (§3.2.3). The
developer still directs the work, but only so within limits the provider
sets and can \emph{reset}. Chapter 1 named the IDE a means of production
(§1.2); for AI-IDEs the production means is leased. The lease model of
this modern productive machinery marks the contractual character of the
capitalist enclosure \emph{capture} and \emph{actuation} perform in
technical form.

Read together, the capture-actuation mechanism affords the control of
programming work where the programming-specific labour-process tradition
has consistently traced, in the design of the instrument rather than the
supervision of the worker. Recall that Kraft (1977, 13--18) traced the
routinisation of programming to the division of its roles; Greenbaum
(1979) to the information systems through which the work was
reorganised; Barrett (2001, 30) to the hybrid arrangements that fold the
developer's own investment in the craft into the structure that directs
it. Along this genealogy, the orchestration layer can be recognised as
the latest such instrument of capital's attempted control of programming
labour, and perhaps the most intimate, by operating upstream at the
level of the individual request well before the code is even written. By
intervening at the moment of request formulation, the layer fragments
conceptualisation and harvests what Virno calls the `general intellect'
of programmers, the communicative and cognitive capacities of the many,
absorbing it into proprietary machinery as a resource for the firm
(Virno and Lotringer 2007, 64--65). A further turn follows: the
orchestration layer is itself a work of programming, built by developers
and trained on the corpus of code that developers have written, so the
capacities it absorbs are drawn from the same labour that produced it.
Kelty (2008, 6--7) described the recursive public of free software as a
community that maintains the infrastructure through which it associates.
In the AI-IDE configuration, one witnesses the erosion of the grounding
conditions that fostered such recursive publics. The open-source,
collectively-owned infrastructure that made recursive publics
structurally possible is replaced by the privatised capture of
intellectual work. The models Anysphere and Google deploy are trained on
collective programming work from public repositories, and the
orchestration layer continues to capture real-time user data to improve
proprietary models and services. The `recursivity' is no longer a
community maintaining its own infrastructure, but capital capturing the
developer's agency through private machinery. Kraft's formula for the
programmer who automated others while being automated in turn, `the
deskiller deskilled' (1977, 52), arrives at the scale of the platform,
where the functional capture that renders the developer's activity
legible to a model also doubles as exploitation towards the developer's
ongoing, tacit practices of programming as future training data, as a
downstream consequence following the intervention of programmers'
collective ownership of their instrument and their governance of
practices that the programming community once held in unity.

\section{4.3 Platformisation at the Point of
Production}\label{ch4__platformisation-at-the-point-of-production}

Read from the side of the platform rather than the worker, the same
capture-actuation conversion drives a dual accumulation. The provider
owns the infrastructure through which programming is now conducted, and
through capture draws the ongoing activity that passes through it back
as proprietary data---\emph{not} the finished code, which downstream
platforms already store and draw power from as it circulates, but the
\emph{process} by which that code comes to be written. The two
accumulate differently and underwrite different powers: ownership of the
means is a structural position from which access can be metered and
withdrawn, while the captured process is the raw material from which the
provider's models and services are improved, then fed back into the
instrument that captured it. Srnicek (2016, 43) identifies the
combination of owning the infrastructure through which an activity runs,
and harvesting that activity back as data at the centre of platform
capitalism. Chapter 1 extended from the interaction Srnicek described to
the production the AI-IDE governs, where production is itself a concrete
interaction the orchestration layer convenes between the developer, the
provider, and the contracted parties that perform hosting and inference
(§1.3).

One might object that AI-IDEs' constellation is no platform at all:
unlike social media, app stores, or search engines, a code editor
intermediates among no group of users; it has one principal user (the
developer), and so lacks the multi-sided market the platform is often
defined by. But such an objection benchmarks AI-IDEs against the wrong
member of Srnicek's own taxonomy. The multi-sided market is, indeed,
characteristic of his advertising and lean platforms; his \emph{cloud}
platforms, through his analysis of Amazon Web Services, are platforms
defined by another mechanism, one of owning the hardware and software
that other parties come to depend on and renting them out. The rental
model itself becomes the channel for data capture, and in line with its
fostering of infrastructural dependence, subsequently affords two
sources of platform power (Srnicek 2016, 36-38). That is very nearly the
AI-IDE's relation to programming work: the augmented instrument is
leased by seat and by request (§4.2), where the orchestration layer
convenes on the developer's behalf a constellation of supplier-parties,
such as the model, hosting, and subprocessing services that Srnicek
identifies among the groups a platform intermediates. The objection
would mistake the absence of a second \emph{user} group for the absence
of a platform relation; instead the relation merely requires a
provider-owned infrastructure capturing data-generating activity which
the AI-IDE supplies in full through its orchestration layer
configuration. Whether the constellation is brokered across contracted
firms (Anysphere/Cursor) or vertically held within one
(Google/Antigravity), the configuration of the instrument already
carries the relation to the developer and warrants its platform-oriented
account, rather than the specific corporate form of its providers.

Named from the platform literature, capture is \emph{datafication}, the
rendering of activity into a storable, processable resources (van Dijck,
Poell, and de Waal 2018, 32); at the AI-IDE the activity datafied is the
writing of code itself, taken at the keystroke as it is performed
(§3.1). The metering of access is \emph{commodification}, the productive
instrument rented by seat and by request, with the anticipated pricing
of delegated compute extending the meter from inference to the agent's
machine-time (§3.2.4). \emph{Selection}, more subtle in the case of
AI-IDEs, operates before the code is written, as the provider's routing
and defaults settle which model and capacities reach the developer at
their moment of request (§3.2.2).

Capture and actuation also recast Helmond's (2015, 8) double movement of
platformisation: an outward extension by which a platform's components
embed in sites beyond its boundaries, and an inward datafication that
draws back the activities those components captured. Helmond's case was
the social web, where Facebook's plugins reached outward into
third-party pages and returned user activity inward as data. The cases
differ in benefit (towards the user) but share a structure: the
webmaster is incentivised to embed a plugin for the engagement it
promises, whereas the developer adopts the AI-IDE for the convenience of
production (AI assistance), but each lets the platform's components
operate in a space it does not own. Helmond traced the movement across a
web of published pages (which can be understood as finished code
products); the orchestration layer runs it inside the instrument of code
production: \emph{actuation} becomes the outward extension, reaching
from the chat panel into the file system, the terminal, and the browser,
and, for Cursor's Cloud Agents, onto provider-operated machines.
\emph{Capture} is the inward datafication, drawing the developer's
situation back into the provider's infrastructure as the material from
which the next suggestion is built.

Reading capture and actuation as platformisation moves the analysis
upstream, to a site the platform literature has not reached. Platform
mechanisms have been studied at the points where finished work is
stored, circulated, and consumed, and, for software specifically, at the
downstream sites where code is governed once written; Bounegru (2024,
2212) offers the closest precedent in her account of GitHub as the
centrum of platformised software development, an object that, like the
repositories, registries, and SDKs surveyed in Chapter 1, sits
downstream of the keystroke (§1.3).\footnote{Chapter 1 (§1.3) walks this
  downstream literature in full: GitHub as platformised software
  development (Burkhardt 2020; Bounegru 2024; Birkinbine 2020),
  application stores (Dieter et al.~2019), API and SDK governance (van
  der Vlist et al.~2022; Pybus and Coté 2024), and cloud infrastructure
  as the substrate of contemporary AI (van der Vlist, Helmond, and
  Ferrari 2024). I gather them here only to mark their shared position
  downstream of the keystroke, against which the orchestration layer's
  upstream siting is the contrast.} The orchestration layer reaches the
editor, and so extends platform logics to the moment at which intention
is first rendered into code, the upstream pole of the circuit Chapter 1
traced (§1.5). The configuration, not the firm, carries the relation,
and it does so across the widest variation in corporate form the
category currently offers. Chapter 3 found Cursor brokering a disclosed
supply chain of separately contracted firms and Antigravity
consolidating its stack within Google (§3.3);\footnote{The point
  sharpened days after fieldwork closed. In June 2026 SpaceX announced
  an all-stock acquisition of Anysphere, folding Cursor into the same
  corporate group as xAI, the model lab SpaceX had acquired in February
  (Capoot 2026; Picchi and Cunningham 2026). The brokerage Chapter 3
  documented would then re-internalise as vertical integration, the
  editor, the model, and the underlying compute passing to a single
  owner. I record the deal as a development rather than analyse it, the
  more so as it remained unclosed at the time of writing; it runs,
  however, in the direction the platform reading anticipates, toward
  ownership of the full stack through which code is produced.} brokerage
and integration are two answers to a make-or-buy question about the
backend, not two answers to whether the arrangement is a platform. Where
Cursor distributes the means of production across many firms and
Antigravity concentrates them in one, each owns the orchestration layer
that sits between the developer and the work, and each meters the
developer's access to it, which justifies a mapping of platform
relations to feature-sets of the AI-IDE arrangement rather than of
either firm's corporate form.\footnote{Two cases cannot establish a
  universal; they establish only that the relation survives the widest
  variation in corporate form the category currently presents, from a
  fully brokered to a fully integrated stack. A product that broke the
  pattern, leaving capture and actuation on the developer's machine and
  metering nothing, would falsify the structural reading; the claim is
  open to that test as the category widens.}

Platform power at the production interface is fortified through
operationalised \emph{opacities} the developer cannot easily pierce.
Chapter 2 distinguished two opacities in the AI-IDE: the
\emph{algorithmic} opacity of a model whose reasoning is inaccessible in
principle and the \emph{proprietary} opacity of an orchestration layer
its operators disclose only in part (§2.1); Mackenzie (2019, 1990) names
the first, the constitutive opacity that arrives as platforms move from
the inspectable API operations to the algorithmic predictions of the
model. Chapter 3 located a third between them, the plain matter of
\emph{locale}: the request is observable as it leaves the machine and
returns as execution, while the work in between is physically remote,
dispersed across model endpoints and subprocessors (§3.3). The three
compound at the production interface, so that the datafication,
commodification, and selection just described run where the developer
has no instrument to inspect them. The seam between the developer's
machine and the provider's servers further obstructs the accountability
of software systems by severing the developer from the material
inscription of their own code. Code, in the account Chapter 1 took from
Kittler (1997, 150), is an inscription whose operation depends on the
medium that executes it; the developer who once wrote inscriptions for a
machine now issues intentions to a service that performs the material
conversion elsewhere, on infrastructure they cannot reach. Dourish and
Button (1998, 14) held a computational abstraction to be well designed
when its operation stays accountable to the user, available for
inspection when it matters; the orchestration layer is unaccountable in
their sense \emph{by construction}, and the platformisation it carries
upstream is therefore challenging to contest at the infrastructural
level. The developer \emph{can} refuse an individual proposal; they
cannot, however, reach the logic that produced it.

\section{4.4 Enclosure as
Empowerment}\label{ch4__enclosure-as-empowerment}

If the orchestration layer of AI-IDEs is hard to contest given the
\emph{locale} it operates in, the discourse that accompanies it ensures
the developer rarely arrives at even the wish to contest it. The
discursive framing providers attach to each feature assembles into a
\emph{sociotechnical imaginary}, a vision of programming's future that
shapes how the tools are adopted (Jasanoff and Kim 2009, 120; see also
§1.4), and at its centre is a single portrait of the developer as
\emph{orchestrator}. Cursor offers to `Delegate implementation' and runs
`Subagents\ldots{} in parallel'; Antigravity prescribes an `agent-first
future' and a `central command center' for `multiple autonomous agents'
(§3.2). The developer is framed to instruct, delegate, supervise, and
review; the operations they no longer \emph{have to} do, such as
code-writing, context retrieval, decision-making, and executing are
quietly taken over by the orchestration layer and its connected LLMs.
Reading marketing discourse alongside the software interface reveals a
corporate-driven anticipation regarding programming work: programming
grows \emph{less} intimate with code, and as shown parallel and
remote-agent features \emph{take} \emph{control}, the editor itself
becomes optional as the chat window takes priority over the file the
developer once kept open. Set against the imaginaries Chapter 1
identified, the AI-IDE propels productivity for individuals, promises
management more shipped under the same wage, and renders inevitability,
the `agent-first future' as the direction of history; the
democratisation imaginary of natural-language-to-product tools, that
anyone can code, is absent; for the AI-IDE does not promise that anyone
\emph{can} code, but that the coder is `promoted' to orchestrate (§1.4).

The imaginary towards the developer-as-orchestrator is symbiotic to the
relocation of conceptualisation and execution §4.2 traced.
\emph{Capture} intervenes at the first pass of conception; the imaginary
then justifies the surrender of embodied conception. \emph{Actuation}
interposed itself in execution; marketing materials and interface
language sanction the authority of the manager to programmers who wish
not to touch the work. Chun (2011, 66--67) argued that an interface
offers its user an imaginary relationship to the machine and produces,
through its defaults and conventions, the subject who takes that
relationship as natural. The orchestrator is produced in this way, not
asserted in marketing alone but built into the surfaces the developer
works in: the command centre that arranges agents as reports (artefacts)
to a manager's \emph{inbox}, the review queue that presents their output
as work to approve, or a \emph{Tab} suggestion awaiting acceptance. An
earlier Antigravity screen made the elevation explicit, telling the
developer they had been `elevated to a manager of agents'. While the
phrase has left the product by my time of writing, the subject position
it named is the one the present nevertheless reinforces.\footnote{Chapter
  3 (§3.2.4) records the screen as a historical capture not found on the
  live pages at the 2026 recheck. I read it as evidence of the subject
  position the imaginary assumes, not as a current claim about the
  product.}

The rapid adoption and scarce refusals of the developer community
towards the imaginary propelled by AI-IDE providers has persisted thus
far, because it \emph{need not lie}. The capability it celebrates is
real, and so are the structural incentives for adoption. In capitalist
production a more productive instrument re-informs the expected rate of
workers' output, and the developer who forgoes the tool risks redundancy
not because their craft has declined but because the imaginary has
recalibrated capital's anticipation of productivity through concrete
configurations of the machinery (AI-IDEs). Campolo and Crawford (2020,
3) describe the discourse around AI as an \emph{enchanted determinism}
that presents the technology as at once reliably effective and beyond
ordinary scrutiny. The AI-IDE imaginary mobilises both registers in its
vocabulary: data capture becomes \emph{context}, metering becomes the
\emph{cost of computation}, and routing becomes \emph{choice}; each
renaming converts a relation of control into a feature of the service,
and renders design decisions that could be made otherwise into the
natural shape of the tool. Through this vocabulary, subscription is
justified and questions of alternative configuration are repelled by
providers bundling AI-IDEs as the smallest contestable
denominator\footnote{As my analysis has attempted to show, AI-IDEs are
  better understood as assemblages of pre-existing programming tools
  (such as VS Code), novel constellations such as the orchestration
  layer, alongside various model providers and subprocessors. These
  parties are individually contestable and, in most cases,
  \emph{changeable}: users can switch models, IDE providers can
  re-assign subprocessing partners, relocate their services to another
  hosting platform, or reconfigure their orchestration design.}. Burawoy
(1979, 79) showed that consent to the labour process is manufactured
within the labour process itself, on terms capital has already set; the
AI-IDE imaginary manufactures consent one step earlier, at the point of
adoption, binding the real experience of enhanced capability to the
terms of enclosure.

The imaginary adds no concealment of its own, because the boundary it
appears to draw \emph{is} the technical arrangement, already observable
from the developer's side. The same layer that affords AI assistance
also delimits where the developer may act, on the proposal and artefacts
at the \emph{surface} and not on the logic behind it. The boundary of
visibility and consequently AI-IDEs' accountability is at once a
\emph{technical} constellation in action, the orchestration architecture
withholding the work, and an \emph{ideological} register with the
developer positioned as someone for whom the work is not worth seeing.
Technical locale and imaginary are not two boundaries but one, met at
the production interface as a single surface.\footnote{The non-exposure
  is \emph{constitutively}, not contingently, both technical and
  ideological, so analysing the two dimensions apart, as this chapter
  does, is a convenience the production interface does not, by itself,
  afford.} The refusals are scarce because the imaginary leaves little
to refuse: \emph{imaginaries} consecrate an assemblage of separable,
negotiable parts as a single artefact, and the developer is left to
contest the bundle while the politics at the models, subprocessors, and
the orchestration design within them remain unquestioned.

\section{4.5 Real Subsumption by
Platform}\label{ch4__real-subsumption-by-platform}

The labour-process, platform, and imaginary readings, when taken
together, reveal a broader tendency for programming labour in relation
to capital. Chapter 1 set out, after Marx, two ways capital may take
hold of a labour process: \emph{formal} subsumption integrates an
existing practice into capitalist relations without transforming its
technical organisation, while \emph{real} subsumption reorganises the
work itself by configuring the instruments of production, conditions of
their reproduction, and/or the property relation between worker and
apparatus (§1.2). I propose that AI-IDE is best read as symptomatic of
the latter, because it performs two of these reconfigurations
constituting real subsumption. \emph{Capture}-\emph{actuation} remake
the instrument by moving the conception and execution of programming
into the orchestration layer; the rental model of AI-IDEs intervenes the
property relation, metering and charging access to the layer through
which the work is performed. The two are inseparable in effect because
they are enacted through same layer configuration; in other words, the
instrument the developer rents to use \emph{is} simultaneously the
instrument that reorganises the work. Platformisation and the
reorganisation of labour are usually \emph{not} carried forward as a
single process; the labour consequences usually \emph{follow}
platformisation.\footnote{Ride-hailing platforms may serve as a
  productive counter-example. Platforms like Uber, Didi, and Gojek own
  the dispatch, pricing, and rating infrastructure and datafy every
  transaction, but they own no part of the instrument of the work. The
  car and the driving, \emph{so far}, stay the driver's, and as such the
  labour process is not remade but only re-organised with platform
  logics in the sense that the labour can be provisioned and surveilled,
  and the labour consequences follow \emph{downstream}, through
  managerial or economic pressure rather than ownership of the means.
  The AI-IDE differs by providers \emph{owning} the productive
  instrument, or analogically speaking, platforms owning the cars and
  bikes in the case of ride-hailing. For concrete discussion on the
  labour conditions of ride-hailing and gig economies in general, see
  van Doorn (2020); van Doorn and Badger (2020).} A platform can own and
meter the channel to a labour process it leaves otherwise unchanged, and
in such cases the relation amounts only to formal subsumption.
Platformisation of programming and the reorganisation of its labour
process bind in the AI-IDE: to meter access to the layer is to meter the
means by which conception and execution are now performed. Real
subsumption is here \emph{mobilised by} the platform relation that makes
the product possible to begin with. The imaginary presents that
reorganisation to the developer as a promotion, and so secures consent
to it.

The provider can withdraw access, re-route defaults, and feed the
captured process back according to its stated terms to improve the
models it offers (§3.1, §3.2.5); those power circuits evoke further
\emph{consequences} of the property relation but do not constitute it.
Access \emph{rented} rather than owned is \emph{already} the altered
relation between developer and means, which persists whether or not the
provider exercises them further (i.e., what companies do with captured
usage data). The same conversion answers both questions the Introduction
posed. It reorganises programming as a labour process. The capacities
that once defined the developer's command of the work pass to
provider-owned, metered services: the construction of context, the
selection of means, the authority over execution, the knowledge of the
codebase. The developer keeps the writing of the request and the review
of the output (§3.2.2, §4.2) but the layer is now \emph{capable of}
intervening at the first pass. And it reveals platform power at a site
the tradition had not reached. Datafication, commodification, and
selection, traced where software is stored, circulated, and consumed,
now reach the writing of the request itself, where the act is datafied
at the keystroke, metered by seat and request, and pre-shaped by the
provider's routing of model and capacities (§4.3).

This reorganisation remains a tendency and not a finished state;
interpretation, architecture, and judgement stay with the developer.
Many developers still work without these tools, but my claim does not
depend on how many do. Real subsumption transforms the conditions under
which programming is performed, and its reach follows from that
transformation however many developers adopt it. The reorganisation
resets the productivity expected of programming labour, reshapes the
toolchains and hiring through which developers work, and trains its
apparatus on the collective corpus the field produces, including the
reluctant developer's public code repositories. The developer who
declines the tool still works on terrain the reorganisation has
reshaped; non-adoption therefore becomes a position \emph{within} the
reorganised labour relation.\footnote{The mechanism is value-theoretic.
  Once a more productive method becomes general, it lowers the socially
  necessary labour time for the output and so devalues the labour
  measured against it, which is how real subsumption tends to generalise
  through the coercive law of competition rather than through individual
  uptake (Marx 1976 {[}1867{]}; on relative surplus value, 434--37). I
  hold the present argument at the level of the labour process and its
  conditions, and do not press the value-form analysis the thesis
  otherwise sets aside.}

The previous section closed on how the imaginary renders AI-IDE
providers' arrangement by consecrating an assemblage of separable,
separately owned parts as a single artefact the developer may accept or
refuse, with its parts bundled beyond questioning. A structural,
technographic account does the opposite work of taking-apart and
revealing, by returning AI-IDEs to their separable and separately owned
components the imaginary had fused together, identifying the model and
the parties that host and serve it, the design of the layer, and the
contractual policies that govern and price user access. Where the
abstraction forecloses its own \emph{accountability} of AI-IDEs as
productive information systems, a structural reading helps identify what
and where accountability remains. The layer cannot be laid open to
inspection, but naming its concealed relocation makes the configuration
legible as \emph{components}. The account, however, \emph{cannot} reach
the question Chapter 2 left with the developer, whose agency is confined
to making sense of and acting within a partly unaccountable system.
Questions of what developers will make of the `promotion', where they
might refuse a default or contest a term, or whether the relocated
first-pass authorship will be missed or forgotten turn to situated
practice and need a method this thesis did not employ; the Conclusion
reflects on those limitations. A structural account establishes
\emph{some ground} for any contest the developer might mount; only once
the configuration is taken apart would the platforms' terms become
contestable again.

\chapter{Conclusion: A Closing of a
Beginning}\label{conclusion__conclusion-a-closing-of-a-beginning}

\markboth{Conclusion}{Conclusion}

How do we study something that moves \emph{this fast}? AI technologies
and products advance by the increment of weeks and days; models have
deprecated, upgraded, switched, policy pages rewritten, interfaces
redesigned, each in the time it takes to draft a single chapter. This
thesis was drafted and redrafted repeatedly, partly given our shared
struggles of writing and partly because I have been scoping a moving
target. The configurations I documented are dated to a fieldwork window
between late 2025 and the middle of 2026, and several configurations
have already moved. Antigravity has diverged into two separate products
by June 2026; Anysphere, owning company of Cursor, struck a deal with
SpaceX on June 16, amidst the final days of my writing. These
predicaments have been the condition of my inquiry, and it would likely
remain the case for future scholars interested in this field. The thesis
demands a closing that I have been reluctant to offer, because my
project has been an \emph{attempt} at reading a moving object before it
stops moving. The pages behind this one close that attempt; but the
novel constellations we encounter \emph{will} proceed, and they await no
scholar's contestation.

Then, how could we hold the frontier accountable, when the object
refuses to settle?

A \emph{meaningful} \emph{account} asks at least two things of us, and I
felt both as conditions of our work. The first is a matter of method and
nerve. Humanities research has tended to keep a cautious distance from
the technical interior of computational systems, treating code and
technical design as someone else's expertise. The frontier does not
permit that distance. Method and theory \emph{need to} move at a pace
closer to the object's own speed. To say anything precise about how
artificial intelligence reorganises work and other aspects of our
societies, one has to go inside the constellation, embody the practice,
learn how a request is routed or what a subprocessor does, and most
importantly, \emph{refuse to flinch} at their complexity. The second
demand is harder, because it concerns our institutions rather than our
nerve. Producing careful studies is not sufficient if the institutional
rhythm of publishing runs slower than the object it describes. If our
work arrives already historical under institutionalised visibility, only
true of a product that has since been re-priced, pivoted, or withdrawn,
we would only be contributing to a corpus of historiography.

Two questions have guided my work. The first asked how AI-integrated
development environments reorganise programming as a labour process. The
second asked what that reorganisation reveals about the means by which
platform capitalism reaches into the production of software. Both
converged on a single piece of machinery that I call the
\emph{orchestration layer}: the proprietary middleware that sits between
the developer's request and the model's inference. I argue that the
orchestration layer is structurally necessary for applied AI-assistance
because of LLMs' inherent demand for context management, next to the
fact that LLM inference can only take effect to the extent that it
\emph{connects to} or \emph{flattens} pre-existing interfaces. Across
the two products I examined, Cursor and Antigravity, each employs an
orchestration architecture to afford AI-assistance that bridges the
inherited open-source editor to remotely hosted LLMs. The layer works in
two directions: it \emph{captures} the developer's situation inward into
tokens a model can read, and it \emph{actuates} the model's response
outward, turning a parsed instruction into a written file or an executed
command back on the developer's machine.

The smoothness a developer feels on first opening one of these editors
is not a subtraction of that labour but its \emph{reorganisation},
relocated out of the editor on hardware the developer controls and into
a configuration they can neither possess nor inspect. Metered by seat
and by request, the augmented instrument is rented rather than owned;
and the layer the developer rents also performs the conception and
execution that previously defined programming work. Marx called such
reorganisation from \emph{within} as real subsumption. In the case of
AI-IDEs, real subsumption is mobilised by the platform relation itself
extending to the code production process, which directly addresses
developers as its subject both as consumer and worker.

From the perspective of broader platform economies, Anysphere and
Google, respectively, position themselves as \emph{broker} and
\emph{extended integration}. Cursor brokers a disclosed and
heterogeneous supply chain, dispatching to model providers it does not
own and storing its indexes with companies it separately contracts;
Antigravity consolidates the same functions within a single Google
stack, from identity to inference and extensions. The relation to the
developer persists regardless of the variation in corporate forms,
because the platformisation of programming is carried by the
configuration of the \emph{instrument} which is now entangled with
routing circuits to model providers.

Stated as contributions, my work offers three. The first is empirical,
in my \emph{reconstruction} of the orchestration layer from
institutional and material traces its operators reveals only in part.
The second is theoretical: scholarship on the platformisation of
software had reached the repository, the store, the registry, and the
API, and code governance \emph{after} it is written; I have identified
that the orchestration layer reaches the editor where intention is first
rendered into code, and carries platform logics to the \emph{upstream}
end of production the literature has yet to converge under its account.
Read under labour-process theory and platform theory, I have showed that
the absorption of conception and execution Braverman traced into the
machinery of capital and the extension of platform power to the moment
of authorship, where conception and execution can be fragmented through
AI-IDEs' \emph{capture-actuation} logics. The third is methodological,
where I present a taxonomy of AI coding tools, an adopted walkthrough
method in the case where use-cases becomes diverse, and
\emph{Stepthrough}, an open-source instrument built to turn screen
recordings into annotatable frames.

Within the Humanities, the IDE has often been treated, where it has been
treated at all, as a neutral container for programming, the intermediate
process prior to the thing studied, and it has sat outside the platform
account because it used to run on the developer's own machine. Once the
most capable editor becomes a provider's service, the means of
production of software becomes a media object, because it now carries a
rent-relation; and the developer, who built the platforms the discipline
has spent two decades analysing, is met as their \emph{user} at the
point of code production. The production instrument of code, and not
only the circulation and consumption of finished code-as-media, falls
inside the platform account; the tools through which software is made
are now among the platformed objects, and thereby warrant
political-economy attention.

My account stops at an edge that invites the work to come. I described
the configurations these products present, not the developers who will
live inside them, and the discussion closed on questions a structural
reading cannot settle, about \emph{people} at reorganised work and about
\emph{praxis} changing over time. Answering them would take the methods
beyond what I employed here: ethnography in developer workplaces,
longitudinal study of how skill persists or degrades when its exercise
is delegated, and an account of collective response to platform
arrangements such as the refusal to upgrade or resistance to gating
systems. These will be my inquiry's natural continuation, for the
politics of the arrangement will be decided in practice, where a
structural account can only \emph{point toward}. My scope was narrow for
future wider studies to widen: the agentic command-line and
natural-language-to-product tools I set aside reach the same upstream
site by other routes, and the enterprise tiers I could not explore would
reveal how this labour reorganisation would meet professional
programming at organisational scale.

The one thing a structural account \emph{can} do, and the reason I have
insisted on technical detail through chapters many humanities readers
would have wished to skip, is to take the bundle back apart, returning
the single artefact the imaginary offers to the separable parts it
renders as a whole. Solely identifying those parts does not make them
contestable, but it is the precondition of any contest to come by
allowing developers to resist beyond the surface. Without doing so, a
single user may decline a suggestion but leave unchanged the technical
logic that produced it, the ownership that meters it, yielding only to a
refusal already afforded and orchestrated by the terms providers have
set.

I return, at the close, to the questions I began with. The humanities
cannot afford to wait for the frontier to settle, because it will not.
The terms under which software is produced are being set \emph{now}, at
the speed of weeks, by parties who describe their work in the vocabulary
of empowerment while the disciplines best equipped to ask \emph{on whose
terms} are still waiting in line for peer-reviews. If anything my thesis
demonstrates, it is that we as media scholars \emph{can} enter the
technical thicket and come back with something the engineering
literature does not supply, an account of what is being enclosed at the
point where code is written, and of the labour and the ownership the
frictionless surface keeps from view. To study the frontier is to accept
that every conclusion is the closing of a beginning; a beginning of an
effort to keep the media landscape legible, and so contestable, at its
emergence and as it unfolds.

\chapter{Appendix A: Documentary
Sources}\label{appendixA__appendix-a-documentary-sources}

\markboth{Documentary Sources}{Documentary Sources}

Web sources from the two AI-IDE product corpora (Cursor and Antigravity)
are cited in the body text using the shorthand (Cursor 2026, slug) or
(Antigravity 2026, slug). Each slug is the page's path under the
product's domain (\texttt{https://cursor.com/} and
\texttt{https://antigravity.google/} respectively) and resolves to the
full URL listed in the tables below. Both corpora were accessed and last
verified on 26 May 2026.

This index documents the page-level provenance for documentary claims
drawn from the product corpora. As seen in the Analysis chapter, the two
corpora are treated bibliographically as continuously updated corporate
sources (Cursor 2026 and Antigravity 2026). Model-provider, substrate,
and adjacent infrastructure sources are listed separately at the end of
this appendix.

Every page listed below was archived to the Internet Archive (via the
Wayback Machine, \url{https://web.archive.org}) on 26 May 2026 using a
custom script, so that a fixed snapshot of each page as accessed remains
retrievable through the Wayback Machine even where the live page has
since changed.

A working copy of this index and annotated URLs is deposited in the
project's OSF repository at \url{https://osf.io/6tm39/}.

\section{Cursor
(Anysphere)}\label{appendixA__cursor-anysphere}

\footnotesize

\begin{longtable}{@{}>{\raggedright\arraybackslash}p{0.30\linewidth} >{\raggedright\arraybackslash}p{0.34\linewidth} >{\raggedright\arraybackslash}p{0.28\linewidth}@{}}
\toprule
\textbf{Slug} & \textbf{Page} & \textbf{URL} \\
\midrule
\endhead
security & Security and privacy & \url{https://cursor.com/security} \\
pricing & Pricing and quota tiers & \url{https://cursor.com/pricing} \\
tab & Cursor Tab product page & \url{https://cursor.com/tab} \\
product & Cursor agents product page & \url{https://cursor.com/product} \\
cloud & Cloud Agents & \url{https://cursor.com/cloud} \\
changelog & Changelog & \url{https://cursor.com/changelog} \\
docs & Documentation hub & \url{https://cursor.com/docs} \\
docs/models-and-pricing & Models and pricing & \url{https://cursor.com/docs/models-and-pricing} \\
docs/agent/overview & Agent overview & \url{https://cursor.com/docs/agent/overview} \\
docs/agent/tools/browser & Browser agent & \url{https://cursor.com/docs/agent/tools/browser} \\
docs/agent/tools/search & Codebase search and context tools & \url{https://cursor.com/docs/agent/tools/search} \\
docs/cloud-agent & Cloud agents hub & \url{https://cursor.com/docs/cloud-agent} \\
docs/extension-api & Extension API (MCP) & \url{https://cursor.com/docs/extension-api} \\
trust.cursor.com/subprocessors & Cursor Trust Center subprocessors & \url{https://trust.cursor.com/subprocessors} \\
\bottomrule
\end{longtable}

\normalsize

\section{Antigravity
(Google)}\label{appendixA__antigravity-google}

\footnotesize

\begin{longtable}{@{}>{\raggedright\arraybackslash}p{0.30\linewidth} >{\raggedright\arraybackslash}p{0.34\linewidth} >{\raggedright\arraybackslash}p{0.28\linewidth}@{}}
\toprule
\textbf{Slug} & \textbf{Page} & \textbf{URL} \\
\midrule
\endhead
docs/plans & Subscription plans & \url{https://antigravity.google/docs/plans} \\
docs/models & Agent model configuration & \url{https://antigravity.google/docs/models} \\
docs/agent-modes & Agent modes & \url{https://antigravity.google/docs/agent-modes} \\
docs/strict-mode & Strict Mode operations & \url{https://antigravity.google/docs/strict-mode} \\
docs/settings & Settings and configuration & \url{https://antigravity.google/docs/settings} \\
docs/faq & FAQ & \url{https://antigravity.google/docs/faq} \\
docs/knowledge & Knowledge Items (cross-session memory) & \url{https://antigravity.google/docs/knowledge} \\
product/antigravity-ide & Antigravity IDE product page & \url{https://antigravity.google/product/antigravity-ide} \\
product/antigravity-2 & Antigravity 2.0 product page & \url{https://antigravity.google/product/antigravity-2} \\
blog/introducing-google-antigravity & Introducing Google Antigravity & \url{https://antigravity.google/blog/introducing-google-antigravity} \\
changelog & Changelog & \url{https://antigravity.google/changelog} \\
releases & Version history & \url{https://antigravity.google/releases} \\
terms & Terms of Service & \url{https://antigravity.google/terms} \\
\bottomrule
\end{longtable}

\normalsize

\section{Model-provider, substrate, and adjacent infrastructure
sources}\label{appendixA__model-provider-substrate-and-adjacent-infrastructure-sources}

These URLs ground subsidiary claims about model providers, the Code-OSS
substrate, and the subprocessors named in the Cursor Trust Center; they
appear less frequently in body text than the two product corpora above.
They too were archived to the Wayback Machine on 26 May 2026.

\footnotesize

\begin{longtable}{@{}>{\raggedright\arraybackslash}p{0.30\linewidth} >{\raggedright\arraybackslash}p{0.34\linewidth} >{\raggedright\arraybackslash}p{0.28\linewidth}@{}}
\toprule
\textbf{Domain} & \textbf{Page} & \textbf{URL} \\
\midrule
\endhead
ai.google.dev & Gemini models documentation & \url{https://ai.google.dev/gemini-api/docs/models} \\
ai.google.dev & Gemini API terms and additional terms & \url{https://ai.google.dev/gemini-api/terms} \\
cloud.google.com & Gemini Enterprise Agent Platform & \url{https://cloud.google.com/products/gemini-enterprise-agent-platform} \\
codeassist.google & Gemini Code Assist & \url{https://codeassist.google/products/business} \\
one.google.com & Google AI plans & \url{https://one.google.com/about/google-ai-plans/} \\
codelabs.developers.google.com & Antigravity getting-started codelab & \url{https://codelabs.developers.google.com/getting-started-google-antigravity} \\
policies.google.com & Google Privacy Policy & \url{https://policies.google.com/privacy} \\
platform.claude.com & Claude models overview & \url{https://platform.claude.com/docs/en/about-claude/models/overview} \\
anthropic.com & Anthropic acceptable use policy & \url{https://www.anthropic.com/legal/aup} \\
anthropic.com & Claude deployment on Google Vertex & \url{https://www.anthropic.com/news/expanding-our-use-of-google-cloud-tpus-and-services} \\
openai.com & OpenAI API platform & \url{https://openai.com/api} \\
openai.com & Terms of use (RoW) & \url{https://openai.com/policies/row-terms-of-use} \\
openai.com & Services agreement & \url{https://openai.com/policies/services-agreement} \\
help.openai.com & OpenAI open-weight models (gpt-oss) & \url{https://help.openai.com/en/articles/11870455-openai-open-weight-models-gpt-oss} \\
baseten.co & Baseten — custom model serving & \url{https://www.baseten.co/} \\
together.ai & Together AI — custom model hosting & \url{https://www.together.ai/} \\
turbopuffer.com & Turbopuffer — Cursor customer page & \url{https://turbopuffer.com/customers/cursor} \\
cloudflare.com & Cloudflare — reverse proxy and security & \url{https://www.cloudflare.com/} \\
electronjs.org & Electron framework & \url{https://www.electronjs.org/} \\
electronjs.org & Electron / VS Code debugging & \url{https://www.electronjs.org/docs/latest/tutorial/debugging-vscode} \\
\bottomrule
\end{longtable}

\normalsize

\chapter{Appendix B: Walkthrough Screenshots and
Annotations}\label{appendixB__appendix-b-walkthrough-screenshots-and-annotations}

\markboth{Walkthroughs}{Walkthroughs}

This appendix is the primary record behind the onboarding readings in
§3.1. Each documented session is a screen-capture sequence taken during
a first-run installation and sign-in on a clean machine (macOS, Apple
Silicon); interface text quoted in the body is transcribed from these
captures, and the capture references in the Chapter 3 footnotes (for
example, ``capture 16'') index the steps below.

The complete capture sets, Cursor (16 captures) and Antigravity (14
captures), with redacted copies where personal account details appear,
are deposited in the project's OSF repository at
\url{https://osf.io/6tm39/}. Each section below opens with a step index
and then reproduces the full redacted capture sequence, so that the
documentary basis for the onboarding analysis travels with the thesis.

\emph{Note.} All screenshots reproduced in this appendix are redacted
copies. Personal information visible during the documented sessions,
such as phone numbers, email addresses, and account identifiers, has
been removed. The walkthrough sequence is executed on an MacBook Pro
(M4) running macOS 26.5.1. Onboarding sequence recorded on Antigravity
version 2.0.1 (released May 19, 2026) and Cursor 3.7.0 (released June 5,
2026).

\section{Cursor (steps
1--16)}\label{appendixB__cursor-steps-116}

\begin{longtable}{@{}>{\raggedleft\arraybackslash}p{3em}@{\hskip 12pt}>{\raggedright\arraybackslash}p{\dimexpr\linewidth-3em-12pt\relax}@{}}
\toprule
\textbf{Step} & \textbf{Visible screen} \\
\midrule
\endhead
1 & Welcome screen with sign-up and login options. \\
2 & Web sign-up page with OAuth and email and name fields. \\
3 & Phone-number verification form. \\
4 & Phone verification code entry screen. \\
5 & Account setup: individual or team, plus role selection. \\
6 & Pro plan prompt. \\
7 & Data-sharing preference screen. \\
8 & GitHub connection prompt. \\
9 & Web setup completion screen. \\
10 & Browser-to-desktop sign-in handoff. \\
11 & Desktop login confirmation prompt. \\
12 & Return-to-Cursor browser prompt. \\
13 & Desktop start screen with project actions. \\
14 & Logged-in agent composer. \\
15 & Composer with workspace and privacy notification. \\
16 & Composer with model and activity menu open. \\
\bottomrule
\end{longtable}

\clearpage

\vspace*{\fill}

\noindent

\begin{minipage}{\linewidth}
\setlength{\parindent}{0pt}\centering
\includegraphics[width=0.82\textwidth,height=0.38\textheight,keepaspectratio]{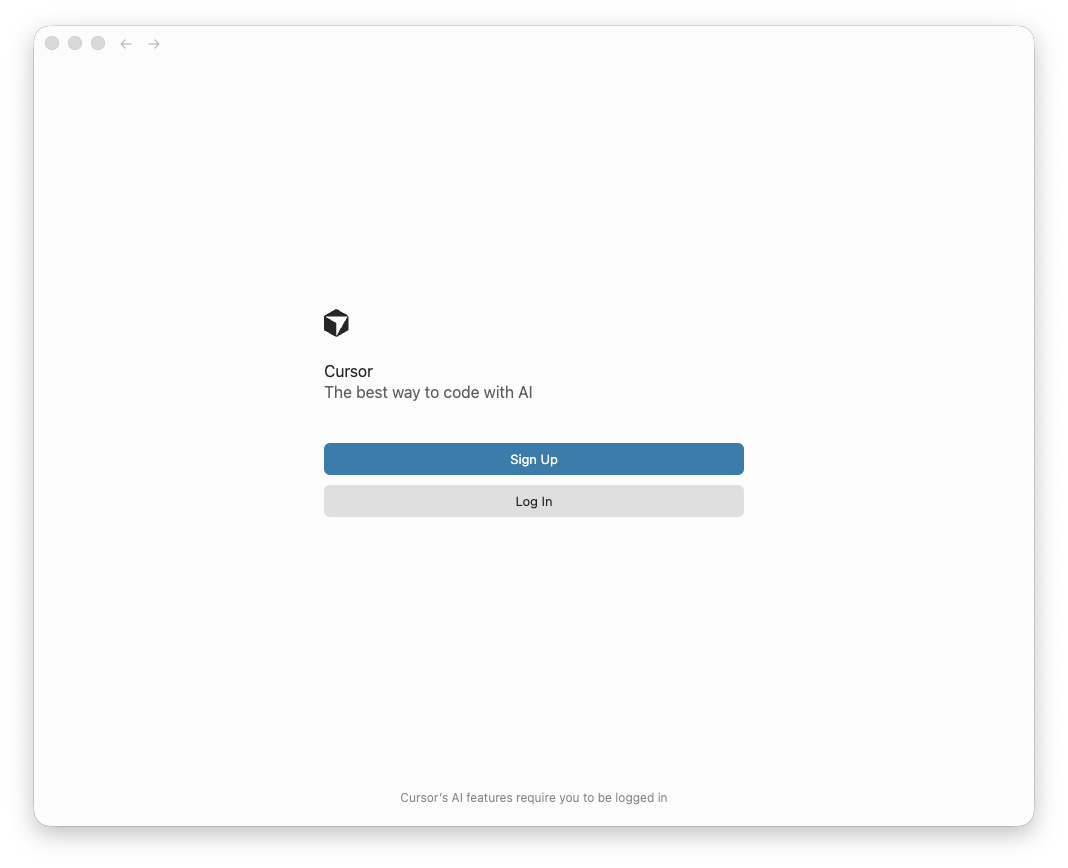}\par\vspace{2mm}
\textbf{Capture 1: Welcome screen with sign-up and login options.}
\end{minipage}
\par\vspace{\fill}

\noindent

\begin{minipage}{\linewidth}
\setlength{\parindent}{0pt}\centering
\includegraphics[width=0.82\textwidth,height=0.38\textheight,keepaspectratio]{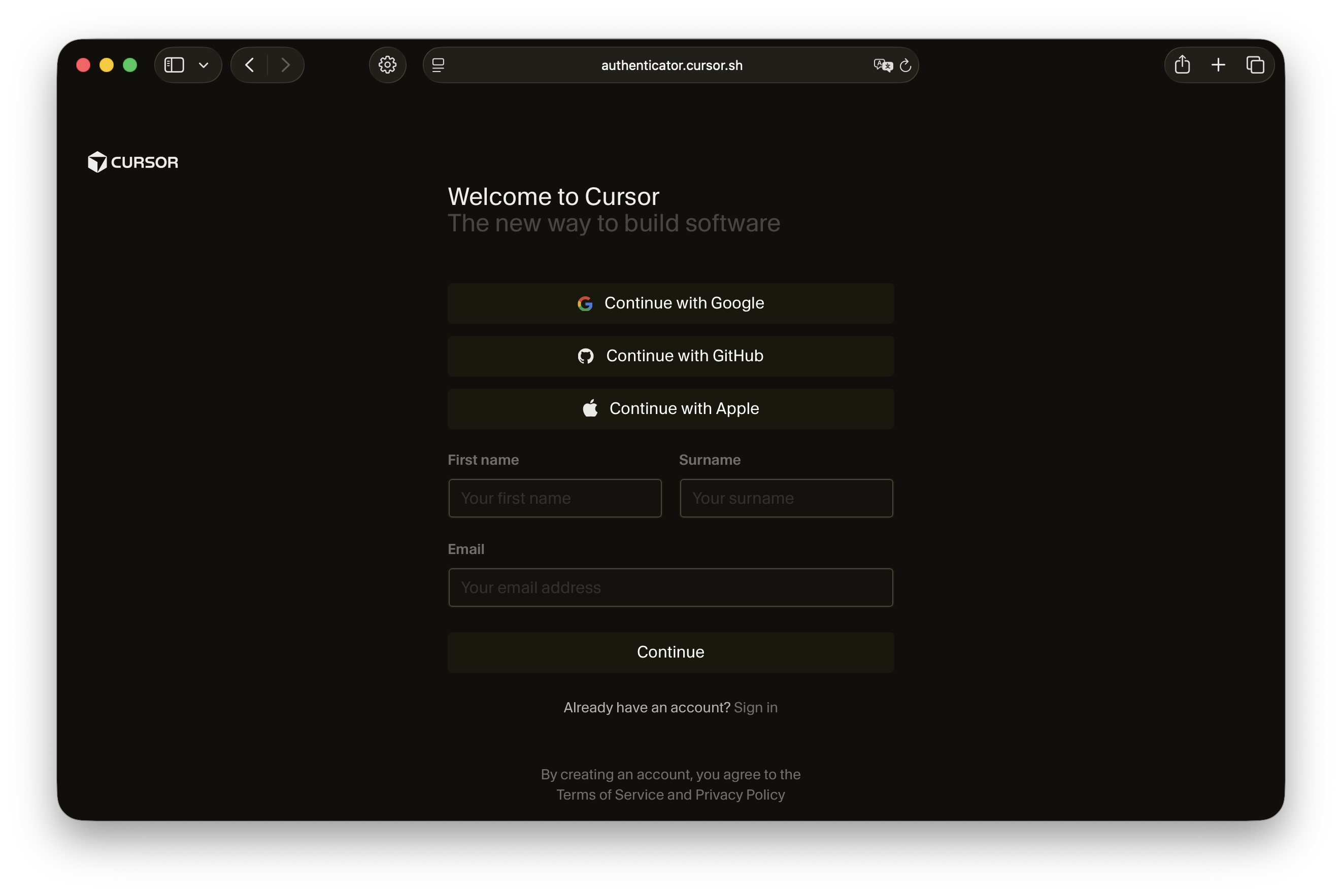}\par\vspace{2mm}
\textbf{Capture 2: Web sign-up page with OAuth and email and name fields.}
\end{minipage}
\par\vspace*{\fill}
\clearpage

\vspace*{\fill}

\noindent

\begin{minipage}{\linewidth}
\setlength{\parindent}{0pt}\centering
\includegraphics[width=0.82\textwidth,height=0.38\textheight,keepaspectratio]{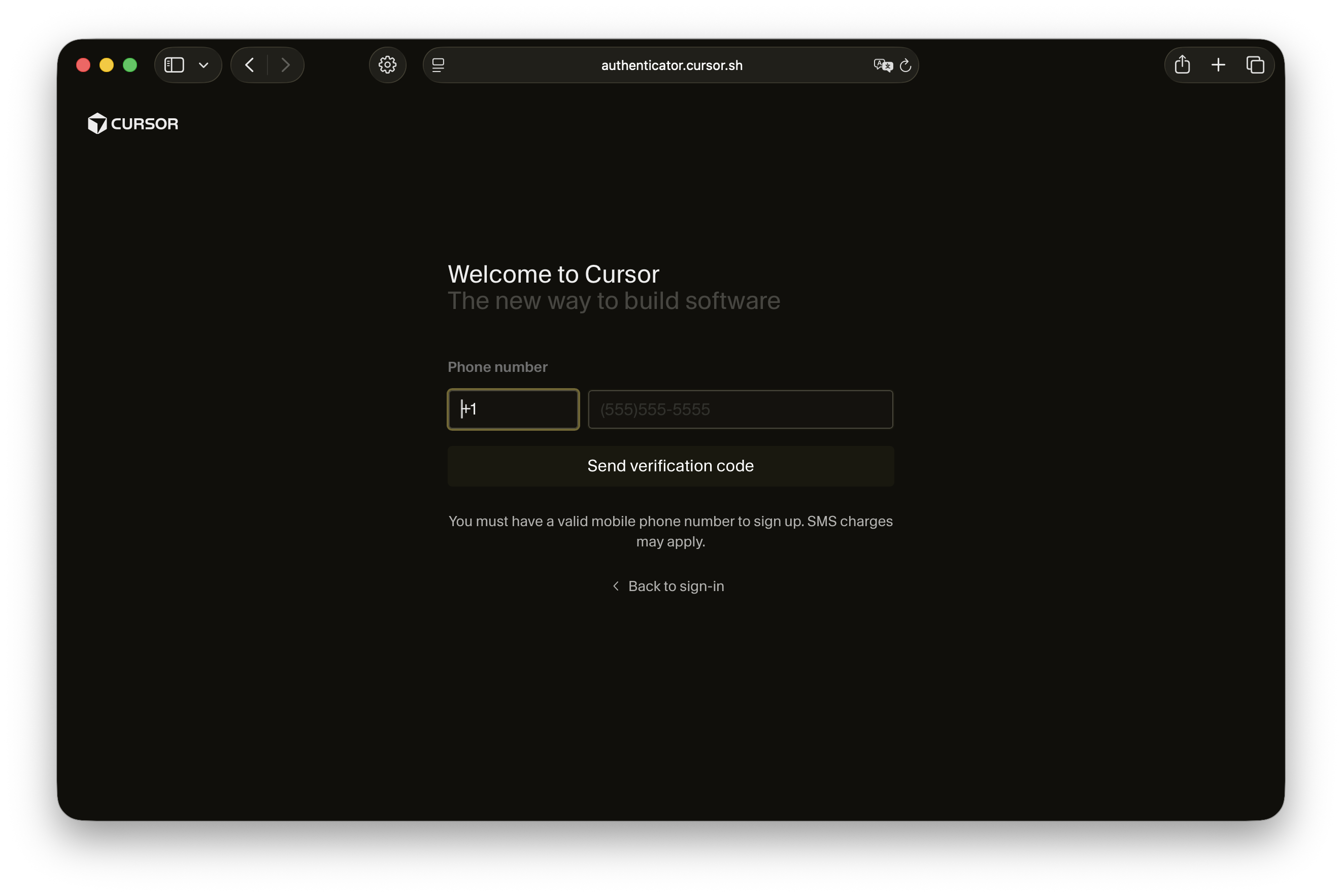}\par\vspace{2mm}
\textbf{Capture 3: Phone-number verification form.}
\end{minipage}
\par\vspace{\fill}

\noindent

\begin{minipage}{\linewidth}
\setlength{\parindent}{0pt}\centering
\includegraphics[width=0.82\textwidth,height=0.38\textheight,keepaspectratio]{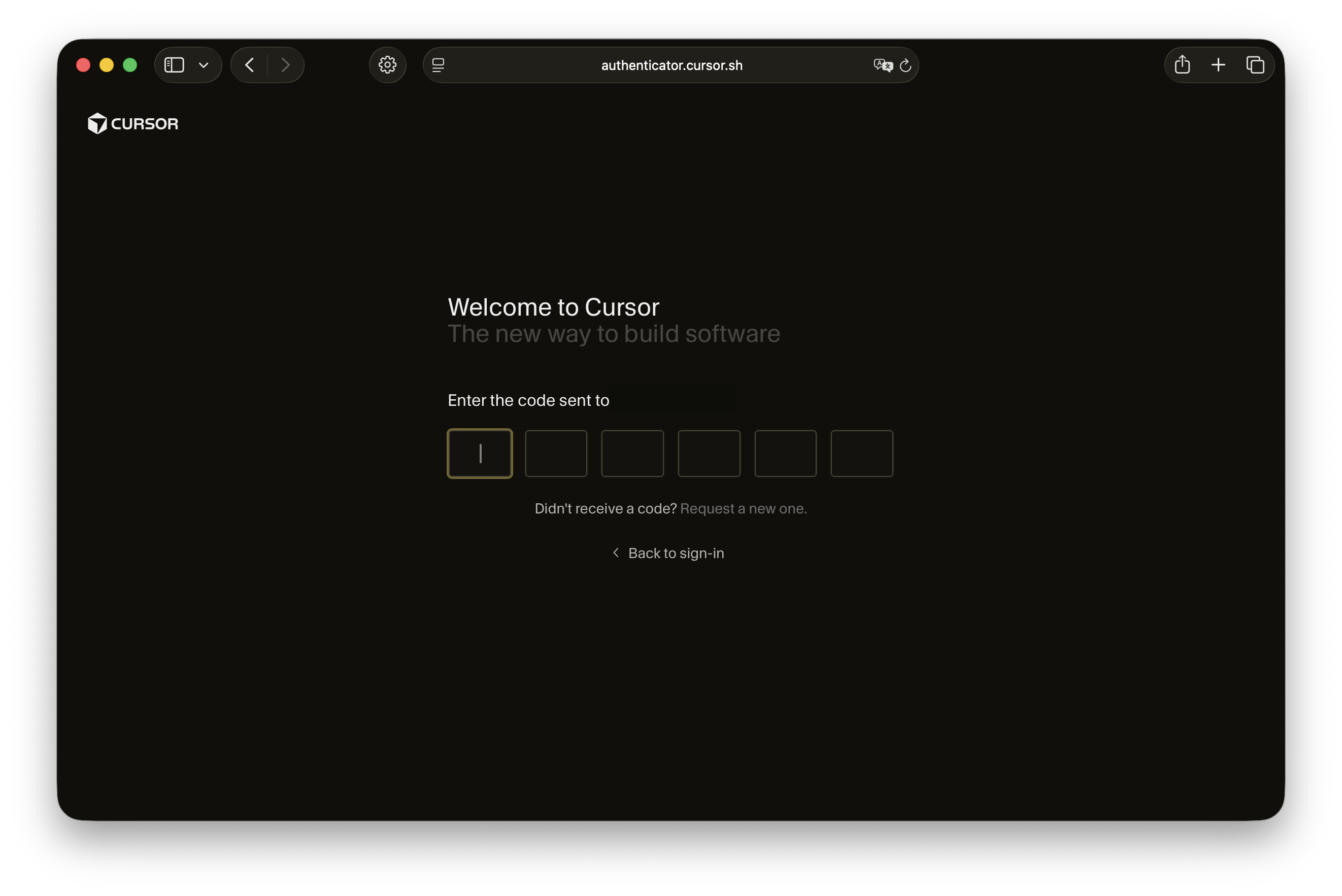}\par\vspace{2mm}
\textbf{Capture 4: Phone verification code entry screen.}
\end{minipage}
\par\vspace*{\fill}
\clearpage

\vspace*{\fill}

\noindent

\begin{minipage}{\linewidth}
\setlength{\parindent}{0pt}\centering
\includegraphics[width=0.82\textwidth,height=0.38\textheight,keepaspectratio]{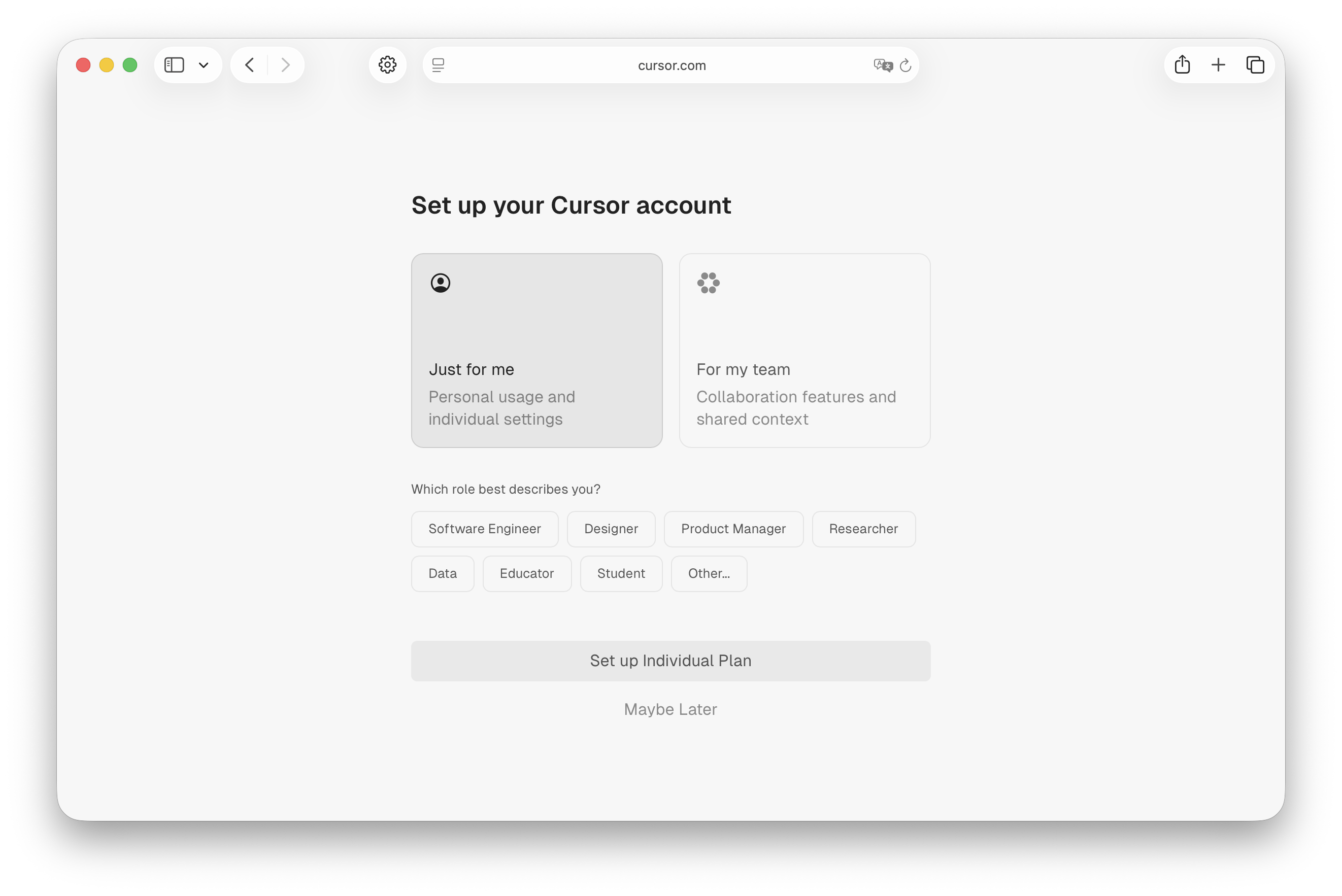}\par\vspace{2mm}
\textbf{Capture 5: Account setup: individual or team, plus role selection.}
\end{minipage}
\par\vspace{\fill}

\noindent

\begin{minipage}{\linewidth}
\setlength{\parindent}{0pt}\centering
\includegraphics[width=0.82\textwidth,height=0.38\textheight,keepaspectratio]{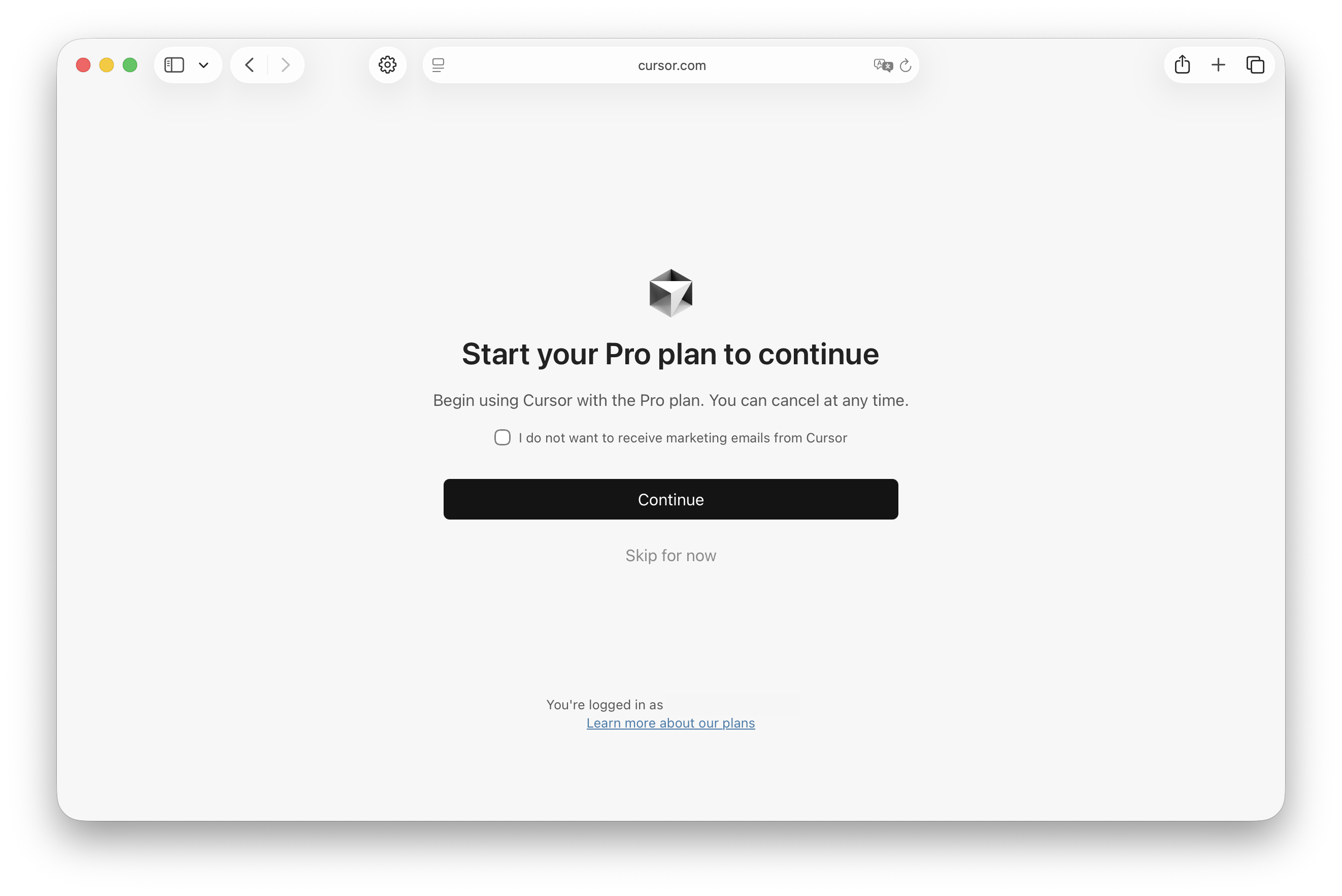}\par\vspace{2mm}
\textbf{Capture 6: Pro plan prompt.}
\end{minipage}
\par\vspace*{\fill}
\clearpage

\vspace*{\fill}

\noindent

\begin{minipage}{\linewidth}
\setlength{\parindent}{0pt}\centering
\includegraphics[width=0.82\textwidth,height=0.38\textheight,keepaspectratio]{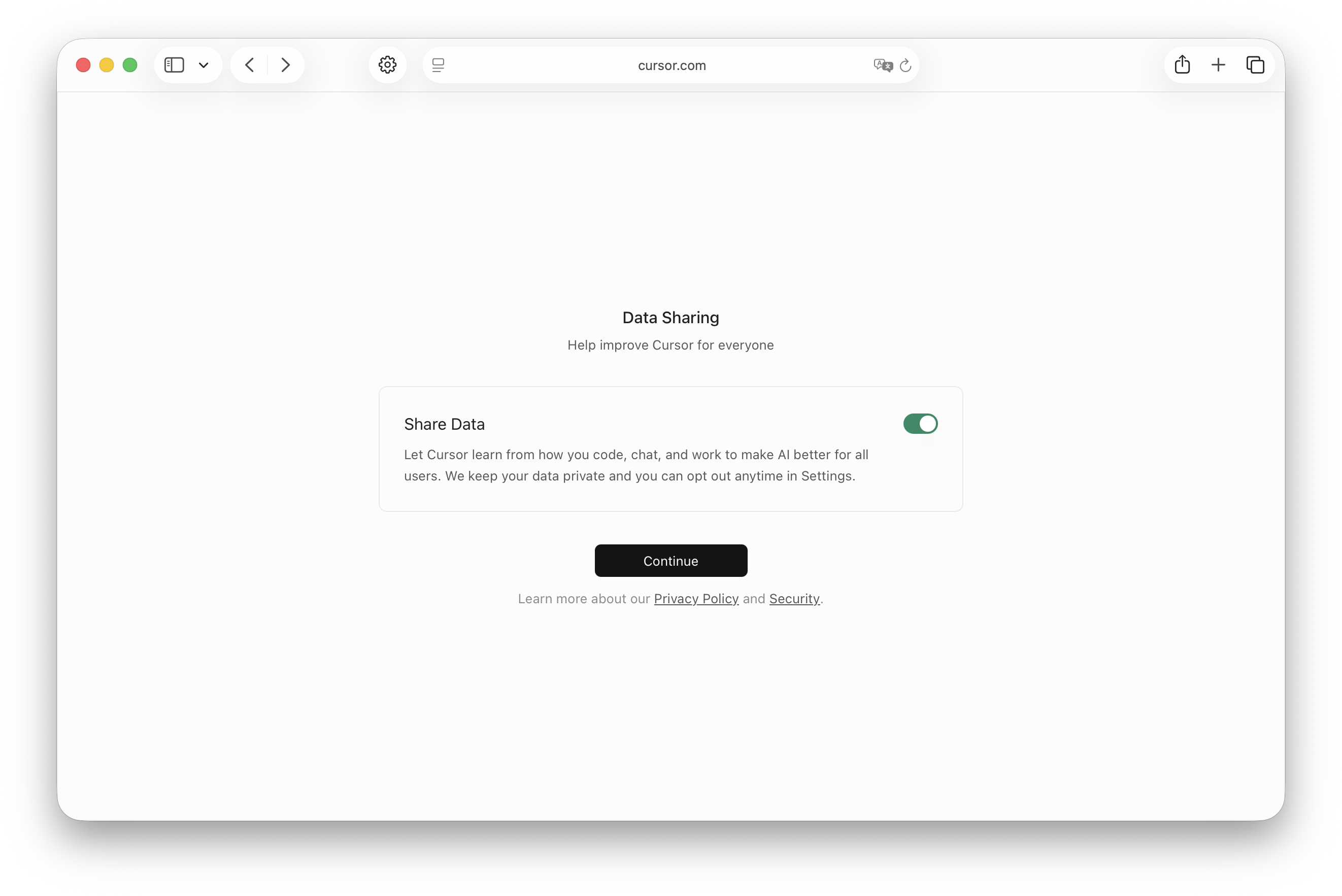}\par\vspace{2mm}
\textbf{Capture 7: Data-sharing preference screen.}
\end{minipage}
\par\vspace{\fill}

\noindent

\begin{minipage}{\linewidth}
\setlength{\parindent}{0pt}\centering
\includegraphics[width=0.82\textwidth,height=0.38\textheight,keepaspectratio]{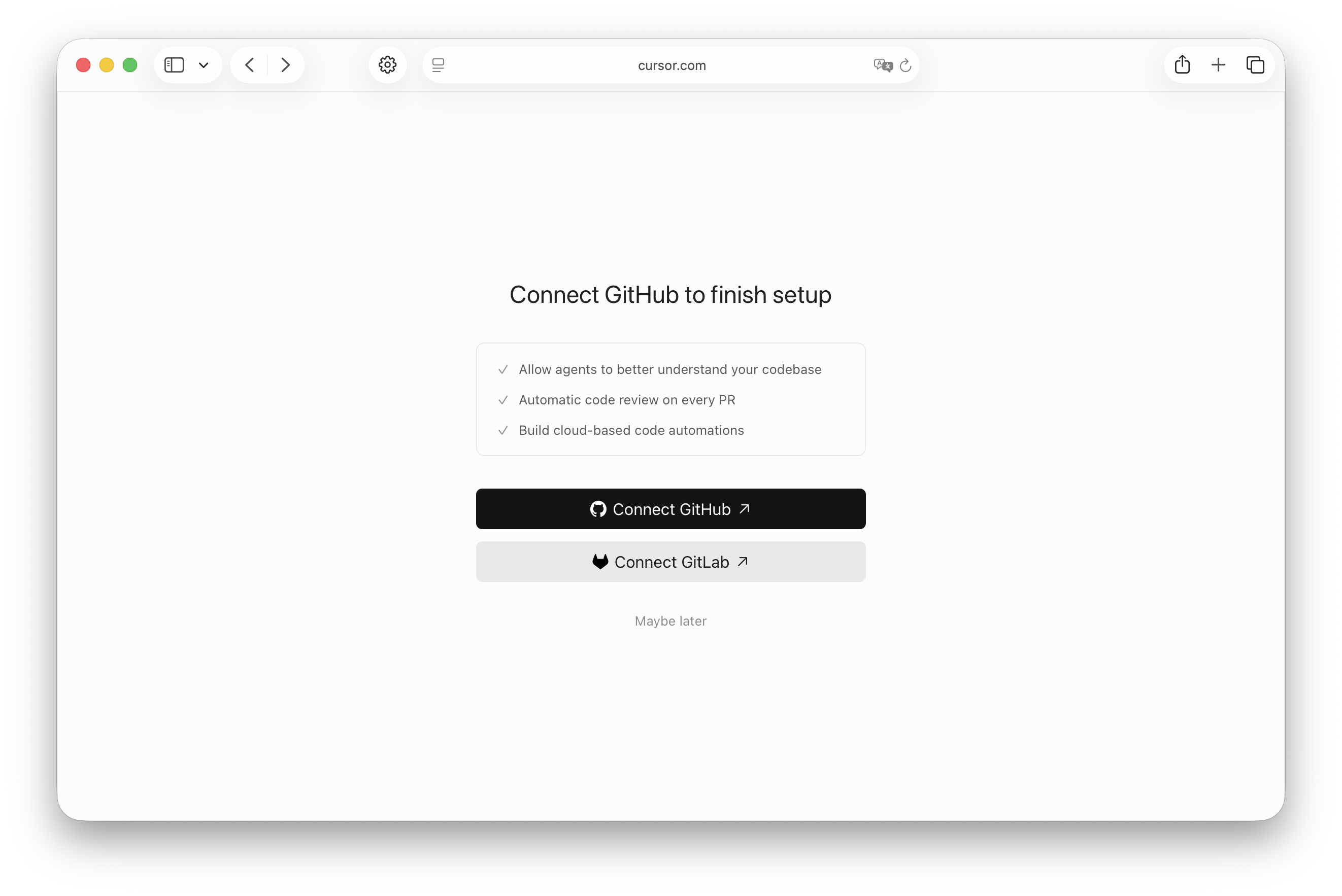}\par\vspace{2mm}
\textbf{Capture 8: GitHub connection prompt.}
\end{minipage}
\par\vspace*{\fill}
\clearpage

\vspace*{\fill}

\noindent

\begin{minipage}{\linewidth}
\setlength{\parindent}{0pt}\centering
\includegraphics[width=0.82\textwidth,height=0.38\textheight,keepaspectratio]{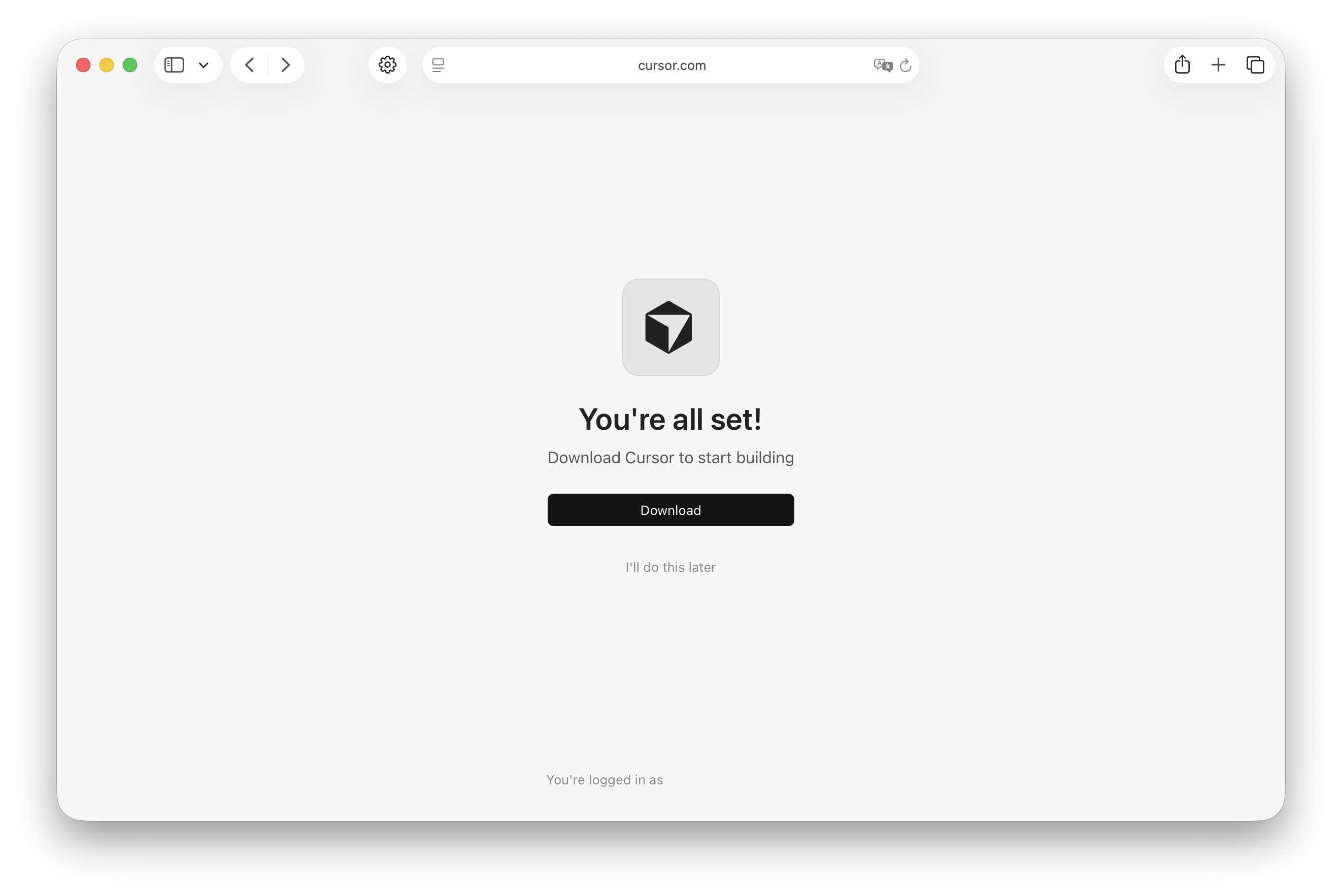}\par\vspace{2mm}
\textbf{Capture 9: Web setup completion screen.}
\end{minipage}
\par\vspace{\fill}

\noindent

\begin{minipage}{\linewidth}
\setlength{\parindent}{0pt}\centering
\includegraphics[width=0.82\textwidth,height=0.38\textheight,keepaspectratio]{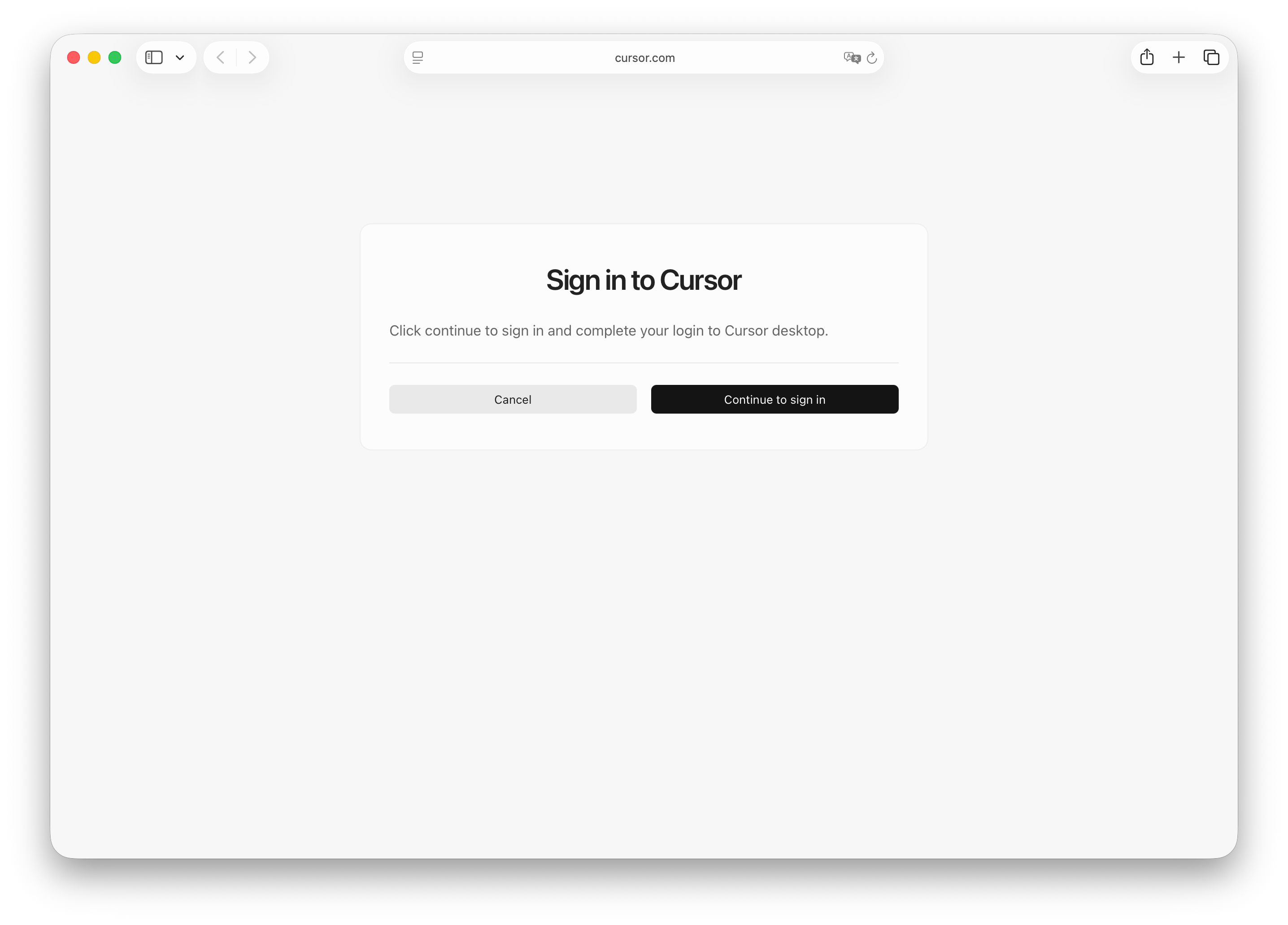}\par\vspace{2mm}
\textbf{Capture 10: Browser-to-desktop sign-in handoff.}
\end{minipage}
\par\vspace*{\fill}
\clearpage

\vspace*{\fill}

\noindent

\begin{minipage}{\linewidth}
\setlength{\parindent}{0pt}\centering
\includegraphics[width=0.82\textwidth,height=0.38\textheight,keepaspectratio]{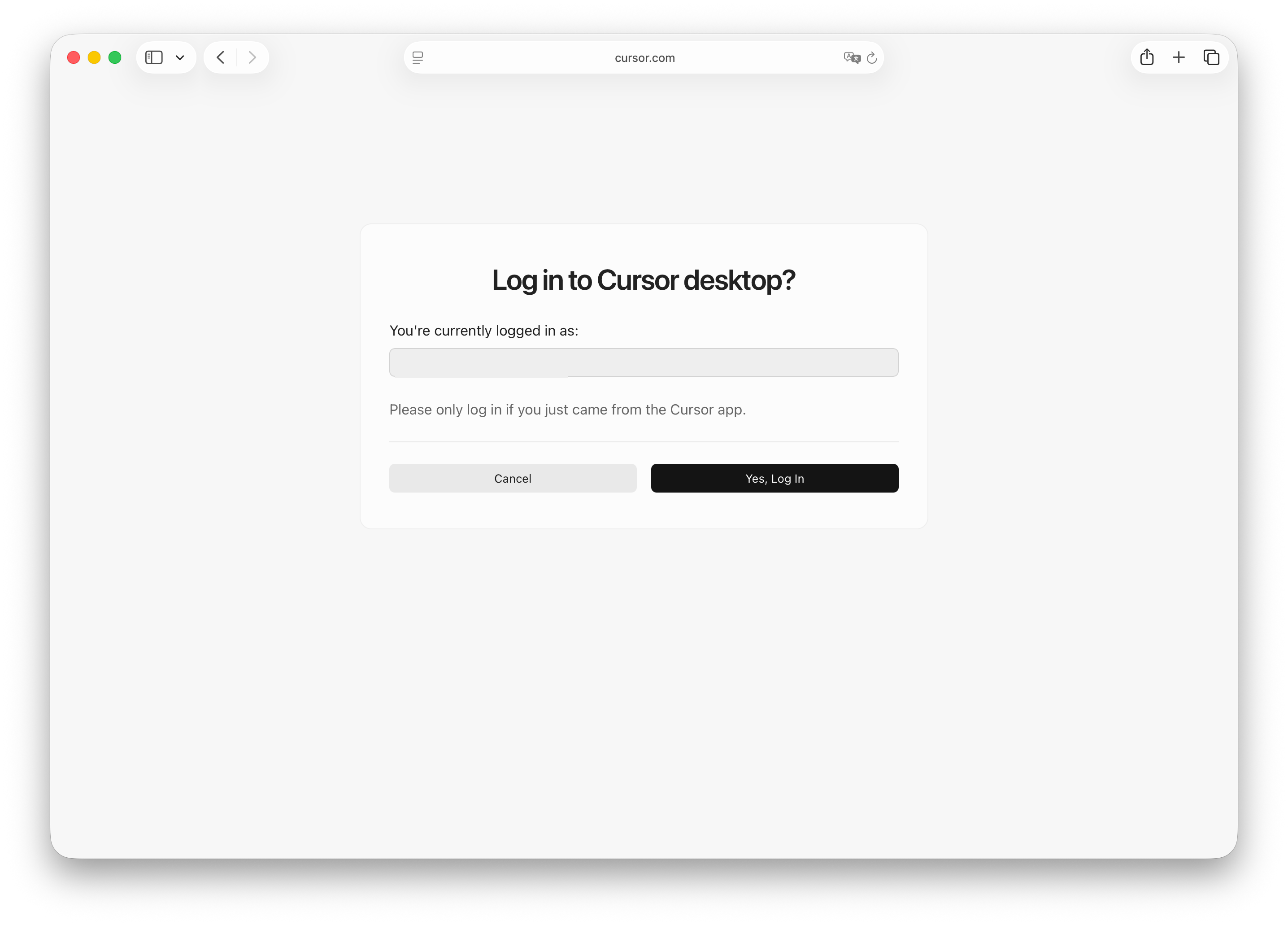}\par\vspace{2mm}
\textbf{Capture 11: Desktop login confirmation prompt.}
\end{minipage}
\par\vspace{\fill}

\noindent

\begin{minipage}{\linewidth}
\setlength{\parindent}{0pt}\centering
\includegraphics[width=0.82\textwidth,height=0.38\textheight,keepaspectratio]{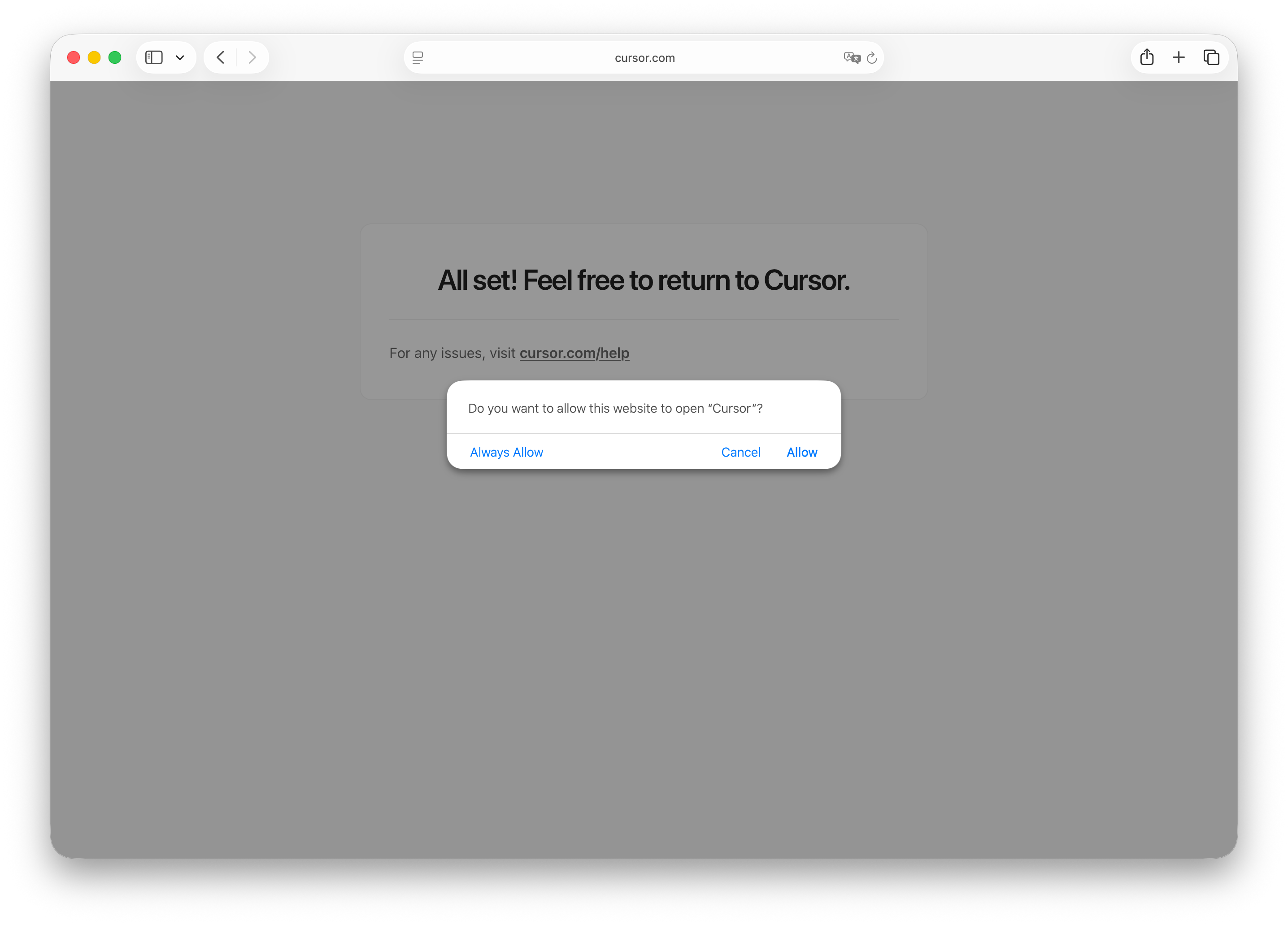}\par\vspace{2mm}
\textbf{Capture 12: Return-to-Cursor browser prompt.}
\end{minipage}
\par\vspace*{\fill}
\clearpage

\vspace*{\fill}

\noindent

\begin{minipage}{\linewidth}
\setlength{\parindent}{0pt}\centering
\includegraphics[width=0.82\textwidth,height=0.38\textheight,keepaspectratio]{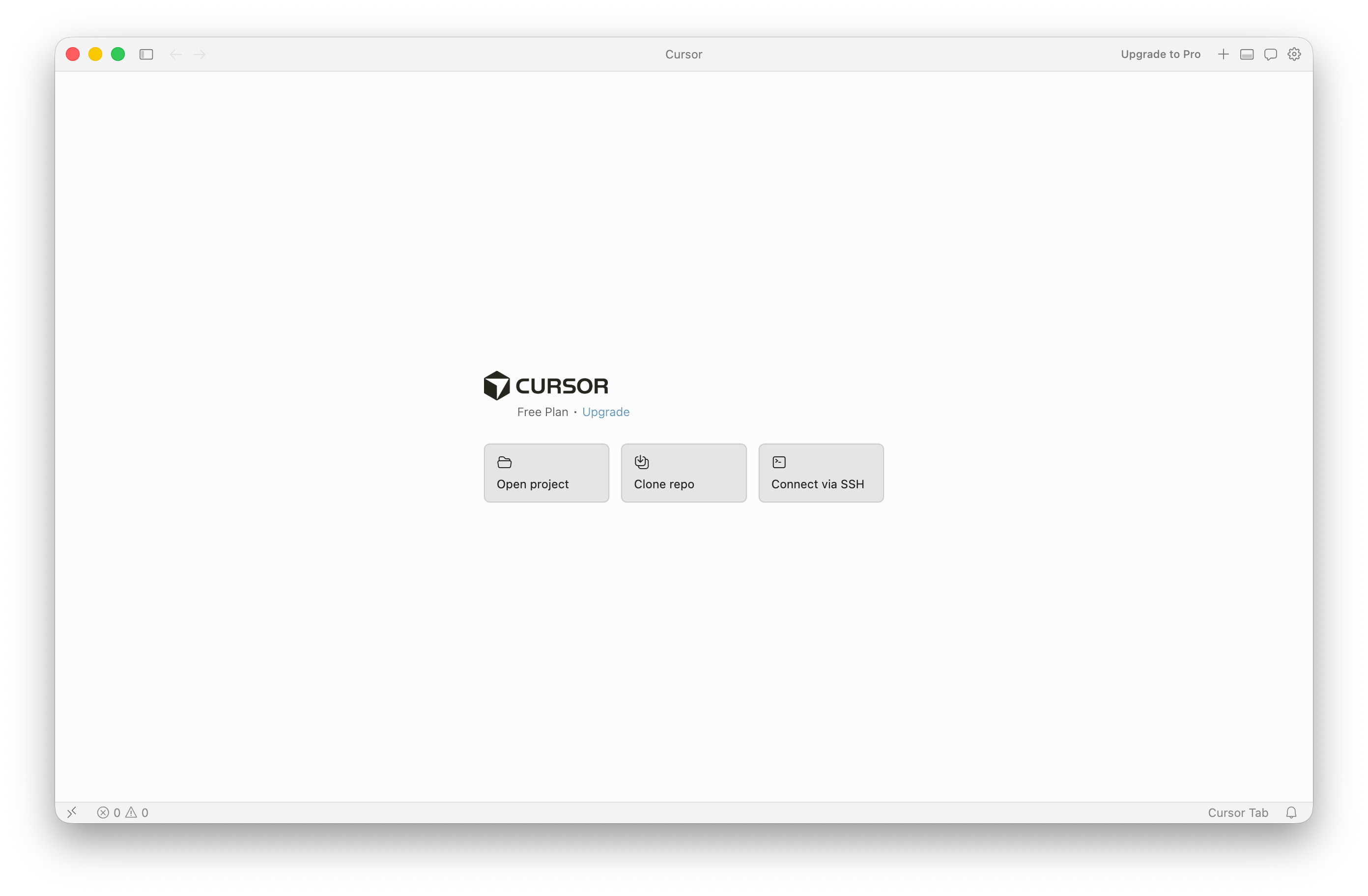}\par\vspace{2mm}
\textbf{Capture 13: Desktop start screen with project actions.}
\end{minipage}
\par\vspace{\fill}

\noindent

\begin{minipage}{\linewidth}
\setlength{\parindent}{0pt}\centering
\includegraphics[width=0.82\textwidth,height=0.38\textheight,keepaspectratio]{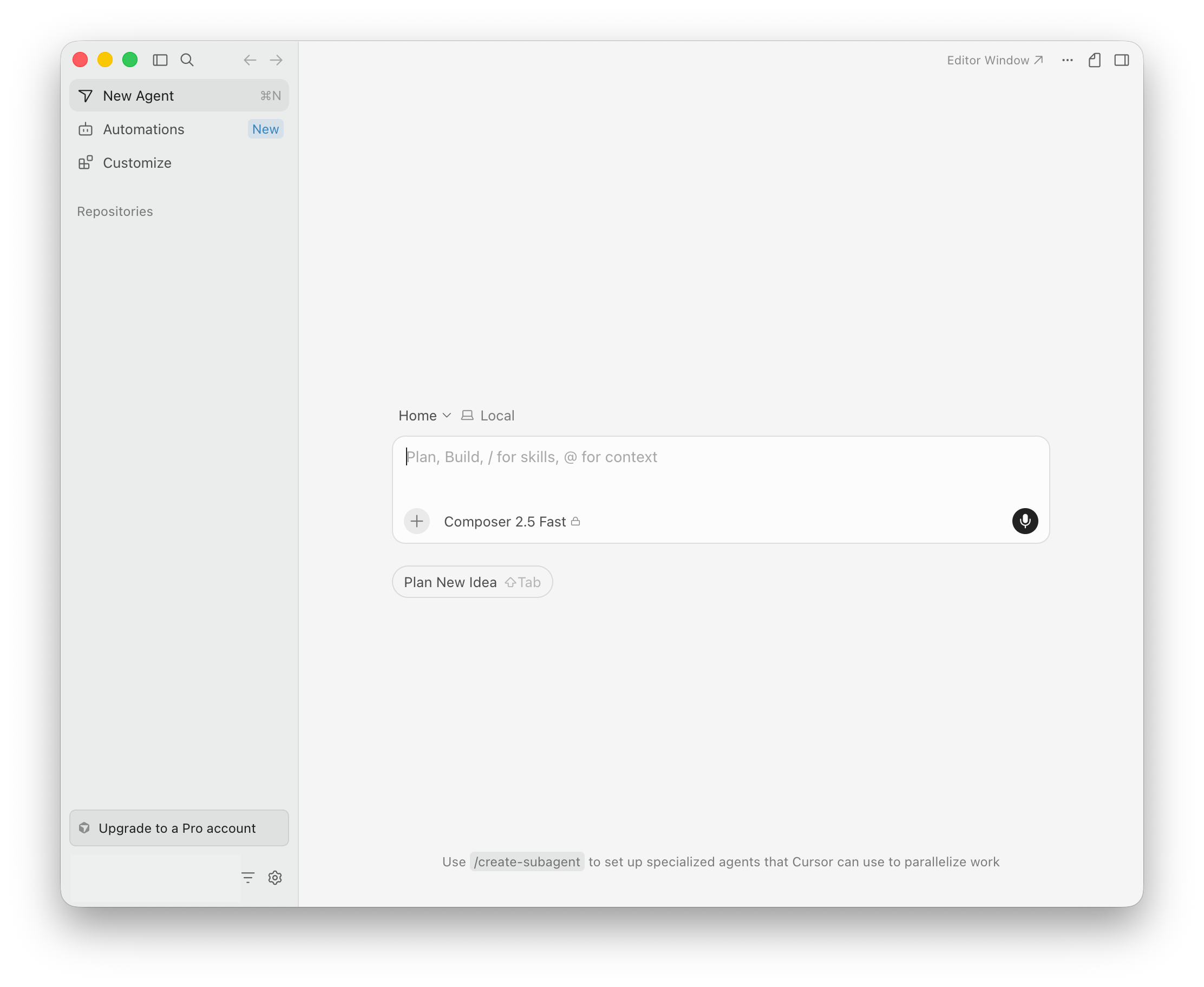}\par\vspace{2mm}
\textbf{Capture 14: Logged-in agent composer.}
\end{minipage}
\par\vspace*{\fill}
\clearpage

\vspace*{\fill}

\noindent

\begin{minipage}{\linewidth}
\setlength{\parindent}{0pt}\centering
\includegraphics[width=0.82\textwidth,height=0.38\textheight,keepaspectratio]{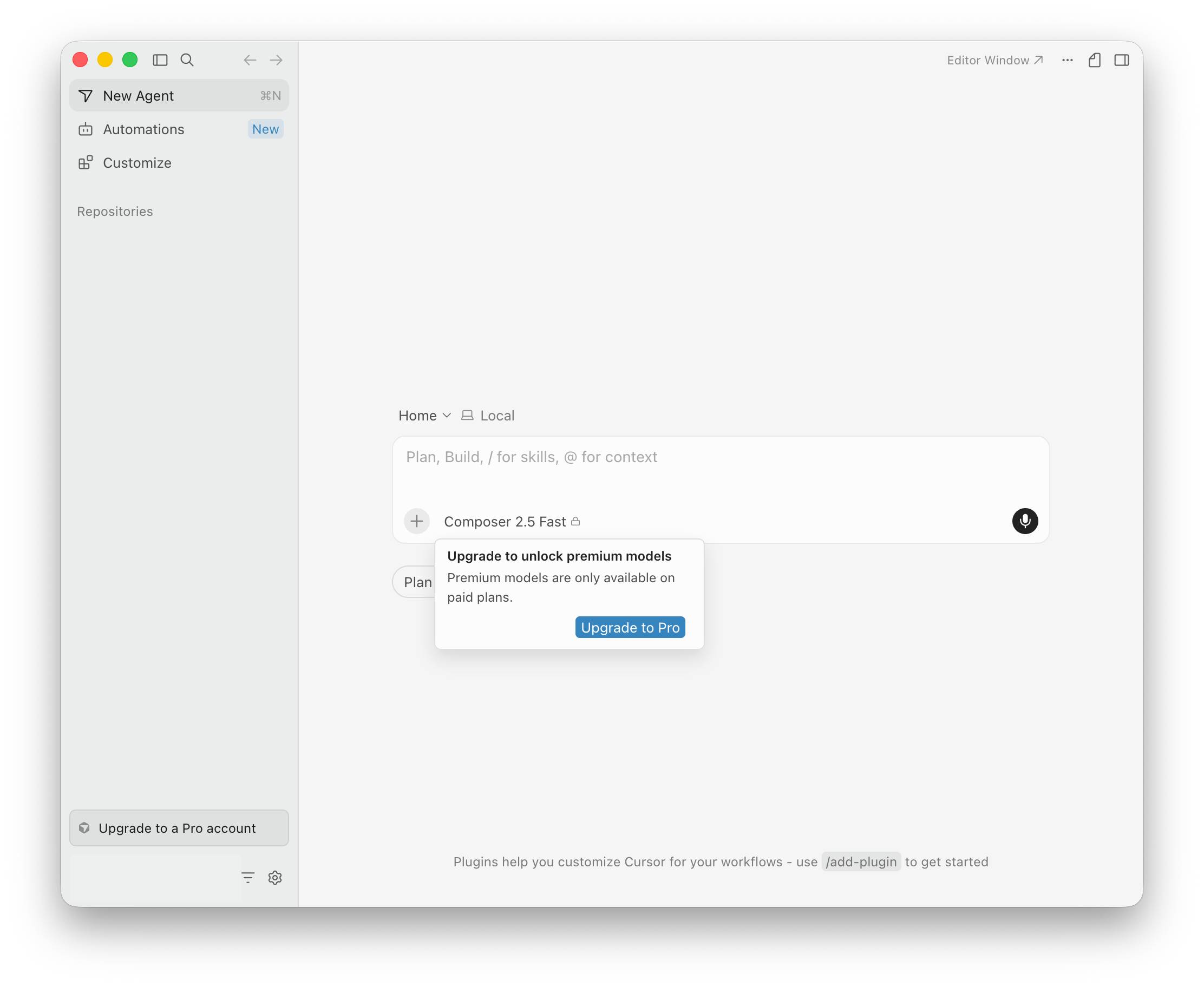}\par\vspace{2mm}
\textbf{Capture 15: Composer with workspace and privacy notification.}
\end{minipage}
\par\vspace{\fill}

\noindent

\begin{minipage}{\linewidth}
\setlength{\parindent}{0pt}\centering
\includegraphics[width=0.82\textwidth,height=0.38\textheight,keepaspectratio]{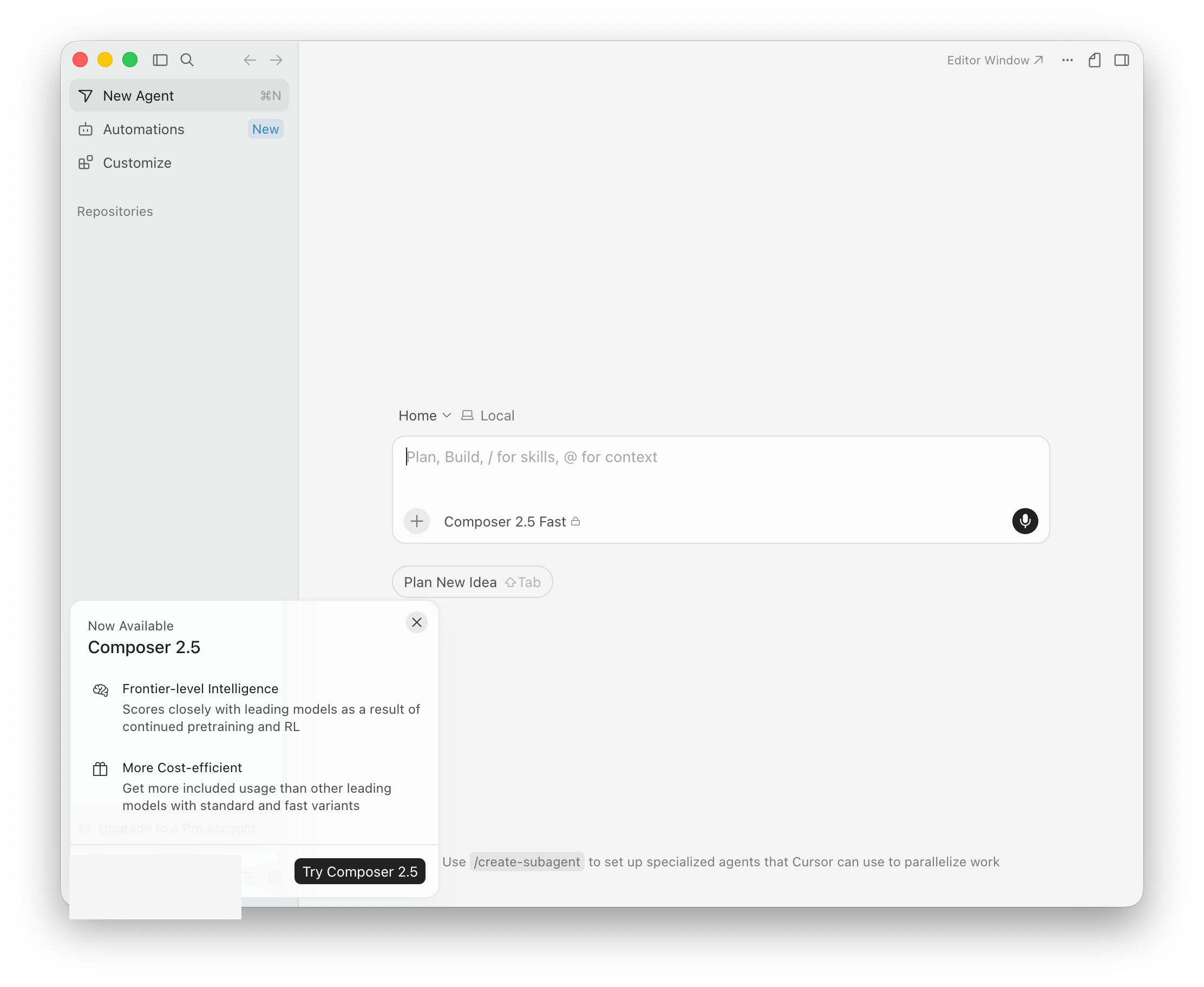}\par\vspace{2mm}
\textbf{Capture 16: Composer with model and activity menu open.}
\end{minipage}
\par\vspace*{\fill}
\clearpage

\section{Antigravity (steps
1--14)}\label{appendixB__antigravity-steps-114}

\begin{longtable}{@{}>{\raggedleft\arraybackslash}p{3em}@{\hskip 12pt}>{\raggedright\arraybackslash}p{\dimexpr\linewidth-3em-12pt\relax}@{}}
\toprule
\textbf{Step} & \textbf{Visible screen} \\
\midrule
\endhead
1 & Welcome screen with macOS microphone permission prompt. \\
2 & Welcome screen with Google sign-in. \\
3 & Google sign-in safety confirmation. \\
4 & Google authentication success page. \\
5 & Sign-in success continuation screen. \\
6 & Setup-flow choice screen (import or start fresh). \\
7 & Theme selection screen. \\
8 & Agent-mode selection screen. \\
9 & Editor configuration screen. \\
10 & Google-integration selection screen. \\
11 & Security notice and data-use screen before confirmation. \\
12 & Security notice and data-use screen with acknowledgement selected. \\
13 & IDE home screen after onboarding. \\
14 & IDE home screen with model menu open. \\
\bottomrule
\end{longtable}

\clearpage

\vspace*{\fill}

\noindent

\begin{minipage}{\linewidth}
\setlength{\parindent}{0pt}\centering
\includegraphics[width=0.82\textwidth,height=0.38\textheight,keepaspectratio]{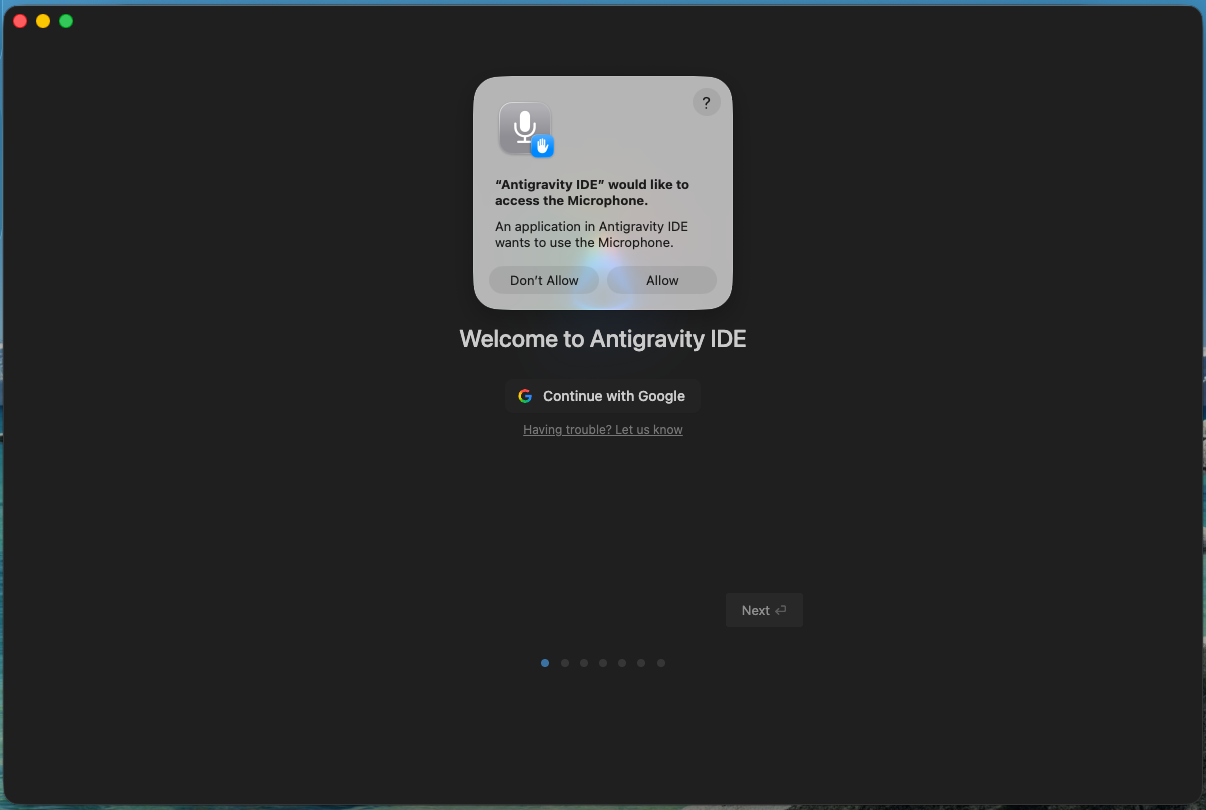}\par\vspace{2mm}
\textbf{Capture 1: Welcome screen with macOS microphone permission prompt.}
\end{minipage}
\par\vspace{\fill}

\noindent

\begin{minipage}{\linewidth}
\setlength{\parindent}{0pt}\centering
\includegraphics[width=0.82\textwidth,height=0.38\textheight,keepaspectratio]{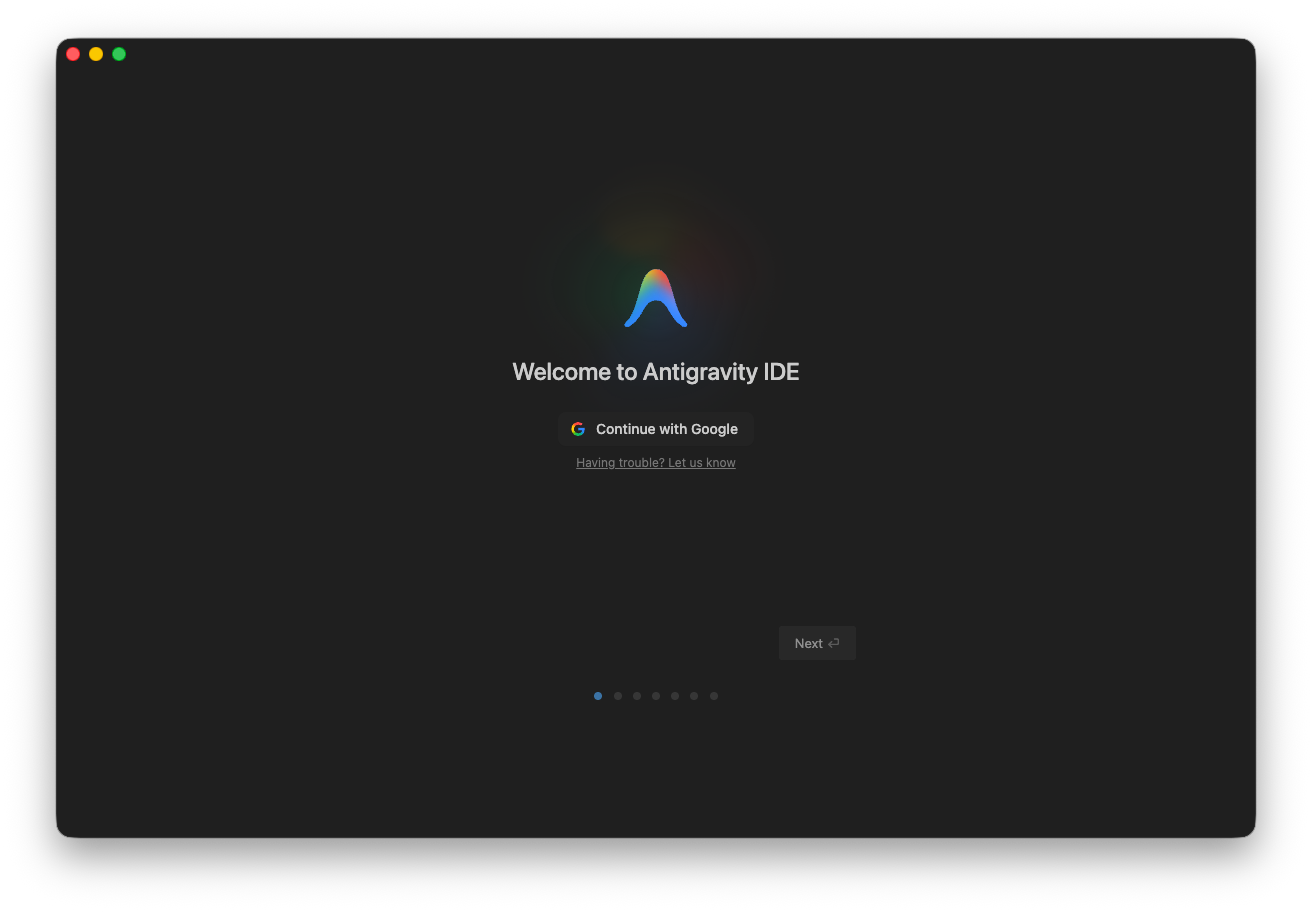}\par\vspace{2mm}
\textbf{Capture 2: Welcome screen with Google sign-in.}
\end{minipage}
\par\vspace*{\fill}
\clearpage

\vspace*{\fill}

\noindent

\begin{minipage}{\linewidth}
\setlength{\parindent}{0pt}\centering
\includegraphics[width=0.82\textwidth,height=0.38\textheight,keepaspectratio]{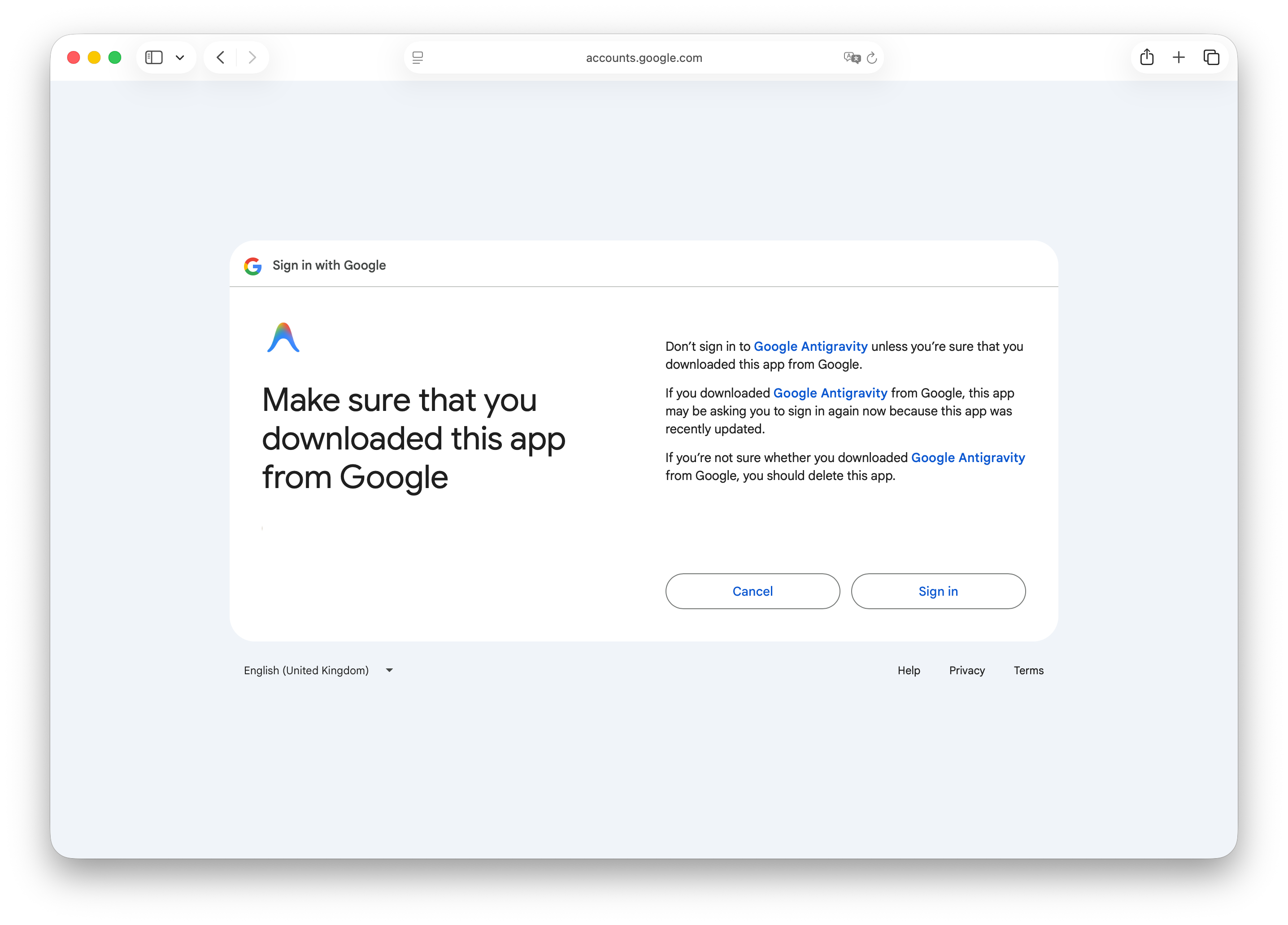}\par\vspace{2mm}
\textbf{Capture 3: Google sign-in safety confirmation.}
\end{minipage}
\par\vspace{\fill}

\noindent

\begin{minipage}{\linewidth}
\setlength{\parindent}{0pt}\centering
\includegraphics[width=0.82\textwidth,height=0.38\textheight,keepaspectratio]{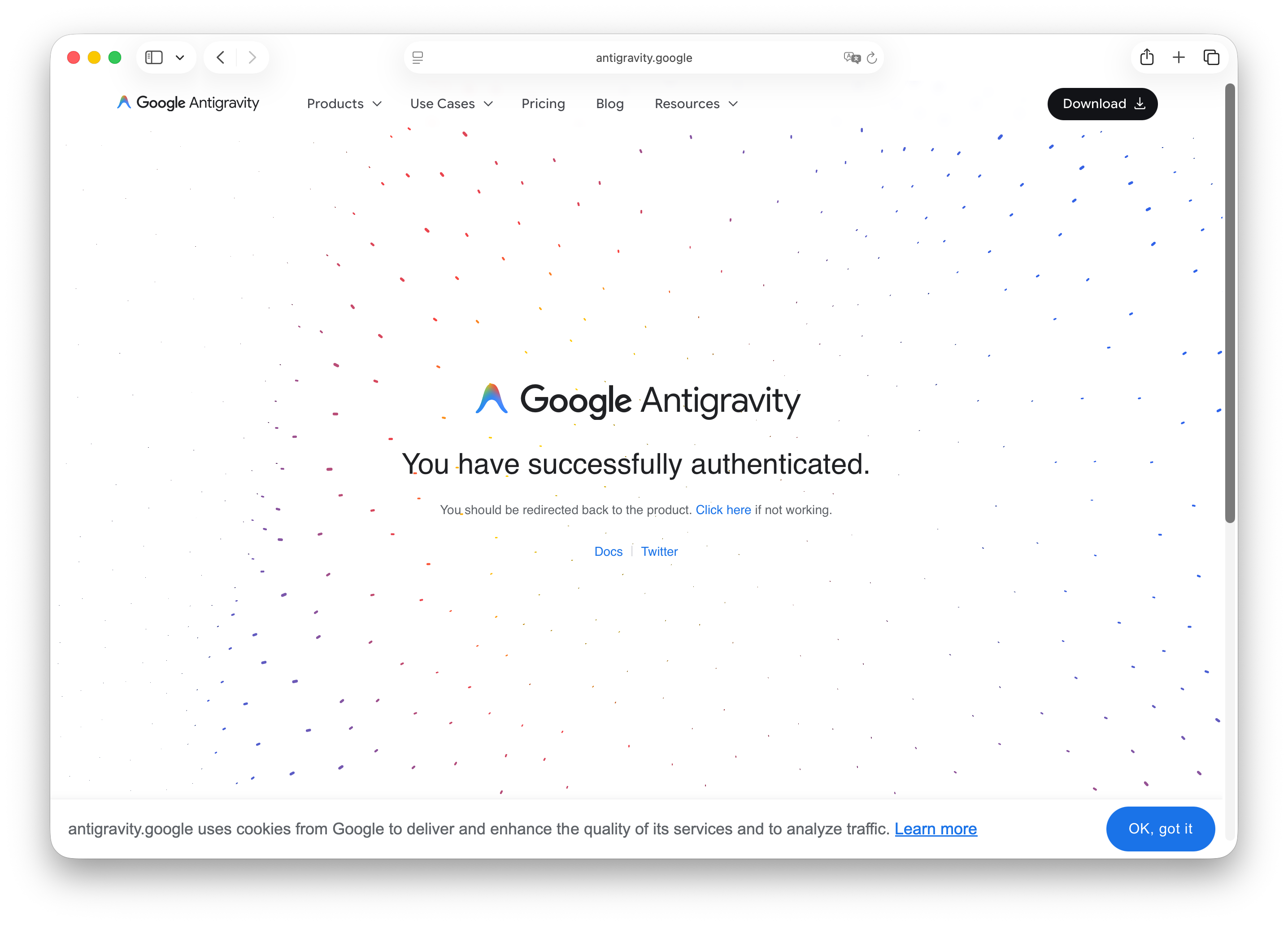}\par\vspace{2mm}
\textbf{Capture 4: Google authentication success page.}
\end{minipage}
\par\vspace*{\fill}
\clearpage

\vspace*{\fill}

\noindent

\begin{minipage}{\linewidth}
\setlength{\parindent}{0pt}\centering
\includegraphics[width=0.82\textwidth,height=0.38\textheight,keepaspectratio]{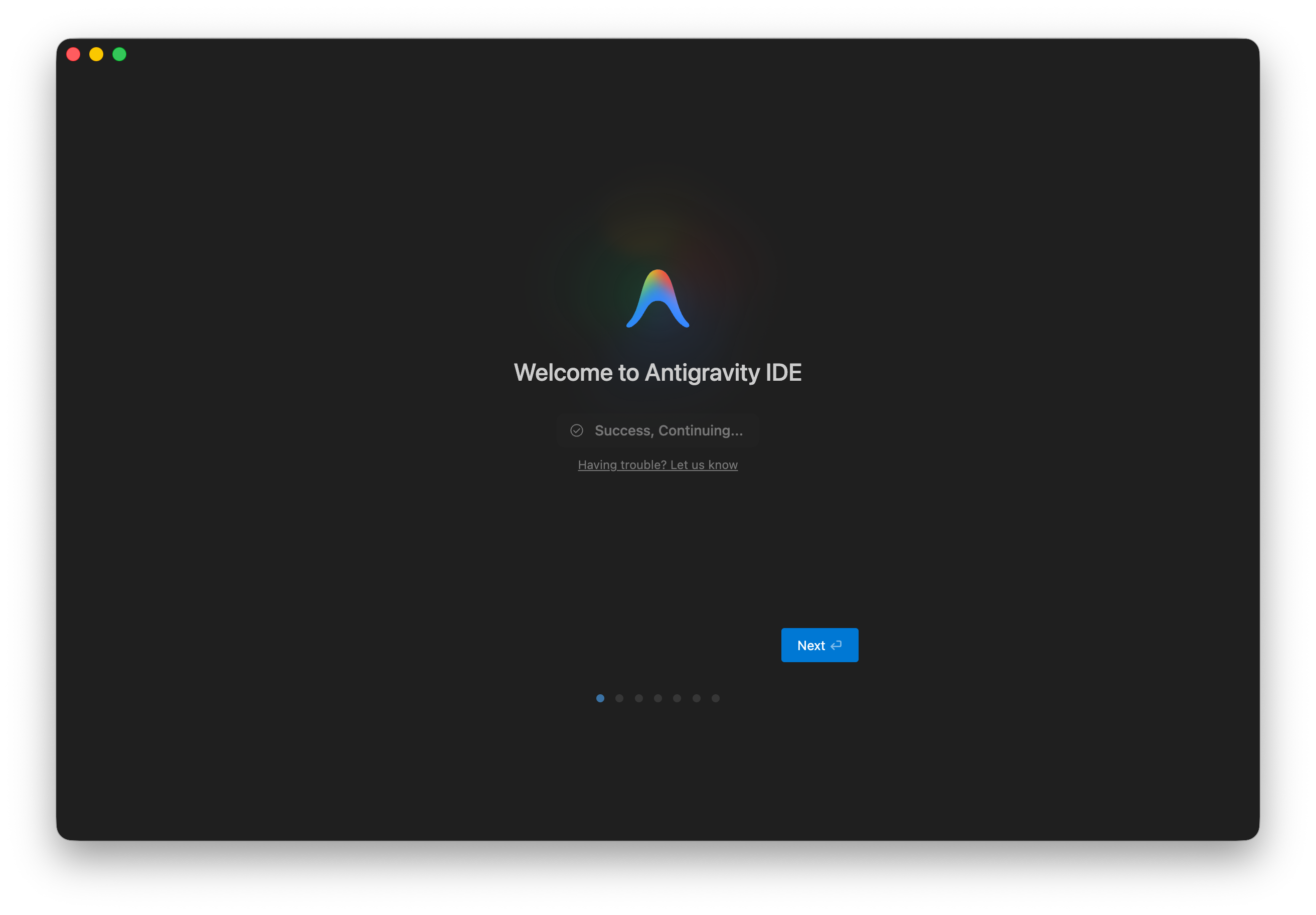}\par\vspace{2mm}
\textbf{Capture 5: Sign-in success continuation screen.}
\end{minipage}
\par\vspace{\fill}

\noindent

\begin{minipage}{\linewidth}
\setlength{\parindent}{0pt}\centering
\includegraphics[width=0.82\textwidth,height=0.38\textheight,keepaspectratio]{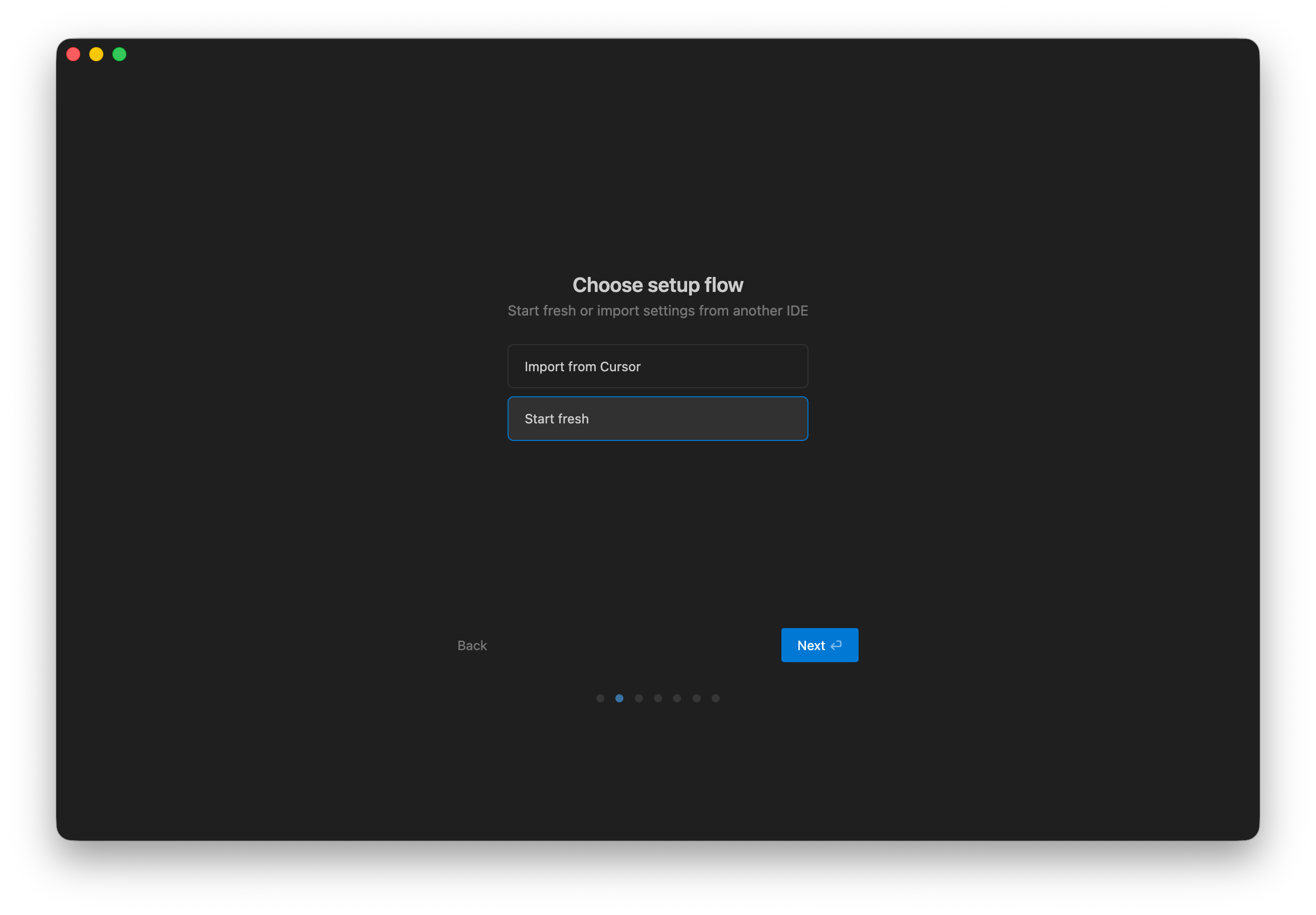}\par\vspace{2mm}
\textbf{Capture 6: Setup-flow choice screen (import or start fresh).}
\end{minipage}
\par\vspace*{\fill}
\clearpage

\vspace*{\fill}

\noindent

\begin{minipage}{\linewidth}
\setlength{\parindent}{0pt}\centering
\includegraphics[width=0.82\textwidth,height=0.38\textheight,keepaspectratio]{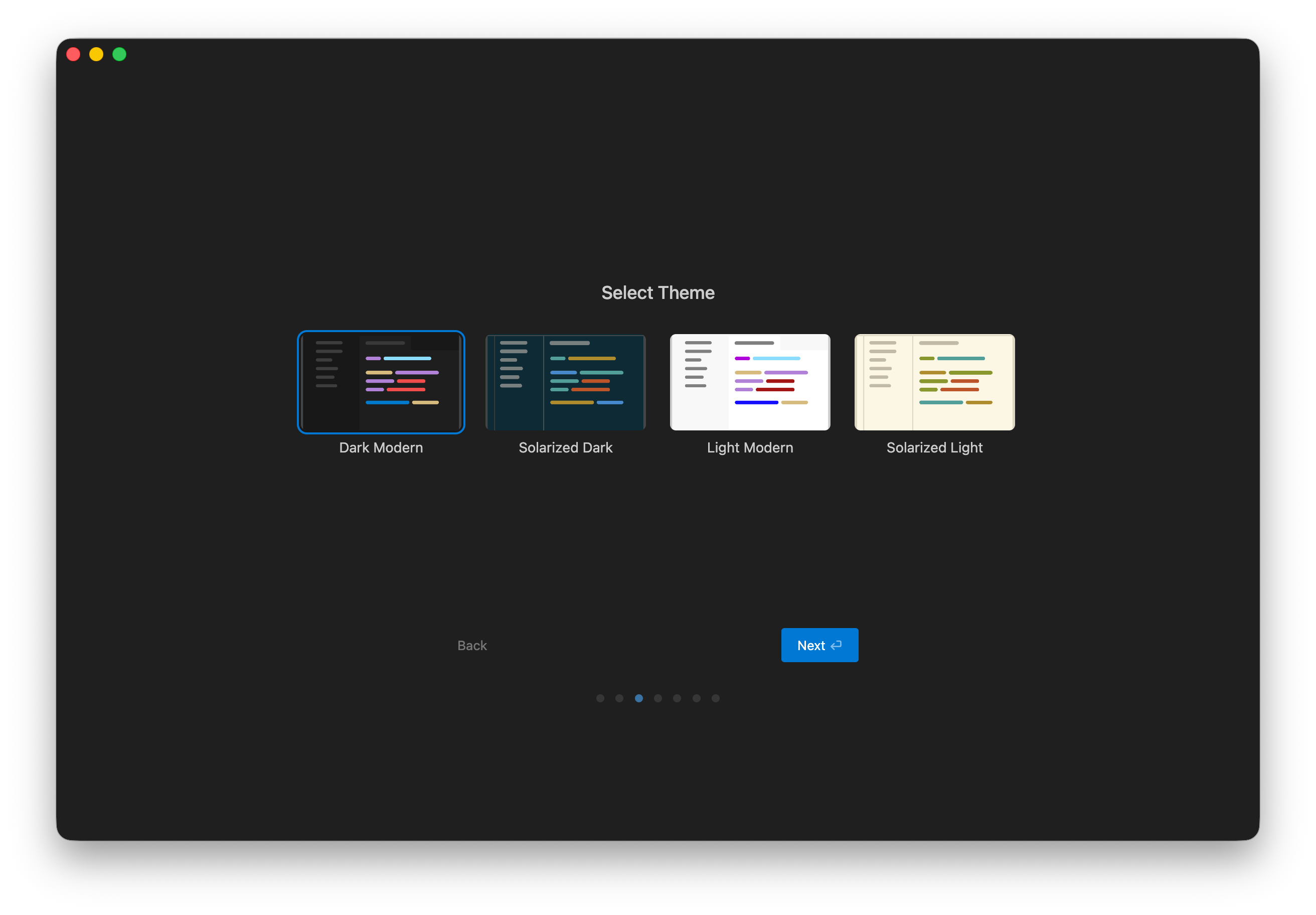}\par\vspace{2mm}
\textbf{Capture 7: Theme selection screen.}
\end{minipage}
\par\vspace{\fill}

\noindent

\begin{minipage}{\linewidth}
\setlength{\parindent}{0pt}\centering
\includegraphics[width=0.82\textwidth,height=0.38\textheight,keepaspectratio]{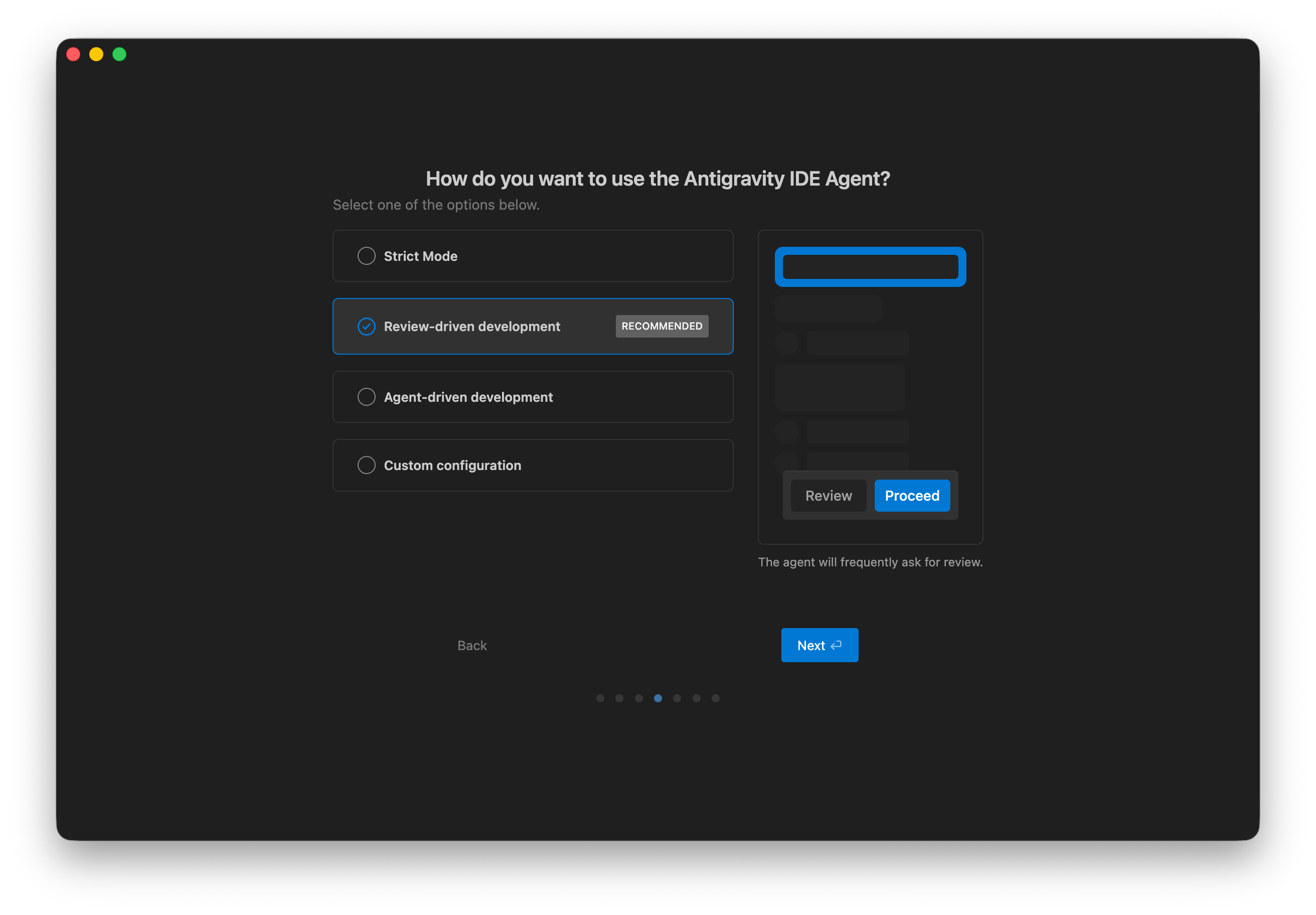}\par\vspace{2mm}
\textbf{Capture 8: Agent-mode selection screen.}
\end{minipage}
\par\vspace*{\fill}
\clearpage

\vspace*{\fill}

\noindent

\begin{minipage}{\linewidth}
\setlength{\parindent}{0pt}\centering
\includegraphics[width=0.82\textwidth,height=0.38\textheight,keepaspectratio]{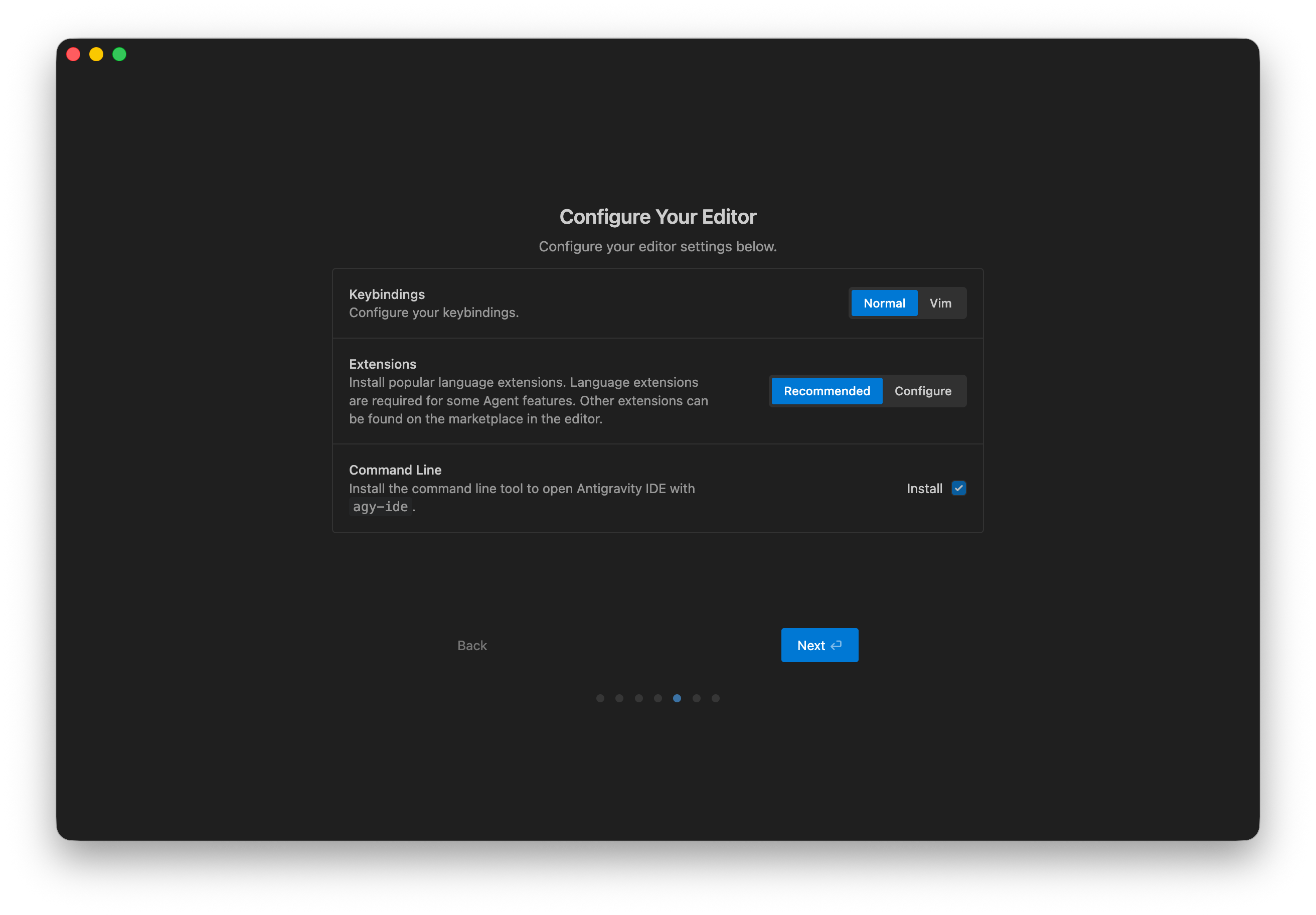}\par\vspace{2mm}
\textbf{Capture 9: Editor configuration screen.}
\end{minipage}
\par\vspace{\fill}

\noindent

\begin{minipage}{\linewidth}
\setlength{\parindent}{0pt}\centering
\includegraphics[width=0.82\textwidth,height=0.38\textheight,keepaspectratio]{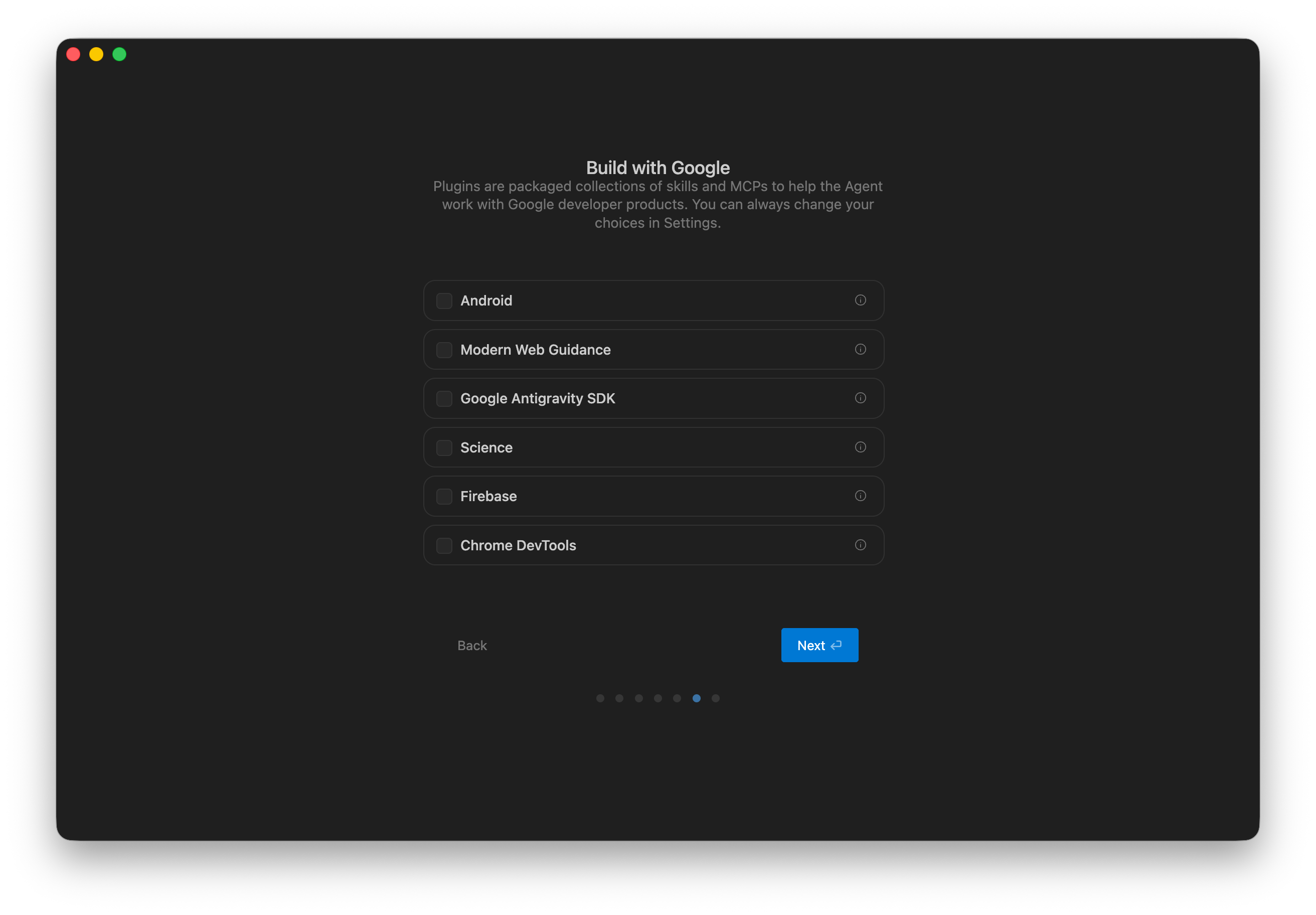}\par\vspace{2mm}
\textbf{Capture 10: Google-integration selection screen.}
\end{minipage}
\par\vspace*{\fill}
\clearpage

\vspace*{\fill}

\noindent

\begin{minipage}{\linewidth}
\setlength{\parindent}{0pt}\centering
\includegraphics[width=0.82\textwidth,height=0.38\textheight,keepaspectratio]{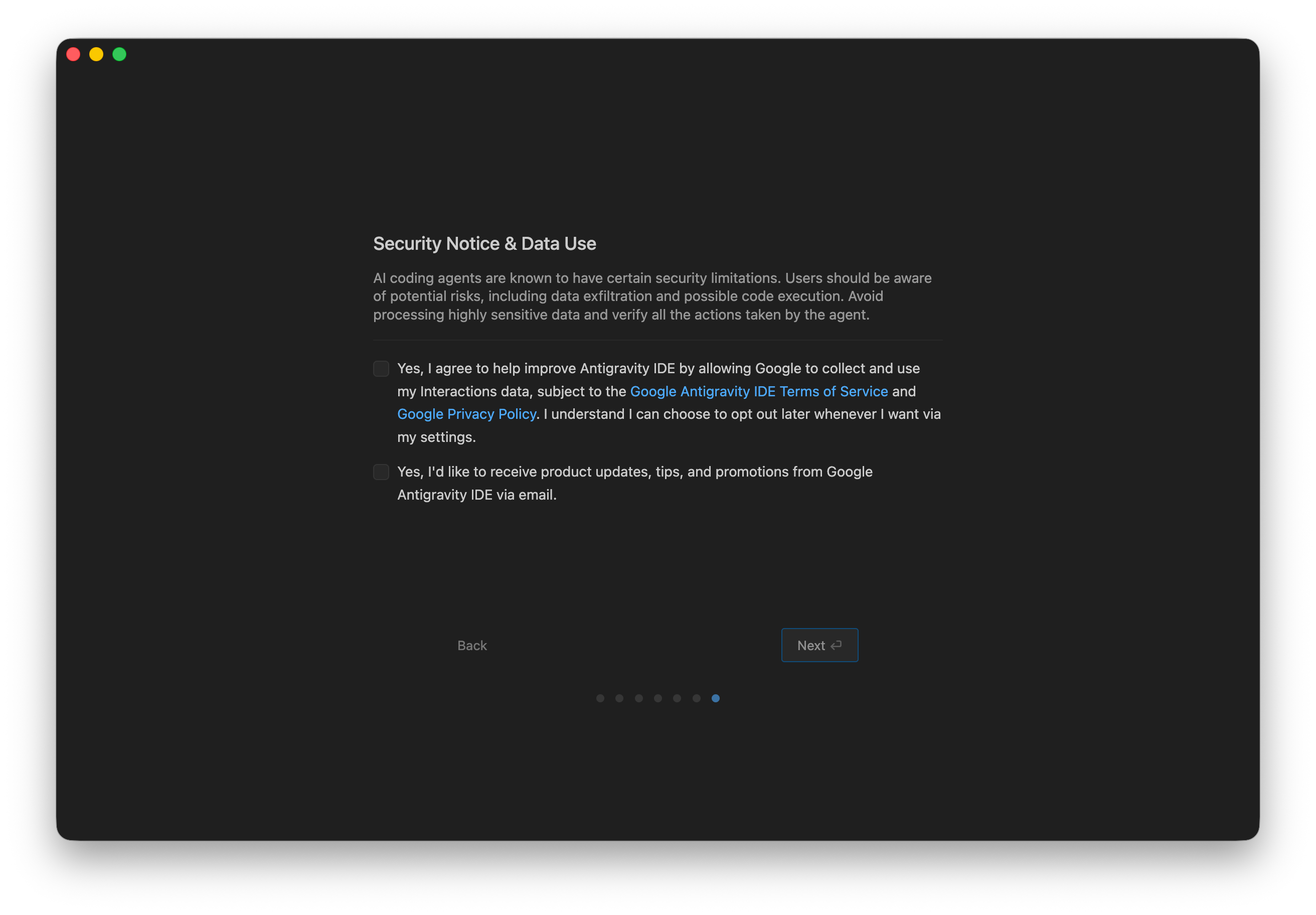}\par\vspace{2mm}
\textbf{Capture 11: Security notice and data-use screen before confirmation.}
\end{minipage}
\par\vspace{\fill}

\noindent

\begin{minipage}{\linewidth}
\setlength{\parindent}{0pt}\centering
\includegraphics[width=0.82\textwidth,height=0.38\textheight,keepaspectratio]{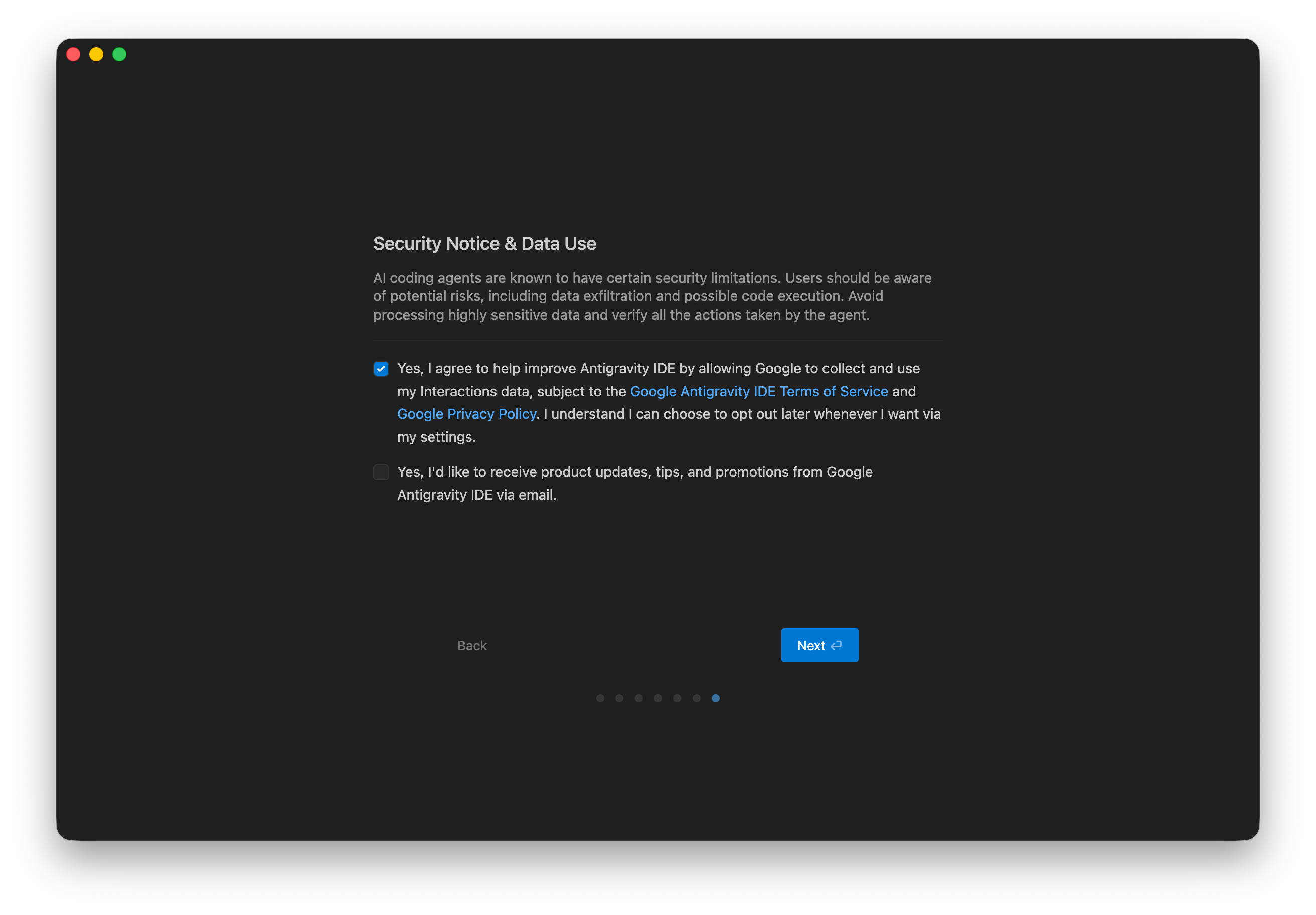}\par\vspace{2mm}
\textbf{Capture 12: Security notice and data-use screen with acknowledgement selected.}
\end{minipage}
\par\vspace*{\fill}
\clearpage

\vspace*{\fill}

\noindent

\begin{minipage}{\linewidth}
\setlength{\parindent}{0pt}\centering
\includegraphics[width=0.82\textwidth,height=0.38\textheight,keepaspectratio]{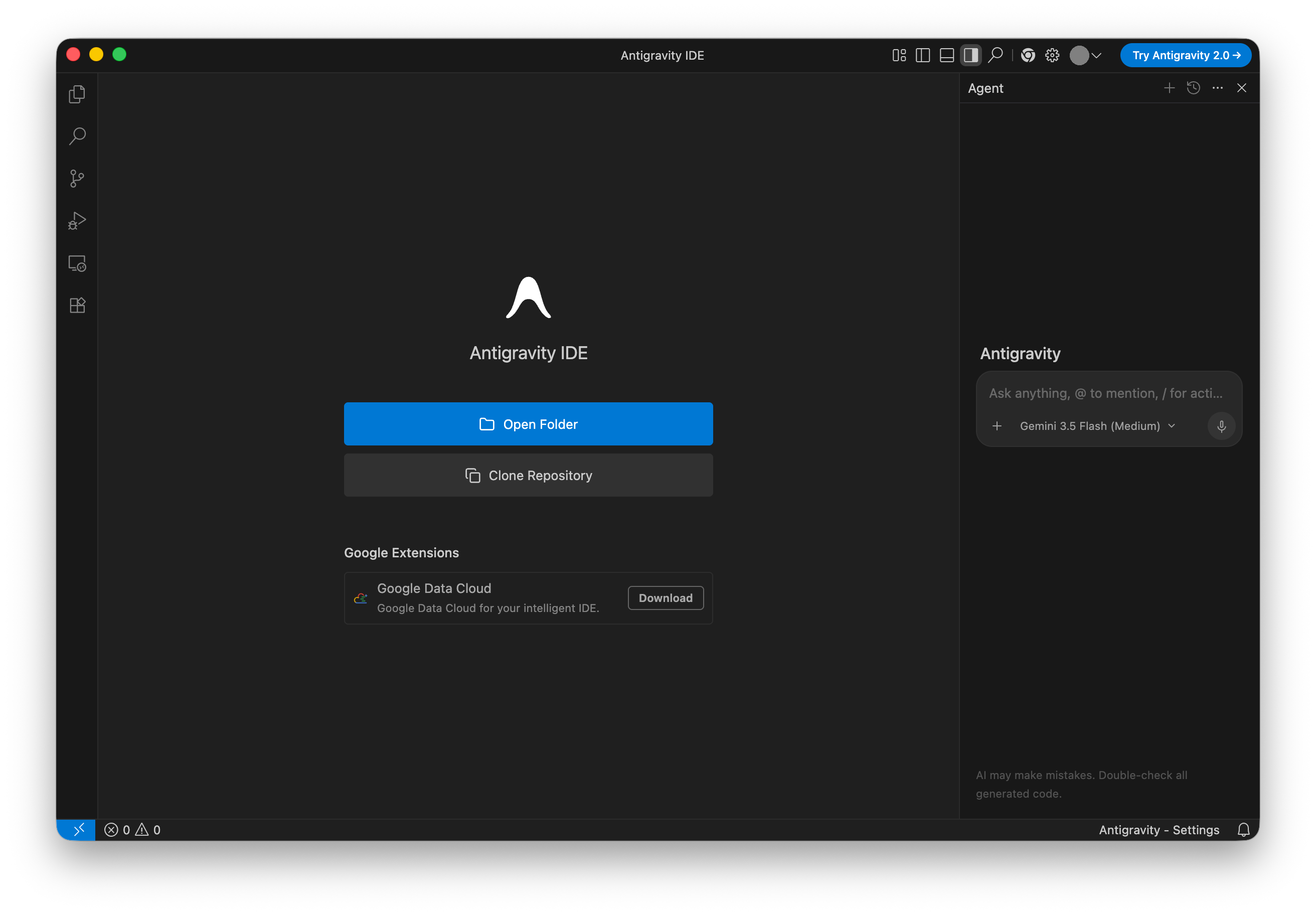}\par\vspace{2mm}
\textbf{Capture 13: IDE home screen after onboarding.}
\end{minipage}
\par\vspace{\fill}

\noindent

\begin{minipage}{\linewidth}
\setlength{\parindent}{0pt}\centering
\includegraphics[width=0.82\textwidth,height=0.38\textheight,keepaspectratio]{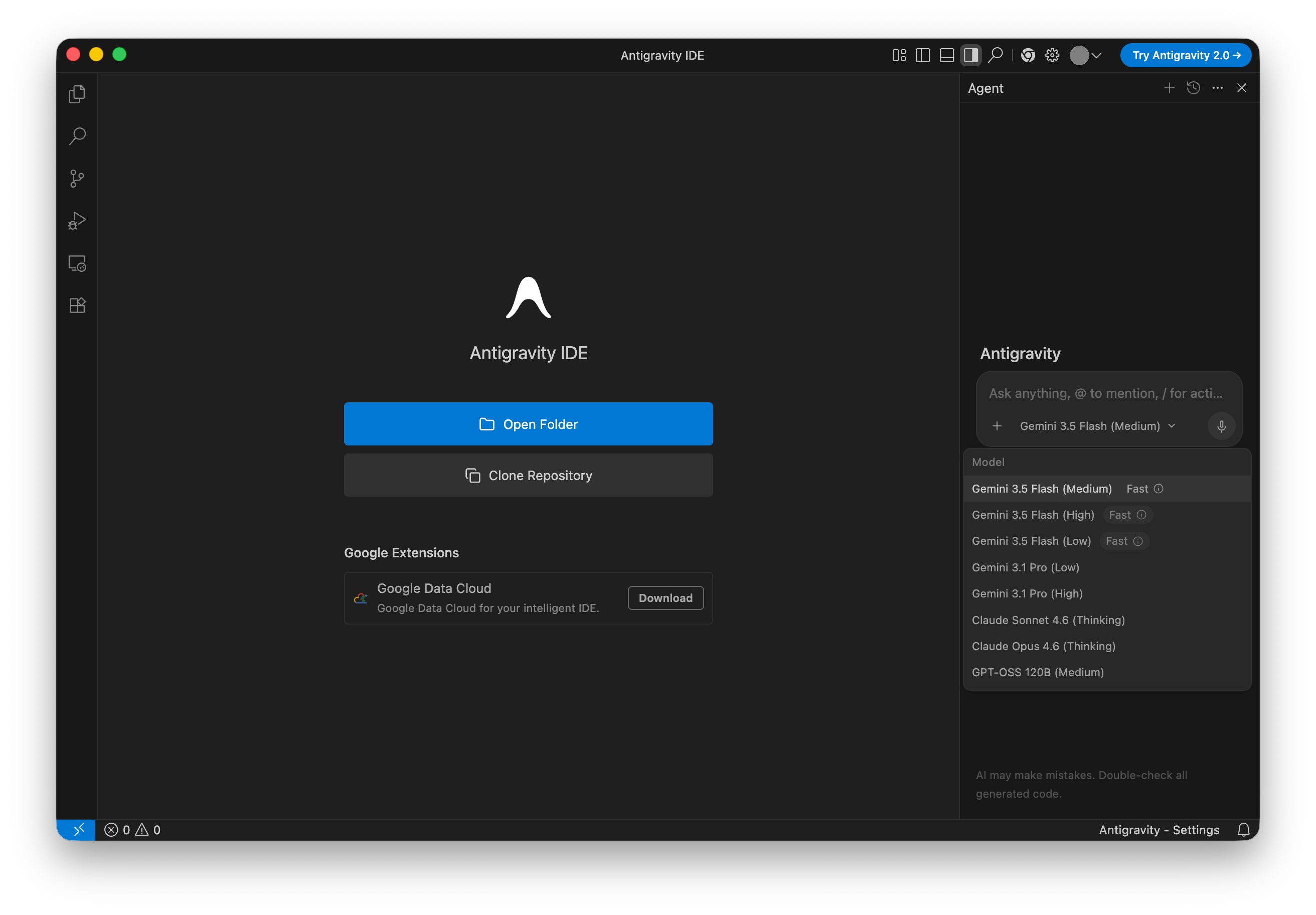}\par\vspace{2mm}
\textbf{Capture 14: IDE home screen with model menu open.}
\end{minipage}
\par\vspace*{\fill}
\clearpage

\nocite{*}
\printbibliography[heading=bibintoc,title={References}]

\end{document}